\documentclass[aps,prl,reprint,nobalancelastpage,nofootinbib]{revtex4-2}
\pdfoutput=1

\usepackage[utf8]{inputenc}

\usepackage{amsmath}
\usepackage{amssymb}
\usepackage[all]{xy}
\usepackage{tikz}
\usetikzlibrary{calc}
\usepackage{pgfplots}
\pgfplotsset{/pgf/number format/use comma, compat=newest}
\usepackage{xcolor}
\usepgfplotslibrary{fillbetween}
\usetikzlibrary{patterns}
\usetikzlibrary{arrows.meta,decorations.pathreplacing}

\usepackage[toc,page]{appendix}
\usepackage{enumerate}
\usepackage{tensor}
\usepackage{booktabs}
\usepackage{bbm}
\usepackage{youngtab}
\usepackage{slashed}
\usepackage{multirow}
\usepackage{makecell}
\usepackage{float}
\usepackage{comment}
\usepackage{verbatim}
\usepackage{xcolor}
\usepackage[framemethod=tikz]{mdframed}
\usepackage{soul}
\usepackage{mathtools}
\usepackage[inline]{enumitem}
\usepackage{alphabeta}
\usepackage{accents}
\usepackage{soul}

\usepackage{amsthm}

\newcommand{\ab}{|}
\newcommand{\der}{\partial}
\newcommand{\de}{\mathrm{d}}

\newcommand{\s}{{\mathrm{sp}}}

\newcommand{\M}{{\mathrm{m}}}
\newcommand{\rad}{{\mathrm{r}}}
\newcommand{\KK}{{\mathrm{KK}}}

\newcommand{\e}{\mathrm{e}}
\newcommand{\I}{\mathrm{i}}

\newcommand{\p}{{\mathrm{P}}}
\newcommand{\A}{{A}}

\allowdisplaybreaks

\usepackage{hyperref}
\hypersetup{
    colorlinks=true,
    linkcolor=teal!30!green!85!blue,
    citecolor=teal!30!green!85!blue,
    filecolor=teal!30!green!85!blue,
    urlcolor=teal!30!green!85!blue,
}

\makeatletter
\renewcommand{\p@subsection}{}
\renewcommand{\p@subsubsection}{}
\makeatother

\begin{document}

\numberwithin{equation}{section}

\title{Stasis in the string landscape}

\author{Muthusamy Rajaguru}
\email{muthusamy.rajaguru@uam.es}
\affiliation{Instituto de F{i}sica T{e}orica IFT-UAM/CSIC, C/ Nicol{a}s Cabrera 13-15, Campus de Cantoblanco, 28049 Madrid, Spain}

\author{Flavio Tonioni}
\email{flavio.tonioni@unipd.it}
\affiliation{Dipartimento di Fisica e Astronomia, Università degli Studi di Padova, and INFN-Padova, via F. Marzolo 8, 35131 Padua, Italy}

\begin{abstract}
A population of non-relativistic particles in the early universe may be expected to either decay away or eventually dominate over radiation.
Towers of states becoming light at large field distances in string compactifications admit a different possibility.
A populated tower can drive the evolution of the modulus controlling its masses, which in turn decrease precisely as the inverse scale factor.
The coherently-oscillating tower, the rolling modulus and radiation thus maintain constant energy fractions, realizing cosmological stasis.
Within the expected mass-slope window, in dimension $d$, stasis with radiation survives the inclusion of an exponential potential provided its slope is at least $d$ times the mass slope.
We exhibit explicit realizations in GKP and Scherk-Schwarz compactifications, in which the potential respectively becomes dynamically irrelevant or saturates this bound and itself participates in stasis.
Remarkably, even for arbitrarily steep potentials, populating the tower can prevent the universe from approaching radiation domination, while leaving its asymptotic expansion history unchanged.
It is the energy transfer between the tower and the modulus that sustains stasis, while the very evolution of the tower masses makes gravitational decays increasingly inefficient.
Once a tower is populated, the challenge may thus be to end stasis.
\end{abstract}

\maketitle

\onecolumngrid

\begingroup
\hypersetup{linkcolor=black}
\tableofcontents
\endgroup

\section{Introduction}

A central goal of string cosmology is to connect cosmological observations with the dynamics of string compactifications.
Yet, while $\Lambda$CDM provides a standard cosmological model, it leaves considerable room for the epoch preceding radiation domination \cite{Allahverdi:2020bys}.
For instance, there is a large degeneracy of models capable of realizing the inflationary paradigm \cite{Martin:2013tda} and of proposed microscopic realizations, as well as of dark matter and dark energy \cite{Cicoli:2023opf}.
Owing to these considerations, it is fair to say that it is not generally established what a ``standard string-cosmological model'' should actually consist of.

The landscape of string solutions is enormous.
However, despite the lack of a precise notion of a measure in theory space, there exist certain features that one may consider as ``typical''.
Progress has been made towards identifying properties that an effective field theory (EFT) coupled to gravity should possess if it admits an ultraviolet (UV) completion \cite{Vafa:2005ui, Palti:2019pca, vanBeest:2021lhn}.
Among others, two can be especially impactful for cosmology.
First of all, whenever a field excursion is large in Planck units, a tower of states is expected to become exponentially light \cite{Ooguri:2006in}, with a rate falling in a specific window \cite{Lee:2019wij, Etheredge:2022opl}.
In fact, large field displacements challenge any EFT, whether a UV-uplift is proposed or not, since super-planckian field excursions raise the problem of UV control of the lagrangian operators \cite{Cicoli:2023opf, Conlon:2024ene}.
Second, in large-field regions, which may be approached over large field excursions, scalar potentials are expected to be steep in Planck units \cite{Ooguri:2018wrx, Bedroya:2019snp, Rudelius:2021oaz, Rudelius:2021azq}.
While there exists a number of caveats to these statements, for the rest of this paper we will consider towers of states and steep potentials as ``typical'' for scalar cosmologies with large field excursions.

With this scenario in mind, a possible perspective reverses the logic by which string compactifications should reproduce closely the standard $\Lambda$CDM model, including the elements that are not uniquely fixed by observations.
In particular, where observations leave the early cosmological history weakly constrained, one may ask which evolution scenario is typical in string compactifications and investigate that as a predictive tool.
This approach has been explored before.
For instance, given the seeming abundance of steep potentials and perturbatively flat moduli directions in string compactifications, refs.~\cite{Conlon:2022pnx, Casas:2024jbw, Apers:2024ffe} analyzed extended kination and tracker epochs in the post-inflationary universe.
Indeed, kination epochs offer novel ways to test string-theoretic models against model-independent bounds \cite{Eroncel:2025bcb}.
An additional motivation to focus on strongly decelerated early epochs is that kination epochs favor a dynamical achievement of a separation of scales between the compactification space and the large external spacetime \cite{Shiu:2023fhb, Andriot:2025cyi}.
Inspired by this approach, here we investigate a scenario in which the scalar potentials are steep and, in addition, excited levels of a tower of states associated with large-field excursions are populated by post-inflationary processes and backreact on the cosmological evolution.
Even though we remain agnostic as to the production mechanism, we imagine the cosmological dynamics as a history of cooling down from high energies, just like for the standard 4-dimensional inflationary scenario \cite{Guth:1980zm, Linde:1981mu, Albrecht:1982wi, Baumann:2022mni}.
If produced with large spatial momentum in the non-compact directions compared to their mass, fields displaced from their minimum behave like radiation.
On the contrary, with low spatial momentum, they can initially be overdamped and effectively frozen by Hubble friction, and subsequently behave as pressure-less matter once their masses are well above the Hubble scale.
At a given production energy, while lighter states may carry sufficiently large momenta in the non-compact directions to behave like radiation, progressively less and less energy is available for such momenta as particles are heavier and heavier, such as for heavy tower states.
Given the potentially large multiplicity of the heavier tower levels, a sizable fraction of the energy stored in the tower may thus be in the form of non-relativistic matter \cite{Rubakov:2001kp, Tenkanen:2019aij, Gonzalo:2022jac}.

The coupled evolution of a rolling modulus and a populated tower can support cosmological stasis, an extended epoch during which the energy-density fractions of several components remain approximately constant despite Hubble dilution \cite{Barrow:1991dn}, in analogy with scaling/tracker solutions \cite{Copeland:1997et}.
(Throughout, we refer to solutions with constant energy fractions as scaling solutions, and to those involving a populated tower as stasis solutions.)
In fact, one may even think that a period of stasis in the early universe is a natural possibility of theories with towers of excited states, if these are populated as the universe cools down from very high energies.
Earlier work introduced cosmological stasis as a stable mixed-component cosmological era \cite{Barrow:1991dn, Dienes:2021woi}, later generalized to include vacuum energy and ``triple stasis'' \cite{Dienes:2023ziv}, and showed that stasis can arise from populations of dynamical scalars undergoing a series of underdamping transitions \cite{Dienes:2024wnu}.
In these constructions, however, the relevant tower scale is treated as time-independent.
Recently, ref.~\cite{Stewart:2026iuh} studied cosmological stasis in coupled-quintessence models with a field-dependent tower mass scale \cite{Wetterich:1994bg, Amendola:1999qq, Amendola:1999er, Billyard:2000bh}, motivated by the dark-dimension scenario \cite{Montero:2022prj, Gonzalo:2022jac}.
In particular, this work identified a radiation tracker sustained by the field dependence of the tower masses.
Although tower decays into radiation were neglected, their inclusion was suggested as a possible mechanism to end stasis in the early universe.
At the same time, ref.~\cite{Huang:2025kpq} instead demonstrated stasis sustained by the decay of a single matter species whose decay rate is regulated by an evolving scalar field, treating the matter mass as constant in the stasis evolution.
This raises a natural question.
Can the decay of a populated tower terminate the very stasis regime sustained by the field dependence of its masses?
As we will show, the answer depends crucially on how the decay rates themselves evolve as the modulus rolls.
In particular, for gravitational decays, the decreasing tower masses make such an exit progressively less efficient.

In this work, we study a rolling modulus, possibly subject to an exponential potential, and populated towers with an exponentially evolving mass gap and mass-dependent decay rates.
As mentioned above, such exponentials are ``typical'' in string compactifications, with slopes belonging to specific intervals.
The populated tower backreacts on the modulus through its mass dependence, and its states can decay into radiation.
At the same time, the modulus itself participates in the total energy budget.
As the broad scope of our interest goes beyond the early observed universe and also includes more generically the dynamical consequences of towers of states in string compactifications, we will work in general dimension $d>2$, assuming that the EFT of interest comes from the compactification of a higher-dimensional theory.
We will show that the backreaction of the populated tower can drive the modulus to roll precisely at the rate required for the coherently-oscillating tower states to track radiation.
Remarkably, in the absence of a potential, the entire mass-slope window suggested by quantum gravity accommodates this solution.
Even a single populated tower level suffices.
Finally, we will show how the interplay between the tower masses and the scalar potential determines whether stasis survives, and illustrate two distinct possibilities in explicit string compactifications.
It turns out that it is only if the potential $V$ and the mass scale $m_n$ scale as $V/V_0 = (m_n/m_{n,0})^d$ that the system can simultaneously store constant non-zero energy fractions in the modulus kinetic energy and potential, the tower, and radiation, for arbitrarily long times.
The radiation tracker itself cannot persist if the potential falls less steeply.
In particular, we will show that, even for arbitrarily steep potentials, populating a tower can radically change the asymptotic energy budget of the universe without affecting its expansion history.

\begin{figure}[htbp]
\centering
\begin{tikzpicture}[scale=1.0,>=stealth,ppoint/.style={circle,minimum size=1.9mm,inner sep=0pt,outer sep=0pt,fill=modulus,draw=white,thick,solid}]

    \colorlet{modulus}{purple!55!blue!86!black}
    \colorlet{tower}{blue!20!teal!78!black}
    \colorlet{radiation}{orange!85!red}

    \begin{scope}[xshift=-150pt]
        \shade[bottom color=modulus!10!white, top color=white,draw=none] (2.55,0) rectangle (6.05,4.1);

        \draw[->] (0,0) -- (8.62,0) node[below]{$\phi$};
        \draw[->] (0,0) -- (0,4.50) node[left]{$m$};

        \node[teal!85!black] at (1.14,4.12){$\sigma_n(t)$};
        \node[tower] at (4.30,4.12){$m_n(\phi) = g_n \, \mu \, \mathrm{e}^{- \kappa_d \alpha \phi}$};

        \draw[densely dotted] (2.55,0) node[below]{$\phi_1$} -- (2.55,0.64);
        \draw[densely dotted] (6.05,0) node[below]{$\phi_2$} -- (6.05,0.32);

        \foreach \n in {1,...,5}{
            \draw[domain=0:1, smooth, dashed, variable=\x, tower!70!white] plot ({2.96+2.68*\x}, {0.64*\n*exp(-ln(2)*\x)});
            \draw[ultra thick, tower] (2.14,{0.64*\n}) -- (2.96,{0.64*\n});
            \draw[ultra thick, tower] (5.64,{0.32*\n}) -- (6.46,{0.32*\n});

            \begin{scope}[shift={(0.25,{0.64*\n})}]
                \draw[black!18] (0,0) -- (1.78,0);
                \draw[domain=0:1, samples=201, smooth, thick, variable=\x, teal] plot ({1.78*\x}, {0.095*sin(720*\n*\x)});
            \end{scope}

            \begin{scope}[shift={(6.57,{0.32*\n})}]
                \draw[black!18] (0,0) -- (1.78,0);
                \draw[domain=0:1, samples=101, smooth, thick, variable=\x, teal] plot ({1.78*\x}, {0.095*sin(360*\n*\x)});
            \end{scope}
        }

        \node[tower] at (2.55,3.56){$\vdots$};
        \node[tower] at (6.05,1.96){$\vdots$};

        \begin{scope}[shift={(6.38,1.86)},rotate=46]
            \draw[->, domain=0:1, samples=121, smooth, thick, variable=\x, radiation] plot ({2.30*\x}, {0.066*sin(2160*\x)}) -- (2.55,0) node[above=2pt]{radiation};
        \end{scope}
        \node[radiation] at (8.6,2.4){$\Gamma_n = \ab c_n \ab^2 \, \dfrac{m_n^{p}(\phi)}{m_{\p,d}^{p-1}}$};
    \end{scope}

    \begin{scope}[xshift=150pt]
        \shade[bottom color=modulus!10!white, top color=white,draw=none] (0.85,0) rectangle (4.25,4.1);

        \draw[->] (0,0) -- (5.12,0) node[below]{$\phi$};
        \draw[->] (0,0) -- (0,4.50) node[left]{$V$};

        \draw[densely dotted] (0.85,0) node[below]{$\phi_1$} -- (0.85,{4.38*exp(-0.56*0.85)});
        \draw[densely dotted] (4.25,0) node[below]{$\phi_2$} -- (4.25,{4.38*exp(-0.56*4.25)});

        \draw[domain=0.12:4.93, smooth, ultra thick, variable=\x, modulus] plot ({\x}, {4.38*exp(-0.56*\x)});
        \node[ppoint] at (0.85,{4.38*exp(-0.56*0.85)}){};
        \node[ppoint] at (4.25,{4.38*exp(-0.56*4.25)}){};

        \node[modulus] at (2.50,4.12){$V(\phi) = \Lambda \, \mathrm{e}^{- \kappa_d \gamma \phi}$};
        \draw[->, thick, modulus] (1.45,2.93) to[out=-51,in=157] (3.55,1.17);
        \node[modulus] at (2.50,2.47){$\phi(t)$};
    \end{scope}

\end{tikzpicture}
\caption{Schematic evolution of the rolling modulus and the populated tower. As the modulus rolls from $\phi_1$ to $\phi_2$ (right), the tower masses decrease exponentially (left). Dashed curves connect the same state at the two field values. The waveforms beside the levels show the oscillations of $\sigma_n(t)$ over equal time intervals. The populated states can decay into radiation with rates $\Gamma_n$.}
\label{fig:rolling-tower}
\end{figure}
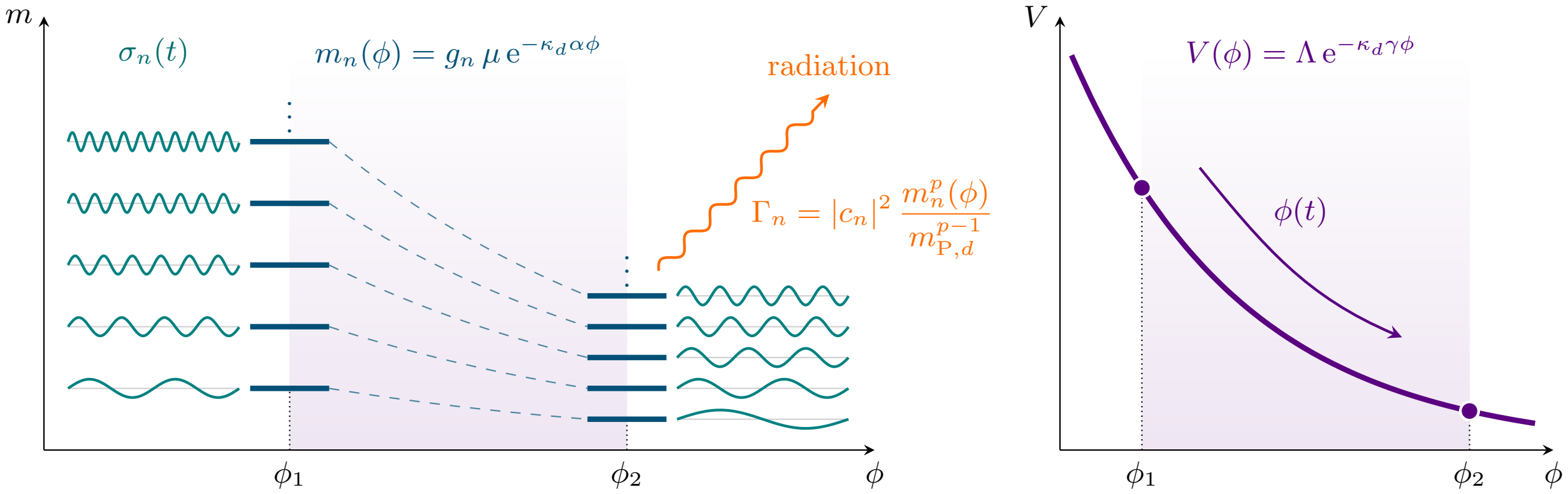

The physical origin of the stasis regime is particularly transparent for radiation, whose energy density $\rho$ scales with the scale factor $a$ as $\rho/\rho_0 = (a_0/a)^d$.
For coherent matter oscillations, which we can average over when they are sufficiently rapid, the energy density stored in each populated tower level evolves as $\smash{\rho_n/\rho_{n,0} = (a_0/a)^{d-1} m_n/m_{n,0}}$.
Therefore, for pressure-less matter to track radiation, the rolling modulus must supply precisely the missing power of the scale factor, i.e.
\begin{equation} \label{radiation tracker: mass scaling}
    \dfrac{m_n(t)}{m_n(t_0)} = \dfrac{a_0}{a}.
\end{equation}
We can prove that this is precisely what the backreaction of the populated tower on the modulus achieves.
On the radiation tracker, the Hubble parameter scales as $H/H_0 = (a_0/a)^{d/2}$. For gravitational decays, as we will show, the decay rates scale as $\Gamma_n/\Gamma_{n,0} = (m_n/m_{n,0})^{d-1}$. Combining these relations with $m_n/m_{n,0}=a_0/a$, we obtain
\begin{equation} \label{radiation tracker: gravitational decays}
    \dfrac{m_n}{m_{n,0}} \dfrac{H_0}{H} = \dfrac{\Gamma_{n,0}}{\Gamma_n} \dfrac{H}{H_0} = \Bigl( \dfrac{a}{a_0} \Bigr)^{\frac{d}{2}-1}.
\end{equation}
Hence, as stasis proceeds, oscillation averaging becomes increasingly accurate and gravitational decays become increasingly inefficient.
In particular, the latter cannot provide a delayed exit from stasis.
We can already understand when a potential can affect a radiation tracker.
Modelling the tower mass gap and potential exponential slopes as $\alpha$ and $\gamma$, respectively, we find $\smash{V/V_0 = (m_n/m_{n,0})^{\gamma/\alpha}}$.
Evaluating the potential on the radiation tracker, we thus find
\begin{equation} \label{radiation tracker: potential fraction}
    \dfrac{V}{H^2} = \dfrac{V_0}{H_0^2} \Bigl( \dfrac{a_0}{a} \Bigr)^{\frac{\gamma}{\alpha} - d}.
\end{equation}
The potential becomes dynamically irrelevant if $\gamma > d \alpha$, and tracks radiation itself if $\gamma = d \alpha$.
We will encounter precisely these two scenarios in the two examples of string compactifications below.

\section{Stasis from field-dependent tower masses} \label{sec.: energy transfers}

We consider a single canonical scalar $\phi$ controlling the mass tower $m_n$ and the decay rate $\Gamma_n$.
While the general scenario involves more than one dynamical scalar at a time, for the class of models we will consider the general attractor behavior is effectively single-field \cite{Shiu:2025ycw}.
For instance, $\phi$ can be the overall volume mode, the higher-dimensional dilaton, or a linear combination thereof.
It is believed that any light tower should always be a Kaluza-Klein (KK) or string-oscillator tower \cite{Lee:2019wij}.

We will consider a tower of states ascribed to scalar fields with mass gaps of the form \cite{Ooguri:2006in}
\begin{equation} \label{mass}
    m_n(\phi) = g_n \, \mu \, \e^{- \kappa_d \alpha \phi},
\end{equation}
where $\smash{\kappa_d = m_{\p,d}^{1-d/2}}$, with $m_{\p,d}$ the $d$-dimensional Planck mass.
Here $n$ labels the levels of the tower and $i_n \in I_n$ the states within a level, so that $\ab I_n \ab$ is the degeneracy of the $n$-th level, while the coefficients $g_n$ control the spacing.
For instance, $g_n = n$ for a KK tower and $\smash{g_n = \sqrt{n}}$ for string oscillator states.
Finally, $\mu$ sets a reference scale, which for KK and string towers we can imagine of order of the $d$-dimensional Planck mass, i.e. $\mu = O(m_{\p,d})$.
Each state corresponds to a
real
scalar field $\smash{\sigma_{n, i_n}}$.
Only a finite subset of the tower is assumed to be populated in any physical application, with the number of populated levels being part of the cosmological initial data.
Unlike in fixed-spectrum stasis \cite{Dienes:2021woi, Dienes:2023ziv, Dienes:2024wnu}, in the model we study the duration of the stasis regime can a priori be infinite, irrespectively of how many tower levels are populated.
This will be discussed in detail below.
According to the combination of the emergent string \cite{Lee:2019wij} and sharpened distance conjecture \cite{Etheredge:2022opl}, it is expected that the rate $\alpha$ is bounded as
\begin{equation} \label{swampland alpha window}
    \dfrac{1}{\sqrt{d-2}} \leq \alpha \leq \dfrac{\sqrt{d-1}}{\sqrt{d-2}}.
\end{equation}

Decays of the tower states into an additional fluid, such as radiation, are not part of the classical action, but their rate can be computed based on semi-classical arguments.
Their specific field dependence is model dependent.
For instance, for gravitational KK modes coupled to brane-localized light fields, the relevant interactions and Feynman rules are known explicitly \cite{Han:1998sg}.
For scalar KK modes, the situation is less universal: the effective $d$-dimensional couplings are controlled by wavefunction overlaps, brane-localized terms and selection rules \cite{Frey:2009qb}.
For towers of perturbative string oscillators, decay rates depend on the state, angular momentum, compactification data and available open/closed-string channels \cite{Chialva:2003hg, Iengo:2006gm, Anchordoqui:2008hi}.
In the absence of an explicit microscopic model, a generic parametrization of the decay rate into the standard-model-like/dark matter sector is
\begin{equation} \label{decay rate}
    \Gamma_n(\phi) = \ab c_n(\phi) \ab^2 \, \dfrac{m_n^{p}(\phi)}{m_{\p,d}^{p-1}},
\end{equation}
for some model-dependent function $c_n(\phi)$ and a power $p$.
A particularly relevant case is that of gravitationally-coupled particles, in which case\footnote{For instance, we can model interactions like $\smash{\mathcal{L}_{\sigma,d} = \kappa_d c \sigma O_d}$, where $\sigma$ is a tower state and $O_d$ is a dimension-$d$ operator.
For example, let us consider $\smash{O_d = (1/2) \, (\der \chi)^2}$, where $\chi$ is a massless field.
The scaling of the decay amplitude $\sigma \to \chi \chi$ is $\smash{\ab \mathcal{M} \ab \sim \kappa_d \ab c \, (p_1 \cdot p_2) \ab}$.
Because $p_\sigma = p_1 + p_2$, with $\smash{(p_\sigma)^2 = - m_\sigma^2}$ and $(p_1)^2=(p_2)^2=0$, we have $\smash{\ab \mathcal{M} \ab \sim \kappa_d \ab c \ab m_\sigma^2}$.
Since the two-body phase space scales as $\smash{m_\sigma^{d-4}}$, the decay rate scales as $\smash{\Gamma \sim \ab \mathcal{M} \ab^2 m_\sigma^{d-5} \sim \kappa_d^2 \ab c \ab^2 m_\sigma^{d-1}}$.
More generally, for interactions of the form $\smash{\mathcal{L}_{\sigma,\Delta} = \kappa_d c \sigma O_\Delta/\Lambda^{\Delta-d}}$, where $O_\Delta$ is an operator of dimension $\Delta$, dimensional analysis gives $\smash{\Gamma \sim \kappa_d^2 \ab c \ab^2 (m_\sigma/\Lambda)^{2(\Delta-d)} m_\sigma^{d-1}}$.
This reproduces the 4-dimensional stasis-literature scaling \cite{Dienes:2021woi}.} \cite{Kane:2015jia}
\begin{equation} \label{gravitational-coupling exponent}
    p=d-1.
\end{equation}
In string compactifications, tree-level matter couplings can depend exponentially on the canonically normalized moduli that roll towards infinite-distance limits \cite{Grana:2003ek, Grimm:2004uq, Jockers:2004yj, Grimm:2004ua, Jockers:2005zy}.
Whether this dependence survives in $c_n(\phi)$ depends on the model-dependent coupling between canonically normalized states.
If, along the trajectory, an exponential dependence survives in $c_n(\phi)$, then its field dependence can be absorbed into a shifted value of $p$.
Therefore, in what follows, we take $c_n$ to be field-independent for each level.

We will consider the dynamical evolution of this interacting system in $d$-dimensional Friedmann-Lemaître-Robertson-Walker (FLRW) spacetime, with cosmological time $t$, scale factor $a$, and Hubble parameter $\smash{H = \dot{a}/a}$.
To incorporate the description of decays, we begin by formulating the equations in terms of fluid dynamics, modelling the decays of the tower states through an effective friction term, where the energy removed from each oscillator is transferred to the fluid.
From a microscopic point of view, this is a non-trivial step that we discuss below.
Although the most obvious decay transfers energy to radiation, for generality we consider a generic perfect fluid with equation-of-state parameter $w$, where radiation would correspond to $w=1/(d-1)$.
Without loss of generality, we assume identical initial field values and velocities within each degenerate level and write $\sigma_{n, i_n} \equiv \sigma_n$, with multiplicity $d_n = \ab I_n \ab$.
A possible way to label energy densities and pressures for $\phi$ and the tower states $\sigma_n$, respectively, is
\begin{subequations}
\begin{align}
    \rho_\phi & = \dfrac{1}{2} \, \dot{\phi}^2 + V, \\
    p_\phi & = \dfrac{1}{2} \, \dot{\phi}^2 - V,
\end{align}
\end{subequations}
where currently we are focusing on the modulus case where $V=0$, and
\begin{subequations}
\begin{align}
    \rho_n & = \dfrac{1}{2} \, \dot{\sigma}_n^2 + \dfrac{1}{2} \, \mu^2 g_n^2 \, \e^{-2 \kappa_d \alpha \phi} \sigma_n^2, \\
    p_n & = \dfrac{1}{2} \, \dot{\sigma}_n^2 - \dfrac{1}{2} \, \mu^2 g_n^2 \, \e^{-2 \kappa_d \alpha \phi} \sigma_n^2,
\end{align}
\end{subequations}
with $\smash{\rho_\sigma = \sum_n d_n \rho_n}$ and $\smash{p_\sigma = \sum_n d_n p_n}$.
Then, the field equations read
\begin{subequations}
\begin{align}
    & \dot{\rho}_\phi + (d-1) H (\rho_\phi + p_\phi) = \kappa_d \alpha (\rho_\sigma - p_\sigma) \dot{\phi}, \label{decaying phi-tower-fluid stasis: phi continuity eq.} \\[1.8ex]
    & \dot{\rho}_n + (d-1) H (\rho_n + p_n) = - \kappa_d \alpha (\rho_n - p_n) \dot{\phi} - \Gamma_n \rho_n, \label{decaying phi-tower-fluid stasis: sigma continuity eq.} \\[1.2ex]
    & \dot{\rho} + (d-1) (1+w) H \rho = \sum_n d_n \Gamma_n \rho_n, \label{decaying phi-tower-fluid stasis: fluid continuity eq.} \\[-1.6ex]
    & H^2 = \dfrac{2 \kappa_d^2}{(d-1)(d-2)} \, [ \rho_\phi + \rho_\sigma + \rho]. \label{decaying phi-tower-fluid stasis: Friedmann eq.}
\end{align}
\end{subequations}
We define $\epsilon = -\dot{H}/H^2$.
These incorporate the tower mass dependence on the field $\phi$, and allow the tower to decay into the constant-$w$ fluid, while fulfilling the total continuity equation
\begin{equation}
    \dot{\rho}_{\mathrm{tot}} + (d-1) H (\rho_{\mathrm{tot}} + p_{\mathrm{tot}}) = 0,
\end{equation}
for $\smash{\rho_{\mathrm{tot}} = \rho_\phi + \rho_\sigma + \rho}$ and $\smash{p_{\mathrm{tot}} = p_\phi + p_\sigma + w \rho}$.
The decay terms $\pm \Gamma_n\rho_{n}$ should be understood as a dissipation term for the energy stored in the $n$th tower level, rather than as a unique microscopic equation for the instantaneous oscillator $\sigma_n$.
Indeed, explicitly, eq.~(\ref{decaying phi-tower-fluid stasis: sigma continuity eq.}) can be written as $\smash{\dot{\sigma}_n [\ddot{\sigma}_n + (d-1) H \dot{\sigma}_n + m_n^2(\phi) \sigma_n] = -\Gamma_n(\phi)\rho_n}$, which is not a regular local oscillator equation at the turning points, where $\smash{\dot{\sigma}_n=0}$ while $\smash{\rho_n \neq 0}$.
One may either solve the time-averaged system, where the underdamped quadratic modes obey $\smash{\langle p_n \rangle \simeq 0}$ and the dissipation term is $\smash{-\Gamma_n \langle \rho_n \rangle}$, or use a phenomenological scalar equation
\begin{subequations}
\begin{align}
    & \ddot{\sigma}_n + [(d-1) H + \Gamma_n] \dot{\sigma}_n + m_n^2(\phi) \sigma_n = 0, \label{decaying phi-tower-fluid stasis: effective sigma field eq.} \\
    & \dot{\rho} + (d-1) (1+w) H \rho = \sum_n d_n \Gamma_n \dot{\sigma}_n^2,
\end{align}
\end{subequations}
which reproduces the dissipation term after averaging, i.e. setting $\smash{\langle \dot{\sigma}_n^2 \rangle \simeq \langle \rho_n \rangle}$.
This is the approach we will follow.

While averaging over the oscillating fields is conceptually standard in cosmology, the case at hand presents a double challenge.
Both the tower masses and the decay rates are time-dependent.
For every mode being averaged, its oscillation time must remain much shorter than both the Hubble time and its decay lifetime.
Concretely, we require
\begin{subequations} \label{averaging hierarchy}
\begin{align}
    \dfrac{m_n}{H} & \gg 1, \label{m_n/H condition} \\
    \dfrac{m_n}{\Gamma_n} & \gg 1. \label{m_n/Gamma_n condition}
\end{align}
\end{subequations}
These inequalities ensure that the Hubble time $t_H=1/H$ and the decay lifetime $\tau_n=1/\Gamma_n$ are both much longer than the characteristic oscillation time $t_n=1/m_n$, i.e. $\smash{t_H \gg t_n}$ and $\smash{\tau_n \gg t_n}$.
Averaging also requires the masses and decay rates to vary slowly over an oscillation.
The evolution of the two ratios $\smash{m_n/H}$ and $\smash{m_n/\Gamma_n}$ determines whether an initially valid averaging approximation remains justified, and we will always verify the fulfillment of ineqs.~(\ref{m_n/H condition}, \ref{m_n/Gamma_n condition}) in the scaling solutions discussed below.

Additionally, the efficiency of decays for the cosmological energy transfer is measured by $\Gamma_n/H$.
As long as
\begin{equation} \label{Gamma_n/H condition}
    \dfrac{\Gamma_n}{H} \ll 1,
\end{equation}
we have $\tau_n\gg t_H$, and only a small fraction of the energy of each populated tower level decays during a Hubble time. This condition is distinct from the averaging hierarchy and is not technically required for every stasis solution: in fact, we will see a specific ``persistent-decay'' class of solutions that have a nonzero constant $\Gamma_n/H$.
However, growth of the ratio $\Gamma_n/H$ can be a source of instability and lead to the depletion of the tower, even while oscillation averaging may still remain valid. Therefore, when studying stasis in the present work, we will also track the evolution of $\Gamma_n/H$, distinguishing solutions that asymptotically satisfy ineq.~(\ref{Gamma_n/H condition}) from those with persistent decays.

\subsection{Heuristics}
To build our intuition, let us begin with the simple case where $\Gamma_n = 0$ and $\rho = 0$ for simplicity.
As we are looking for tracker-like solutions \cite{Copeland:1997et}, in a time-averaged sense, we impose the ansatze
\begin{subequations}
    \begin{align}
        H(t) & = \dfrac{1}{\epsilon t} = \dfrac{1+h(t)}{d-1} \, \dfrac{1}{t}, \\
        \phi(t) & = \phi_0 + \dfrac{1}{\kappa_d} \dfrac{1 - k(t)}{\alpha} \, \ln \dfrac{t}{t_0},
    \end{align}
\end{subequations}
where the functions $h(t) > 0$ and $k(t)$ are not fixed yet.
In a first approximation, we will consider them to be constant, and later we will argue that this approximation is self-consistent.
For simplicity, we also denote $\smash{\ell_n = t_0 \, (k/m_{n}(t_0) t_0)^{1/k}}$.
Then, the solution to eq.~(\ref{decaying phi-tower-fluid stasis: effective sigma field eq.}) is readily seen to be
\begin{equation}
    \sigma_n = \Bigl( \dfrac{t_0}{t} \Bigr)^{h/2} \biggl[ v_n J_{\frac{h}{2k}} \Bigl[\Bigl( \dfrac{t}{\ell_n} \Bigr)^{\! k} \Bigr] + w_n Y_{\frac{h}{2k}} \Bigl[\Bigl( \dfrac{t}{\ell_n} \Bigr)^{\! k} \Bigr] \biggr],
\end{equation}
where $J_\nu$ and $Y_\nu$ are order-$\nu$ Bessel functions of the first and second kind, respectively, and $v_n$ and $w_n$ are integration constants.
For late-enough times $\smash{t/\ell_n \gg 1}$, we find the simple oscillatory form $\smash{\sigma_n \simeq b_n \, (t_0/t)^{(h+k)/2} \lbrace \sin[ (t/\ell_n)^k + \delta_n} + \smash{O(t_0/t)^{k}] \rbrace}$, for some constants $b_n$ and $\delta_n$.
We are now immediately able to see the behaviors
\begin{align}
    \rho_n & = \rho_n(t_0) \, \Bigl( \dfrac{t_0}{t} \Bigr)^{\! 2+h-k} \biggl[ 1 + O\Bigl( \dfrac{t_0}{t} \Bigr)^{\! k} \biggr], \\
    p_n & = \rho_n(t_0) \, \Bigl( \dfrac{t_0}{t} \Bigr)^{\! 2+h-k} \biggl[ \cos \Bigl[2 \Bigl( \dfrac{t}{\ell_n} \Bigr)^{\! k} + 2 \delta_n\Bigr] + O\Bigl( \dfrac{t_0}{t} \Bigr)^{\! k} \biggr].
\end{align}
The leading oscillations from $\smash{\dot{\sigma}_n^2}$ and $\smash{m_n^2 \sigma_n^2}$ exactly cancel out in $\rho_n$ for each individual mode, giving an energy envelope proportional to $1/t^{2+h-k}$, while they induce an oscillating behavior in $p_n$.
This cancellation requires assumptions neither on the number of populated levels nor on the initial phases.
For a solution with a non-zero constant tower fraction, the envelope must scale as $\smash{H^2 = 1/(\epsilon t)^2}$, which requires $h = k$.
To account for oscillations, we should consider the time dependence of $h$ and $k$, but for a scaling solution it is justified to consider them as constant in a time-averaged sense.
If we then replace $\rho_n$ and $p_n$ by their averaged counterparts $\smash{\langle \rho_n \rangle}$ and $\smash{\langle p_n \rangle = 0}$, eqs.~(\ref{decaying phi-tower-fluid stasis: phi continuity eq.}, \ref{decaying phi-tower-fluid stasis: sigma continuity eq.}, \ref{decaying phi-tower-fluid stasis: Friedmann eq.}) require $\smash{h = [(d-1)/(d-2)-\alpha^2]/[(d-1)/(d-2)+\alpha^2]}$.
This forces the ratio
\begin{equation} \label{heuristic-stasis m_n/H}
    \dfrac{m_n(t)}{H(t)} = \dfrac{m_n(t_0)}{H(t_0)} \Bigl( \dfrac{t}{t_0} \Bigr)^{ \frac{\frac{d-1}{d-2}-\alpha^2}{\frac{d-1}{d-2}+\alpha^2}}.
\end{equation}
The condition that ensures an increasing ratio $m_n/H$ is $\smash{\alpha < \sqrt{d-1}/\sqrt{d-2}}$, which is precisely the same upper bound in the window of eq.~(\ref{swampland alpha window}).
The populated modes move progressively deeper into the underdamped regime, and the averaging parameter $H/m_n$ tends to zero.
Consequently, underdamping does not provide a late-time exit from the heuristic solution; rather, the approximation underlying that solution improves with time.
We also observe that the coupling of the field to the tower effectively slows down the field compared to pure kination, analogously to the fluid-tracker solutions that are known to help solve the overshoot problem \cite{Conlon:2022pnx}, although, as we will see below, the field can still roll faster than on a conventional radiation tracker.

Now, we can check what would have happened to the decay rate $\Gamma_n$ if we had not set it to zero.
Assuming the only $\phi$-dependence in $\Gamma_n$ comes from the mass, we immediately find $\smash{\Gamma_n/m_n =  \,[\Gamma_n(t_0)/m_n(t_0)] [m_n(t)/m_n(t_0)]^{p-1}}$.
This flows to zero, confirming the averaging hypothesis. However, whenever the channel is open, it seeds a tiny amount of $\rho$-fluid. To understand whether this decay signals an actual instability of the solution, we can compare the $\epsilon$-parameters associated to the solution, i.e.
\begin{equation}
    \epsilon_\alpha = \dfrac{d-1}{2} \, \Bigl[ 1 + \dfrac{d-2}{d-1} \, \alpha^2 \Bigr],
\end{equation}
and that of the constant-$w$ fluid, i.e. $\epsilon_w = (d-1)(1+w)/2$.
For concreteness, let us consider this to be radiation, with $w=1/(d-1)$.
We see that $\epsilon_\alpha \geq \epsilon_{1/(d-1)}$ whenever $\smash{\alpha \geq 1/\sqrt{d-2}}$.
If $\alpha$ belongs to the window in eq.~(\ref{swampland alpha window}), radiation never redshifts faster than the field-tower fluid in the solution above.
Therefore, we expect the solution found above to be unstable whenever the decay channel exists, with the energy density $\rho$ eventually growing to non-negligible values.
As we will discuss below, in this specific case the actual late-time solution is of the tracker type.
Finally, we observe the ratio
\begin{equation}
    \dfrac{\Gamma_n(t)}{H(t)} = \dfrac{\Gamma_n(t_0)}{H(t_0)} \Bigl(\dfrac{t}{t_0}\Bigr)^{\frac{\frac{d-1}{d-2} - (2p-1)\alpha^2}{\frac{d-1}{d-2} + \alpha^2}}.
\end{equation}
While in principle this can grow, for gravitational decays with $p=d-1$ it does not as long as $\alpha$ belongs to the window in eq.~(\ref{swampland alpha window}).

\subsection{The radiation tracker and its stability} \label{ssec.: linearly-stable solution}

After averaging, the cosmological equations are formally equivalent to those of coupled DM/quintessence models \cite{Wetterich:1994bg, Amendola:1999qq, Amendola:1999er, Billyard:2000bh} plus the inclusion of the decay terms.
To find linearly-stable solutions, we can employ standard dynamical-system methods \cite{Copeland:2006wr}.
A complete analysis is in app. \ref{app.: dynamical-system analysis}.
(This analysis is performed right away including the potential in eq.~(\ref{modulus potential}), and it reduces to the current case of interest in the limit $\gamma \to \infty$.)
Here, we initially focus on the solution we denote $\alpha w$ in app. \ref{app.: dynamical-system analysis} and discuss its physical meaning.
Throughout, we first list the result for general $w \in\; ]0,1[$, and immediately specialize to the radiation case $w=1/(d-1)$.

As it stands, the linearly-stable solution is a field/tower radiation tracker, where the density parameters $\Omega_i = \rho_i/\rho_H$, with $\smash{\rho_H = (d-1)(d-2) H^2/2 \kappa_d^2}$ and $i$ labeling all individual components, take the form
\begin{subequations}
\begin{align}
    \Omega_{\dot{\phi}} & = \dfrac{d-1}{d-2} \dfrac{w^2}{\alpha^2} = \dfrac{1}{d-1} \dfrac{1}{d-2} \dfrac{1}{\alpha^2}, \label{alphaw-solution: Omegaphi} \\
    \Omega_{\sigma} & = \dfrac{d-1}{d-2}  \dfrac{w(1-w)}{\alpha^2} = \dfrac{1}{d-1} \dfrac{1}{\alpha^2}, \label{alphaw-solution: Omegasigma} \\
    \Omega_{\rho} & = 1 - \dfrac{d-1}{d-2} \dfrac{w}{\alpha^2} = 1 - \dfrac{1}{d-2} \dfrac{1}{\alpha^2}. \label{alphaw-solution: Omegarho}
\end{align}
\end{subequations}
For $d=4$ and $w=1/3$, this reproduces the ``KRD solution'' of ref.~\cite{Stewart:2026iuh}.
The different stability properties follow from the inclusion in that work of an additional uncoupled pressure-less fluid, whose energy fraction grows as $a/a_0$ on the radiation tracker.
In particular, for any reference time $t_0$ in the stasis regime, we may write the individual tower abundances as
\begin{equation} \label{decaying phi-tower-fluid stasis: Omegan}
    \Omega_n = \dfrac{\Omega_n(t_0)}{\Omega_\sigma(t_0)} \dfrac{d-1}{d-2} \dfrac{w(1-w)}{\alpha^2} = \dfrac{\Omega_n(t_0)}{\Omega_\sigma(t_0)} \dfrac{1}{d-1} \dfrac{1}{\alpha^2}.
\end{equation}
This solution exists, with non-negative fluid energy, for $\smash{\alpha^2 \geq [(d-1)/(d-2)]w = 1/(d-2)}$, which is true as long as $\alpha$ belongs to the window in eq.~(\ref{swampland alpha window}).
The expansion rate is fixed by
\begin{equation} \label{decaying phi-tower-fluid stasis: epsilon}
    \epsilon_{\alpha w} = (d-1) \, \dfrac{1+w}{2} = \dfrac{d}{2},
\end{equation}
which indicates that the total system tracks the perfect fluid.
The tower masses in Hubble units scale as
\begin{equation} \label{decaying phi-tower-fluid stasis: m/n tracker solution}
    \dfrac{m_n}{H} = \dfrac{m_n(t_0)}{H(t_0)} \, \Bigl(\dfrac{t}{t_0}\Bigr)^{\frac{1-w}{1+w}} = \dfrac{m_n(t_0)}{H(t_0)} \, \Bigl(\dfrac{t}{t_0}\Bigr)^{1 - \frac{2}{d}}.
\end{equation}
The ratio $\smash{H/m_n}$ evolves towards zero whenever $d>2$.
At the same time, although formally the stable solution is such that $\Gamma_n/H = 0$, we can see more explicitly that any decay rate in Hubble units evolves on the solution as
\begin{equation} \label{decaying phi-tower-fluid stasis: Gamma/H}
    \dfrac{\Gamma_n}{H} = \dfrac{\Gamma_n(t_0)}{H(t_0)} \Bigl( \dfrac{t}{t_0} \Bigr)^{1-\frac{2 p w}{1+w}} = \dfrac{\Gamma_n(t_0)}{H(t_0)} \Bigl( \dfrac{t}{t_0} \Bigr)^{1 - \frac{2 p}{d}}.
\end{equation}
This means that $\Gamma_n/H$ flows to zero whenever $\smash{p > (1+w)/(2w) = d/2}$.
For instance, for the gravitational decay above, i.e.  $p=d-1$, this is always the case for $d>2$.
We can also write
\begin{equation}
    \dfrac{m_n}{\Gamma_n} = \dfrac{m_n(t_0)}{\Gamma_n(t_0)} \Bigl( \dfrac{t}{t_0} \Bigr)^{2 \frac{(p-1) w}{1+w}} = \dfrac{m_n(t_0)}{\Gamma_n(t_0)} \Bigl( \dfrac{t}{t_0} \Bigr)^{\frac{2}{d} (p-1)}.
\end{equation}
The ratio $\smash{m_n/\Gamma_n}$ increases whenever $p>1$.

\subsection{Comparison with fixed-mass stasis scenarios} \label{ssec.: comparison with time-independent stasis realizations}

By definition, an exit from stasis requires a departure from constant energy fractions.
For convenience, we observe that a solution to the time-averaged version of eq.~(\ref{decaying phi-tower-fluid stasis: sigma continuity eq.}) can be written as
\begin{equation} \label{exit integrated continuity}
    \dfrac{\rho_n(t)}{\rho_n(t_0)} = \dfrac{m_n(t)}{m_n(t_0)} \Bigl( \dfrac{a(t_0)}{a(t)} \Bigr)^{d-1} \e^{- \Delta_n(t, t_0)},
\end{equation}
where we have defined
\begin{equation}
    \Delta_n(t, t_0) = \int_{t_0}^t \Gamma_n(s) \, \de s.
\end{equation}
The exponential measures the energy density depletion relative to evolution without decay.
For instance, along the stable field/tower radiation tracker, according to eqs.~(\ref{decaying phi-tower-fluid stasis: epsilon}, \ref{decaying phi-tower-fluid stasis: Gamma/H}), we find $\smash{\Delta_n(\infty,t_0) = [\Gamma_n(t_0)/H(t_0)]/(p-d/2) < \infty}$ as long as $p>d/2$.
This confirms that any finite initial decay rate $\Gamma(t_0)/H(t_0)$ produces only a finite additional energy depletion.

In the 4d matter-radiation construction of ref.~\cite{Dienes:2021woi}, where there is no rolling field, the masses and decay rates are time-independent, and each state in the tower is treated from the outset as a pressureless perfect fluid.
Given the total matter and radiation density parameters $\Omega_\M = \sum_n \Omega_n$, and $\Omega_\rad$, cosmological stasis is defined by the condition $\smash{\dot{\Omega}_\M = \dot{\Omega}_\rad = 0}$, with $\smash{\epsilon = 2-\Omega_\M/2}$, and
\begin{subequations}
\begin{align}
    \Omega_n & = \Omega_n(t_0) \Bigl( \dfrac{t}{t_0} \Bigr)^{2(1 - \frac{3}{4 - \Omega_\M})} \, \e^{- \Gamma_n (t-t_0)}, \\
    \sum_n \Gamma_n \Omega_n & = H \Omega_\M \Omega_\rad.
\end{align}
\end{subequations}
In particular, we may write $\smash{\Delta_n(t,t_0) = \Gamma_n (t-t_0)}$.
Even though the total matter fraction $\Omega_\M$ remains approximately constant, the individual contributions evolve over time, with the more rapidly decaying states supplying radiation first, followed by longer-lived states.
This sequence, however, ends when the longest-lived states are depleted.
In other words, in these constructions the sustaining of the stasis regime is supplied by the various levels that successively provide novel sources of energy transfer into the radiation fluid.
This is qualitatively different from the constant $\Omega_n$-behavior in eq.~(\ref{decaying phi-tower-fluid stasis: Omegan}).

The triple-stasis construction of ref.~\cite{Dienes:2023ziv} combines a transition from a vacuum-like sector into matter with subsequent decay into radiation. A modelization of this appears in ref.~\cite{Dienes:2024wnu}, where the tower is treated microscopically as constituted of oscillating scalars, with time-independent masses.
Here, again, stasis is maintained by successive transitions from overdamped to oscillatory evolution.
The conventional transition condition is $3 H = 2 m_n$: for $3 H > 2 m_n$, the states are approximately overdamped, thus effectively behaving like a cosmological constant, while for $3 H < 2 m_n$, the states are underdamped, thus oscillating and effectively behaving like pressureless matter.
As $H$ decreases, progressively lighter states cross this threshold.
A finite tower ends this supply when the transition reaches its lightest populated state.
In the triple-stasis construction, even after all states have become underdamped, by construction we now have
\begin{subequations}
\begin{align}
    \dfrac{m_n}{H} & = \dfrac{m_n(t_0)}{H(t_0)} \dfrac{t}{t_0}, \\
    \dfrac{m_n}{\Gamma_n} & = \dfrac{m_n(t_0)}{\Gamma_n(t_0)}.
\end{align}
\end{subequations}
While the ratio $H/m_n$ flows to zero, the energy stored in each level undergoes an exponential damping as a consequence of the time-independence of $\Gamma_n$. However, the finite extent of the populated spectrum can terminate the sequence of energy transfers supporting stasis.

In the string-theoretic stasis model described above, none of the already-oscillating tower levels needs a continuing supply of newly oscillating levels.
A finite number of populated levels, therefore, does not impose a final underdamping transition at which this stasis solution must end.
Generically, initially-overdamped levels may still cross into oscillatory evolution as $m_n/H$ grows, but a continual supply of newly-underdamped levels is not required to sustain the stasis regime.
The key to this qualitatively distinctive feature is the field-dependence of both the masses $m_n$ and the decay rates $\Gamma_n$: the mass dependence sustains the stasis, while the decay-rate dependence determines whether decays can end it.
Moreover, with time-independent masses, each tower level behaves like pressureless matter without any additional energy transfer, which causes it to necessarily redshift more slowly than radiation, thereby affecting the duration of an epoch where $\Omega_\M$ and $\Omega_\rad$ can remain constant.

A different comparison is provided by ref.~\cite{Huang:2025kpq}, where a rolling scalar regulates the decay rate of a single matter species. That model does not require a sequence of tower states. Its proposed exits occur when an additional contribution to the coupling or to the scalar potential changes the evolution of the decay rate. In contrast to this, the present model has a modulus that sets the tower masses and carries a finite fraction of the total energy, and on the attracting solutions the decays become negligible.
In ref.~\cite{Stewart:2026iuh}, the growth of the uncoupled baryon fraction provides an exit from the radiation tracker, although the subsequent evolution is incompatible with the standard cosmological history.
An alternative exit through tower decays is suggested there.
Here, we explicitly include this energy transfer and determine under which conditions it can destabilize stasis.

\section{Stasis and the landscape} \label{sec.: stasis and the landscape}

After building up our intuition in the absence of a potential for the field $\phi$, we now include it.
For fields traversing large distances, a typical (in the sense discussed before) potential is of exponential form \cite{Ooguri:2018wrx, Hebecker:2018vxz, Grimm:2019ixq}, i.e.
\begin{equation} \label{modulus potential}
    V(\phi) = \Lambda \, \e^{- \kappa_d \gamma \phi},
\end{equation}
with $\Lambda>0$ and $\gamma>0$, while keeping the masses and decay rates in eqs.~(\ref{mass}, \ref{decay rate}).
If the potential fulfills the asymptotic versions of the transplanckian censorship and strong de Sitter conjectures \cite{Rudelius:2021oaz, Rudelius:2021azq, Bedroya:2019snp}, then we have $\smash{\gamma \geq \gamma_d = 2/\sqrt{d-2}}$.
Another important value is $\smash{\theta_d = 2 \sqrt{d-1}/\sqrt{d-2}}$.
In the absence of a fluid or a populated tower allowing for a tracker solution, a solution with $\smash{\gamma \geq \theta_d}$ would asymptote towards pure kination.

\begin{figure}[H]
    \centering

    \begin{tikzpicture}[xscale=8.65,yscale=2.00,every node/.style={font=\normalsize}]

    \draw[dotted, ultra thick, teal] (0.707106781,0) -- (0.707106781,1.414213562);
    \node[below] at (0.707106781,0) {$\dfrac{1}{\sqrt{d-2}}$};
    \draw[dotted, ultra thick, teal] (1.224744871,0) -- (1.224744871,2.449489743);
    \node[below] at (1.224744871,0) {$\dfrac{\sqrt{d-1}}{\sqrt{d-2}}$};
    \draw[dotted] (0,1.414213562) -- (0.707106781,1.414213562);
    \node[left] at (0,1.414213562){$\gamma_d$};
    \draw[dotted] (1.55,2.449489743) -- (0,2.449489743);
    \node[left] at (0,2.449489743){$\theta_d$};
    \draw[->] (0,0) -- (1.65,0) node[below] {$\alpha$};
    \draw[->] (0,0) -- (0,4.5) node[left] {$\gamma$};
    \node[below left] at (0,0) {$0$};
    
    \draw[ultra thick, teal, opacity=0.65] (0.707106781,2.828427125) -- (0.707106781,1.414213562) --  (1.224744871,2.449489743) -- (1.224744871,4.5);

    \draw[name path = C1, smooth, samples=100, variable=\a, opacity=0]
        (0,0) -- plot[domain=0.316227766:0.5] ({\a}, {(\a+sqrt((\a)^2+12))/2}) -- (1.55,2);
    \draw[name path = czero, domain=0:1.55, variable=\a, opacity=0] plot ({\a}, {0});
    \tikzfillbetween[of = C1 and czero]{orange,opacity=0.12};

    \draw[name path = C2, opacity=0] (0.5,2) -- (1.125,4.5) -- (1.55,4.5);
    \draw[name path = cfluid, opacity=0] (0.5,2) -- (1.55,2);
    \tikzfillbetween[of = C2 and cfluid]{blue!35!cyan,opacity=0.18};

    \draw[name path = C3, smooth, samples=100, variable=\a, opacity=0]
        plot[domain=0.316227766:0.5] ({\a}, {(\a+sqrt((\a)^2+12))/2}) -- (0.707106781,2.828427125);
    \draw[name path = C4, smooth, samples=100, variable=\a, opacity=0]
        (0.316227766,1.897366596) -- plot[domain=0.547722558:0.707106781] ({\a}, {\a+1.5/\a});
    \tikzfillbetween[of = C3 and C4]{green!50!teal,opacity=0.12};

    \draw[name path = C5, smooth, samples=100, variable=\a, opacity=0]
        plot[domain=0.547722558:0.707106781] ({\a}, {\a+1.5/\a});
    \draw[name path = t, opacity=0] (0.547722558,4.5) -- (0.707106781,4.5);
    \tikzfillbetween[of = C5 and t]{yellow!85!red!95!black,opacity=0.35};

    \fill[teal,opacity=0.18]
        (0.707106781,2.828427125) -- (0.707106781,4.5) -- (1.125,4.5) -- cycle;

    \fill[preaction={fill=gray,fill opacity=0.20,draw=none},pattern=dots,pattern color=gray!70]
        (0,0) -- (1.55,0) -- (1.55,3.10) -- cycle;

    \fill[preaction={fill=gray,fill opacity=0.20,draw=none},pattern=dots,pattern color=gray!70]
        (0,0) -- (1.55,0)
        -- plot[domain=1.55:0.5, smooth, samples=100, variable=\a]
            ({\a}, {1/\a})
        -- plot[domain=0.5:0.316227766, smooth, samples=100, variable=\a]
            ({\a}, {(\a+sqrt((\a)^2+12))/2})
        -- cycle;

    \fill[preaction={fill=gray,fill opacity=0.20,draw=none},pattern=dots,pattern color=gray!70]
        (0.316227766,1.897366596) -- (0.408248290,2.449489743)
        -- plot[domain=0.408248290:0.5, smooth, samples=100, variable=\a]
            ({\a}, {1/\a})
        -- plot[domain=0.5:0.316227766, smooth, samples=100, variable=\a]
            ({\a}, {(\a+sqrt((\a)^2+12))/2})
        -- cycle;


    \draw[thick,magenta] (0,0) -- (0.547722558,3.286335348) node[pos=0.24,above,rotate=56.2,font=\scriptsize] {$\gamma = 2(d-1)\alpha$};
    \draw[thick,magenta] (0.547722558,3.286335348) -- (0.547722558,4.5) node[above,font=\scriptsize] {$\alpha = \dfrac{1}{\sqrt{2d-3}} \dfrac{\sqrt{d-1}}{\sqrt{d-2}}$};
    \draw[domain=0.316227766:0.5, smooth, samples=100, variable=\a, thick, magenta] plot ({\a}, {(\a+sqrt((\a)^2+12))/2});
    \draw[thick,magenta] (0.5,2) -- (1.55,2) node[right,font=\scriptsize] {$\gamma = \dfrac{\sqrt{2d}}{\sqrt{d-2}}$};
    \draw[ultra thick,purple] (0.5,2) -- (1.125,4.5) node[pos=0.40,below,rotate=44.8,font=\small] {$\gamma = d \alpha$} node[above] {$\alpha \gamma w$};
    \draw[domain=0.547722558:0.707106781, smooth, samples=100, variable=\a, thick, magenta]
        plot ({\a}, {\a+1.5/\a});
    \draw[thick,magenta] (0.707106781,2.828427125) -- (0.707106781,4.5);

    \draw[thick,dashed,gray] (0,0) -- (1.55,3.10);
    \node[gray,above,rotate=24] at (1.40,2.80) {$\gamma=2\alpha$};

    \draw[domain=0.408248290:1.55, smooth, samples=150, variable=\a, thick, dashdotted, gray] plot ({\a}, {1/\a});
    \node[gray,below,rotate=90] at (1.55,0.68) {$\gamma = \dfrac{2}{d-2} \dfrac{1}{\alpha}$};

    \node[magenta,rotate=8,scale=0.90,font=\scriptsize] at (0.410,1.80) {$\gamma(\gamma-\alpha) \!=\! 2 \tfrac{d-1}{d-2}$};
    \node[magenta,rotate=-34,scale=0.79,font=\scriptsize] at (0.600,2.94) {$\alpha(\gamma-\alpha) \!=\! \tfrac{d-1}{d-2}$};

    \node[orange, align=center] at (0.74,1.79) {$\epsilon_\gamma = \dfrac{d-2}{4} \, \gamma^2$};
    \node[blue!35!cyan, align=center] at (0.965926,2.85) {$\epsilon_{\gamma w} = \dfrac{d}{2}$};
    \node[green!50!teal, align=center] at (0.30,3.10) {$\epsilon_{\alpha \gamma} = \dfrac{d-1}{2} \dfrac{\gamma}{\gamma-\alpha}$};
    \node[yellow!85!red!95!black, align=center] at (0.30,4.00) {$\epsilon_{\alpha} = \dfrac{d-1}{2} \Bigl[ 1 + \dfrac{d-2}{d-1} \alpha^2 \Bigr]$};
    \node[teal, align=center] at (0.82,4.15) {$\epsilon_{\alpha w} = \dfrac{d}{2}$};

    \node[circle,fill=black,draw=black,thick,inner sep=0pt,minimum size=3.5pt] at ({sqrt(2/3)},{18/sqrt(24)}) {};
    \node[left=2pt,font=\small, align=center] at ({sqrt(2/3)},{18/sqrt(24)}) {octic \\ GKP};
    \node[circle,fill=black,draw=black,thick,inner sep=0pt,minimum size=3.5pt] at (1,4) {};
    \node[below right=-4pt,font=\small,align=center] at (1,4) {type-I circle \\ Scherk-Schwarz};

    \node at (1.725,0) {$\cdots$};
    \draw[ultra thick,orange] (1.80,0) -- (1.80,2);
    \draw[ultra thick,blue!35!cyan] (1.80,2) -- (1.80,4.5);
    \draw[thick, magenta] (1.79,2) -- (1.81,2);
    \node[below] at (1.80,0) {$\alpha = \infty$};

    \end{tikzpicture}

    \caption{This plot depicts the linearly-stable scaling solutions with asymptotically-vanishing decay rates $\Gamma_n/H = 0$ in the region $\smash{\alpha>0}$ and $\smash{\gamma>0}$, for gravitational decays into radiation, i.e. with $\smash{w=1/(d-1)}$ and $\smash{p=d-1}$.
    Labels refer to general $d$, but the plot is drawn for $d=4$.
    The colors orange, cyan, teal, yellow and green correspond to the different kinds of linearly-stable solutions, and white denotes absence of a
    linearly-stable solution with formally $\smash{\Gamma_n/H=0}$.
    Along the purple boundary $\smash{\gamma = d \alpha}$, a continuous family of scaling solutions with $\smash{\epsilon = d/2}$ interpolates between the neighboring branches.
    The grey shading below the dashed line $\smash{\gamma=2\alpha}$ indicates eventual failure of the tower averaging prescription due to a decreasing ratio $\smash{m_n/H}$.
    On the other hand, for the gravitational decay power considered here, the ratio $\smash{m_n/\Gamma_n}$ increases throughout all coloured regions, thus introducing no additional failure boundary.
    An additional greying-out removes regions below the dot-dashed curve $\smash{\gamma=2/[(d-2)\alpha]}$, which mark a growing ratio $\smash{H/\Lambda_\s}$ that eventually violates an initially valid cutoff hierarchy.
    The dotted verticals delimit the slope window motivated by the sharpened distance and emergent string conjectures.
    The existence region of the persistent-decay  $\smash{\alpha w \Gamma}$-solution is $\smash{\alpha > \sqrt{d-1} / \sqrt{d-2} \sqrt{2d-3}}$.
    The black dots identify the two string compactifications presented as examples.
    For comparison, the coloured vertical line on the right depicts the attracting solutions in the absence of a populated tower, formally corresponding to the $\smash{\alpha \to \infty}$ limit of the coloured regions at fixed $\gamma$.}
    \label{fig.: stasis critical-point classification}
\end{figure}
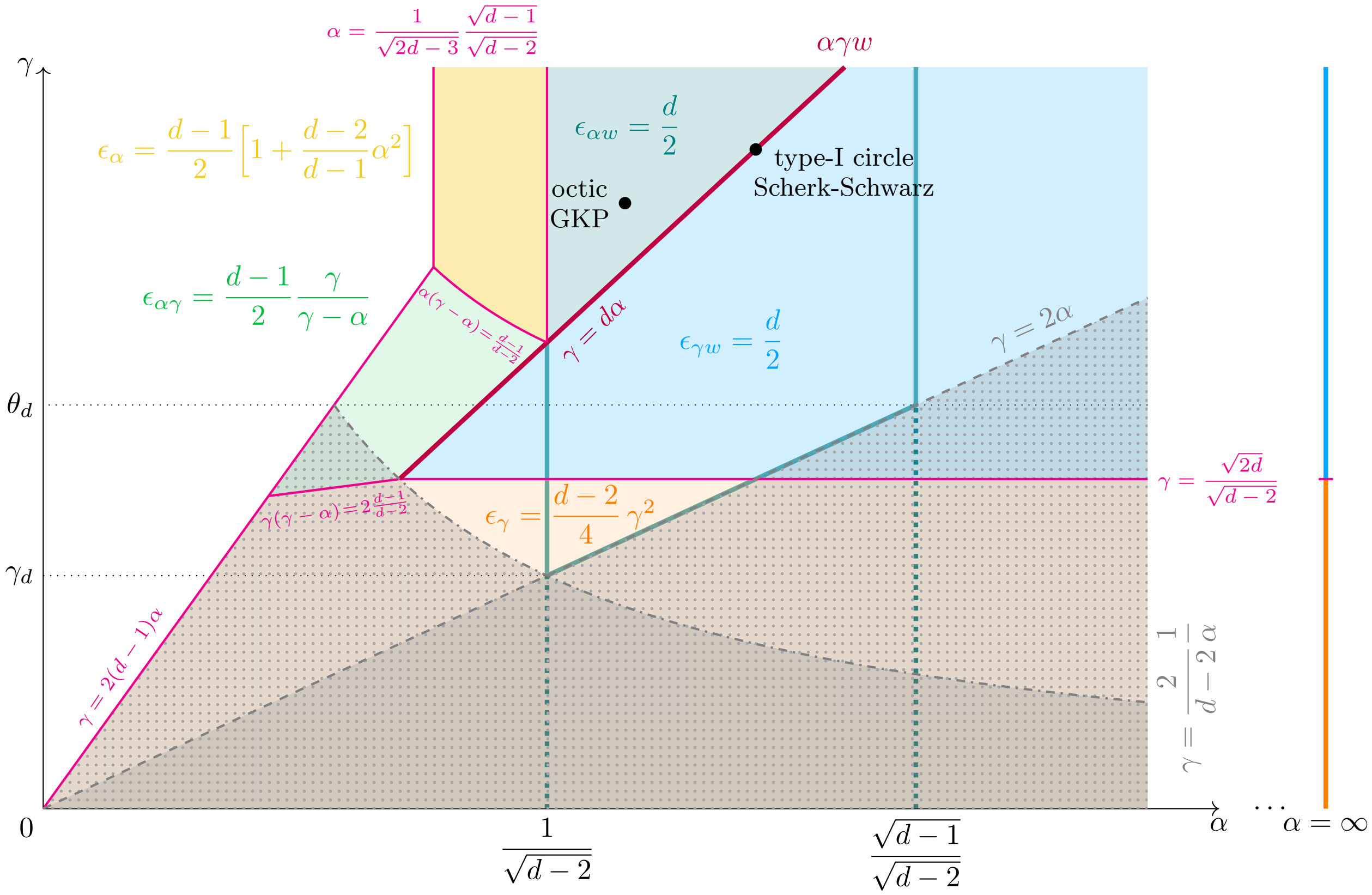

A detailed discussion of all the scaling solutions, depending on the relative magnitudes of $\alpha$, $\gamma$, $w$ and $p$, is relegated to app. \ref{app.: dynamical-system analysis}: in particular, all energy abundances and existence conditions are listed explicitly in tables \ref{tab.: appendix conservative critical points} and \ref{tab.: appendix eigenvalues}.
Here, we focus on the physical interpretation of the results.
In fig. \ref{fig.: stasis critical-point classification}, we illustrate the various linearly-stable solutions in the $(\alpha, \gamma)$-parameter space for the physically motivated case of gravitational decays into radiation, i.e. $p=d-1$ and $w=1/(d-1)$.
In particular, we distinguish two general families of solutions.
\begin{itemize}
    \item There are solutions that formally correspond to an asymptotically vanishing ratio $\smash{\Gamma_n/H = 0}$.
    When linearly stable, these evolve towards fulfilling the condition in ineq.~(\ref{Gamma_n/H condition}) better and better.
    We can label these various solutions by $\alpha$, $\gamma$, and $w$, where $\alpha$ indicates the presence of a populated tower, i.e. $\Omega_\sigma > 0$, $w$ indicates a nonzero fluid energy fraction, i.e. $\Omega_\rho > 0$, and $\gamma$ indicates a nonvanishing potential energy fraction, i.e. $\Omega_V > 0$.
    The $\alpha$-, $\alpha w$-, $\alpha \gamma$-, and $\alpha \gamma w$-solutions correspond to tower stasis, while the $\gamma$- and $\gamma w$-solutions are tower-free.
    Importantly, we need to check the fulfillment of the oscillator-averaging conditions in ineqs.~(\ref{m_n/H condition}, \ref{m_n/Gamma_n condition}) independently of the analysis of linear stability.
    In particular, for $\smash{\gamma w = (1+w) \alpha}$, there exists a continuous family of $\alpha \gamma w$-solutions, discussed in app. \ref{app.: dynamical-system analysis}.
    For decay into radiation, this is precisely the case $\gamma=d\alpha$ identified above.
    Interestingly, for $d=4$, the resulting quartic dependence of the potential on the tower mass scale is also the one suggested by the dark-dimension scenario \cite{Montero:2022prj}.

    In the $\alpha$-window of eq. (\ref{swampland alpha window}), and for gravitational decays into radiation, i.e. $w=1/(d-1)$ and $p=d-1$, the only two possible linearly-stable stasis scenarios are the $\alpha w$-solution, with the abundances in eqs.~(\ref{alphaw-solution: Omegaphi}, \ref{alphaw-solution: Omegasigma}, \ref{alphaw-solution: Omegarho}), and the marginal $\alpha \gamma w$-solution, with
    \begin{subequations}
    \begin{align}
        \Omega_{\dot{\phi}} & = \dfrac{d-1}{d-2} \dfrac{w^2}{\alpha^2} = \dfrac{1}{d-1} \dfrac{1}{d-2} \dfrac{1}{\alpha^2}, \label{alphagammaw-solution: Omegaphi} \\
        \Omega_{\sigma} & = \dfrac{d-1}{d-2}  \dfrac{w(1-w)}{\alpha^2} - \dfrac{1+w}{w} \, \Omega_V = \dfrac{1}{d-1} \dfrac{1}{\alpha^2} - d \Omega_V, \label{alphagammaw-solution: Omegasigma} \\
        \Omega_{\rho} & = 1 - \dfrac{d-1}{d-2} \dfrac{w}{\alpha^2} + \dfrac{1}{w} \, \Omega_V = 1 - \dfrac{1}{d-2} \dfrac{1}{\alpha^2} + (d-1) \Omega_V,
        \label{alphagammaw-solution: Omegarho}
    \end{align}
    \end{subequations}
    with $\Omega_V$ free to vary as long as all abundances are non-negative, i.e. $\smash{0<\Omega_V<1/[d(d-1)\alpha^2]}$, with the endpoints corresponding to the $\alpha w$- and $\gamma w$-solutions, respectively.
    In both cases, despite a different universe composition, the expansion corresponds to $\epsilon = d/2$.
    \item Additionally, there exists a class of solutions, labelled as $\alpha w \Gamma$-solutions, which instead corresponds to a non-zero constant ratio $\smash{\Gamma_n/H}$.
    These solutions have a vanishing potential energy fraction and can be shown to be always saddle solutions.\footnote{It is only for the specific exponent $\smash{p=\gamma/(2\alpha)}$ that the ratio $\Gamma_n/\sqrt{V}$ is field-independent, allowing for additional $\alpha \gamma w \Gamma$-solutions, which we do not investigate here.}
    Nonetheless, they play a noteworthy role in our discussion because they are qualitatively different from the other unstable solutions.
    Indeed, a constant ratio $\smash{\Gamma_n/H}$ does not necessarily fulfill ineq.~(\ref{Gamma_n/H condition}), although the averaging conditions in ineqs.~(\ref{m_n/H condition}, \ref{m_n/Gamma_n condition}) may still hold.
    A constant non-zero $\smash{\Gamma_n/H}$ indicates a form of persistent tower decay.
    The fractional energy transferred to the fluid per Hubble time is $\smash{\sum_n (\Gamma_n/H) \, \Omega_n}$, which remains constant and non-zero throughout stasis.
\end{itemize}
As mentioned, all these solutions are of the scaling/tracker type,
where all non-zero energy-densities scale as inverse squares in cosmological time, remaining in precise exact respective proportions with each other at, formally, arbitrarily-late times, with constant $\epsilon$.
Among all solutions, the general principle is that smaller $\epsilon$ favors linear stability because the energy density dilutes more slowly.
For distinct solutions with the same $\epsilon$, one must additionally compare whether a component that is absent from either solution would grow on that background.
For $\Gamma/H>0$, decays replenish the fluid and can lower $\epsilon$ without stabilizing the solution, as in the $\alpha w\Gamma$-solution.
In all linearly-stable solutions,
there is always energy density stored in the field kinetic energy, i.e. $\smash{\Omega_{\dot{\phi}} = \dot{\phi}^2/2 \rho_H > 0}$, but the other energy components, including $\smash{\Omega_V = V/\rho_H}$, may be positive or vanishing.

Of course, in all cases, the oscillator-averaged description remains valid
throughout the lifetime of a stable solution
only if the ratios $H/m_n$ and $\Gamma_n/m_n$ do not grow, according to ineqs.~(\ref{m_n/H condition}, \ref{m_n/Gamma_n condition}).
Below, we list the value of these ratios for all possible linearly-stable solutions and for the $\alpha w \Gamma$-solution, again reporting first the result for general $w$, and then specializing it to the radiation case $w=1/(d-1)$.
With the origin of cosmic time chosen so that $H=1/(\epsilon t)$ on each scaling background, the two ratios required for oscillation averaging evolve as
\begin{subequations}
\begin{align}
    \dfrac{m_n(t)}{m_n(t_0)} \dfrac{H(t_0)}{H(t)} & =
    \begin{cases}
        \displaystyle \Bigl(\dfrac{t}{t_0}\Bigr)^{\frac{\frac{1}{4} \theta_d^2 - \alpha^2}{\frac{1}{4} \theta_d^2 + \alpha^2}}, & \quad \alpha, \\[2.0ex]
        \displaystyle \Bigl(\dfrac{t}{t_0}\Bigr)^{\frac{1-w}{1+w}} = \Bigl(\dfrac{t}{t_0}\Bigr)^{1 - \frac{2}{d}}, & \quad \alpha w, \alpha \gamma w, \\[2.0ex]
        \displaystyle \Bigl(\dfrac{t}{t_0}\Bigr)^{1-\frac{2\alpha}{\gamma}}, & \quad \gamma, \gamma w, \alpha \gamma, \\[2.0ex]
        \displaystyle \Bigl(\dfrac{t}{t_0}\Bigr)^{1 - \frac{1}{p}}, & \quad \alpha w \Gamma,
    \end{cases} \label{mass to Hubble ratio} \\
    \dfrac{m_n(t)}{m_n(t_0)} \dfrac{\Gamma_n(t_0)}{\Gamma_n(t)} & =
    \begin{cases}
        \displaystyle \Bigl(\dfrac{t}{t_0}\Bigr)^{2 \frac{(p-1) \alpha^2}{\frac{1}{4} \theta_d^2 + \alpha^2}}, & \quad \alpha, \\[2.0ex]
        \displaystyle \Bigl(\dfrac{t}{t_0}\Bigr)^{\frac{2(p-1)w}{1+w}} = \Bigl(\dfrac{t}{t_0}\Bigr)^{2 \frac{p-1}{d}}, & \quad \alpha w, \alpha \gamma w, \\[2.0ex]
        \displaystyle \Bigl(\dfrac{t}{t_0}\Bigr)^{2 \frac{(p-1)\alpha}{\gamma}}, & \quad \gamma, \gamma w, \alpha \gamma, \\[2.0ex]
        \displaystyle \Bigl(\dfrac{t}{t_0}\Bigr)^{1 - \frac{1}{p}}, & \quad \alpha w \Gamma,
    \end{cases} \label{mass to decay ratio}
\end{align}
\end{subequations}
and
\begin{equation} \label{decay to Hubble ratio}
    \dfrac{\Gamma_n(t)}{\Gamma_n(t_0)} \dfrac{H(t_0)}{H(t)} =
    \begin{cases}
        \displaystyle \Bigl(\dfrac{t}{t_0}\Bigr)^{\frac{\frac{1}{4} \theta_d^2 - (2p-1)\alpha^2}{\frac{1}{4} \theta_d^2 + \alpha^2}}, & \quad \alpha, \\[2.0ex]
        \displaystyle \Bigl(\dfrac{t}{t_0}\Bigr)^{1-\frac{2pw}{1+w}} = \Bigl(\dfrac{t}{t_0}\Bigr)^{1-\frac{2p}{d}}, & \quad \alpha w, \alpha \gamma w, \\[2.0ex]
        \displaystyle \Bigl(\dfrac{t}{t_0}\Bigr)^{1-\frac{2p\alpha}{\gamma}}, & \quad \gamma, \gamma w, \alpha \gamma, \\[2.0ex]
        \displaystyle 1, & \quad \alpha w \Gamma.
    \end{cases}
\end{equation}
For the $\alpha$-solution, $m_n/H$ would only decrease when $\alpha>\theta_d/2$, which does not overlap with the parameter-space region corresponding to a linearly-stable $\alpha$-solution.
For the $\alpha w$- and $\alpha w \Gamma$-solutions, the ratio is always increasing as long as $d>2$ and $p>1$, respectively.
For $p>1$, the ratio $m_n/\Gamma_n$ increases, while for $p=1$ it stays at its initial value.
Instead, a strong constraint comes in for the $\gamma$- and $\gamma w$-solutions: for the ratio $m_n/H$ not to be decreasing, we need
\begin{equation}
    \gamma \geq 2 \alpha.
\end{equation}
This affects the averaging of a residual tower on these tower-free backgrounds: for $\gamma<2\alpha$, it cannot be averaged forever.
For the populated $\alpha \gamma$-solution, the solution only exists for $\gamma > 2 \alpha$, avoiding any further constraints.

A separate issue is the cutoff associated with the full light spectrum.
If $N_\s(\Lambda_\s, \phi)$ denotes the number of species lighter than the species scale $\Lambda_\s$, then parametrically we expect the behavior \cite{Veneziano:2001ah, Dvali:2007hz}
\begin{equation}
    \Lambda_\s^{d-2}(\phi) = \dfrac{m_{\p, d}^{d-2}}{N_\s(\Lambda_\s, \phi)}.
\end{equation}
In general, the number of populated cosmological modes does not equal $N_\s$: indeed, unpopulated states still contribute to the gravitational cutoff.
As $\phi$ rolls toward the infinite-distance limit, additional tower states become light and $\Lambda_\s$ generally decreases.
In UV-complete EFTs, the species scale is expected to decay exponentially at the boundary of field space, which we parameterize as \cite{vandeHeisteeg:2023ubh, vandeHeisteeg:2023uxj, Calderon-Infante:2023ler}
\begin{equation} \label{species scale}
    \Lambda_\s = m_{\p, d} \, \e^{- \kappa_d \lambda \phi},
\end{equation}
where $\lambda$ is a constant bounded as $\smash{1/[\sqrt{d-1} \sqrt{d-2}] \leq \lambda \leq 1/\sqrt{d-2}}$.
In quantum gravity, there is evidence for a universal relationship between the mass-gap rate $\alpha$ and the species-scale rate $\lambda$ \cite{Castellano:2023stg, Castellano:2023jjt}, which in the single-field case takes the form
\begin{equation} \label{alpha-lambda relationship}
    \alpha \lambda = \dfrac{1}{d-2}.
\end{equation}
A finite cosmological population does not amount to truncating the KK spectrum in virtual processes \cite{Burgess:2023pnk, ValeixoBento:2025bmv}.
For the tower levels described explicitly within the EFT, we also require $\smash{m_n \ll \Lambda_\s}$.
The mass-to-species-scale ratio obeys
\begin{equation} \label{appendix: mass to species ratio}
    \dfrac{m_n(t)}{\Lambda_\s(t)}
    = \dfrac{m_n(t_0)}{\Lambda_\s(t_0)}
    \Bigl[\dfrac{m_n(t)}{m_n(t_0)}\Bigr]^{1-\frac{\lambda}{\alpha}}.
\end{equation}
Since $m_n(t)$ decreases, the ratio is not increasing as long as $\alpha \geq \lambda$.
In view of eq.~(\ref{alpha-lambda relationship}), a dynamical evolution towards the hierarchy $\smash{m_n/\Lambda_\s \ll 1}$ therefore requires $\alpha \geq 1/\sqrt{d-2}$, which is always the case in the interior of the window of eq.~(\ref{swampland alpha window}).
At the lowest border, an initially small ratio $\smash{m_n(t_0)/\Lambda_\s(t_0) \ll 1}$ is necessary.

A necessary condition for the semiclassical cosmological description is that the Hubble scale remain below the gravitational cutoff \cite{Hebecker:2018vxz, Scalisi:2018eaz, Cribiori:2025oek}.
For parametric control, a necessary condition that we require is
\begin{equation} \label{Hubble below species scale}
    \dfrac{H}{\Lambda_\s} \ll 1.
\end{equation}
By assuming eq.~(\ref{alpha-lambda relationship}), the ratio evolves along the linearly-stable solutions as
\begin{equation} \label{H/Lambda-sp condition}
    \dfrac{H(t)}{\Lambda_\s(t)}
    = \dfrac{H(t_0)}{\Lambda_\s(t_0)}
    \begin{cases}
        \displaystyle \Bigl(\dfrac{t_0}{t}\Bigr)^{\frac{d-3+(d-2)\alpha^2}{d-1+(d-2)\alpha^2}}, & \quad \alpha, \\[2.0ex]
        \displaystyle \Bigl(\dfrac{t_0}{t}\Bigr)^{\frac{(1+w)(d-2)\alpha^2-2w}{(1+w)(d-2)\alpha^2}} = \Bigl(\dfrac{t_0}{t}\Bigr)^{1 - \frac{2}{d} \frac{1}{(d-2) \alpha^2}}, & \quad \alpha w, \alpha \gamma w, \\[2.0ex]
        \displaystyle \Bigl(\dfrac{t_0}{t}\Bigr)^{\frac{(d-2)\alpha \gamma-2}{(d-2)\alpha \gamma}}, & \quad \gamma, \gamma w, \alpha \gamma, \\[2.0ex]
        \displaystyle \Bigl(\dfrac{t_0}{t}\Bigr)^{\frac{p(d-2)\alpha^2-1}{p(d-2)\alpha^2}}, & \quad \alpha w \Gamma.
    \end{cases}
\end{equation}
In order for eq.~(\ref{Hubble below species scale}) to be fulfilled over long times, we need a positive exponent.
For the $\alpha w$-solution, we need $\alpha^2>2/[d(d-2)]$, which is automatic in the window of eq.~(\ref{swampland alpha window}).
For the $\gamma$-, $\gamma w$- and $\alpha \gamma$-solutions, instead, we need $\alpha \gamma > 2/(d-2)$.

As a final comment, we observe that the comparison with the conventional radiation tracker is particularly striking.
For $\smash{\gamma>d\alpha}$, within the mass-slope window of eq.~(\ref{swampland alpha window}), populating the tower can completely change the late-time composition of the universe while leaving its expansion history identical, with $\smash{\epsilon=d/2}$.
Indeed, comparing the energy fractions of the two solutions, we find
\begin{equation} \label{radiation tracker comparison}
    \begin{array}{cc|cccc}
        &&& \text{without tower $(\gamma w)$} && \text{with tower $(\alpha w)$} \\[1.0ex] \hline
        \rule{0pt}{4ex}
        \Omega_{\dot{\phi}} &&& \dfrac{d^2}{(d-1)(d-2)\gamma^2}, && \dfrac{1}{(d-1)(d-2)\alpha^2}; \\[2.0ex]
        \Omega_V &&& \dfrac{d}{(d-1)\gamma^2}, && 0; \\[2.0ex]
        \Omega_\rho &&& 1 - \dfrac{2d}{(d-2)\gamma^2}, && 1 - \dfrac{1}{(d-2)\alpha^2}.
    \end{array}
\end{equation}
The entire dependence of the energy fractions on the potential slope is thus replaced by a dependence on the mass slope alone.
In particular, while in the absence of a populated tower the radiation fraction approaches unity for arbitrarily steep potentials, in its presence we have $\smash{\Omega_\rho \leq (d-2)/(d-1)}$, irrespectively of how steep the potential is.

A closely related system arises for cosmic superstring loops with a modulus-dependent tension $T(\phi)$ \cite{SanchezGonzalez:2025uco}.
Indeed, for $d=4$ and $w=1/3$, neglecting loop production and decay, our eq.~(\ref{exit integrated continuity}) formally reproduces the evolution of the loop energy density upon identifying $\smash{m_n(t)/m_n(t_0)=\sqrt{T(t)/T(t_0)}}$.
Interestingly, gravitational-wave losses along the loop tracker correspond in our parametrization to $p=3$.
Further work showed that wrapped NS5-brane strings can prevent overshoot \cite{Brustein:1992nk} in the full LVS \cite{Balasubramanian:2005zx} potential \cite{Brunelli:2025eif} and computed the gravitational waves from loop decay after modulus stabilization \cite{Conlon:2025mqt}.
Here, we incorporate the decay of particle tower states and the associated radiation source directly into the dynamical system, determining when decays become negligible and when they can end stasis.

\section{Exit mechanisms} \label{sec.: exit mechanisms}
The linearly-stable tower stasis solutions discussed above have the property that gravitational decays become less and less efficient along them.
As a result, gravitational decays do not end stasis by themselves.
We now explore two possible exit mechanisms, namely a change in the shape of the potential and decay channels that are less suppressed than the gravitational one.

\subsection{A change in the potential}

The time-dependence of the field $\phi$ determines the time evolution of the Hubble parameter and of the tower masses and decay rates.
A possible exit from this regime occurs if the potential eventually changes its shape along the field trajectory.
For instance, a suitable minimum may arrest the rolling of $\phi$, removing the continuing mass variation that supports the would-be eternal stasis regime.
This is analogous to the exit mechanism from kination and radiation/tracker solutions in refs. \cite{Conlon:2022pnx, Apers:2024ffe, Brunelli:2025eif}.
In the case at hand, an epoch of constant-mass stasis might then happen \cite{Dienes:2021woi, Dienes:2023ziv, Dienes:2024wnu}, with its built-in exit mechanism.

The problem of moduli stabilization in string theory is a challenging and highly-debated one, but several scenarios have been proposed \cite{Cicoli:2023opf, McAllister:2023vgy}.
If $\phi$ becomes approximately stationary, the tower masses and decay rates become approximately constant.
During such a regime, eq.~(\ref{exit integrated continuity}) gives
\begin{equation}
    \rho_n(t) \simeq \rho_n(t_0) \Bigl(\dfrac{a(t_0)}{a(t)}\Bigr)^{d-1} \e^{-\Gamma_n(t_0)(t-t_0)}.
\end{equation}
Therefore, the populated levels with nonzero decay rates undergo exponential suppression in cosmic time.
The eventual cosmological regime depends on the potential energy left after stabilization and on the other components.

\subsection{Non-gravitational decays}

We now explore generic decay powers $p>0$, differing from the gravitational value $p=d-1$.
The possible scaling solutions and their linear stability have been discussed above.
If, at any point of the evolution a value of $p$ different from the gravitational one describes the dominant decay channel, then of course the considerations above change.
Here, we distinguish how $p$ affects the decay-rate ratios from how it affects the tower energy fractions.
Both questions are relevant to the tower-populated $\alpha$-, $\alpha \gamma$- and $\alpha w$-solutions, and to the tower-free $\gamma$- and $\gamma w$-solutions.

In view of eq.~(\ref{decay to Hubble ratio}), the decay-rate ratios on all backgrounds can be described by one of the critical powers
\begin{equation} \label{critical decay powers}
    p_{\mathrm{c}} =
    \begin{cases}
        \dfrac{1}{2} + \dfrac{1}{8} \dfrac{\theta_d^2}{\alpha^2},
        & \quad \alpha, \\[2.0ex]
        \dfrac{1+w}{2w} = \dfrac{d}{2},
        & \quad \alpha w, \alpha \gamma w, \\[2.0ex]
        \dfrac{\gamma}{2\alpha},
        & \quad \gamma, \gamma w, \alpha \gamma.
    \end{cases}
\end{equation}
For $p>p_{\mathrm{c}}$, the ratio $\Gamma_n/H$ decreases towards zero, while for $p<p_{\mathrm{c}}$ it grows.
For a tower-populated solution, the growth of $\Gamma_n/H$ destabilizes the balance sustaining its constant energy fractions.
At a tower-free solution, growth of $\Gamma_n/H$ makes decays increasingly efficient relative to expansion and therefore helps suppress any residual tower.
Notably, the same critical power also characterizes the mass evolution on the chosen scaling background, i.e.
\begin{equation}
    \dfrac{m_n(t)}{m_n(t_0)} = \Bigl( \dfrac{t_0}{t} \Bigr)^{\frac{1}{p_{\mathrm{c}}}}.
\end{equation}
This relationship has a simple physical interpretation.
Indeed, on a scaling background $H=1/(\epsilon t)$, the decay-rate structure provides $\smash{\de/\de t \, [\ln (\Gamma_n/H)] = 1/t + p \, \dot{m}_n/m_n}$, and the critical $p$-value is the one such that $\Gamma_n/H$ is constant.

In view of eq.~(\ref{exit integrated continuity}), the tower contribution on a prescribed scaling background evolves as
\begin{equation} \label{exit: prescribed tower fraction}
    \Omega_n(t) = \Omega_n(t_0) \Bigl(\dfrac{t}{t_0}\Bigr)^{2-\frac{d-1}{\epsilon}-\frac{1}{p_{\mathrm{c}}}} \, \e^{-\Delta_n(t,t_0)}
\end{equation}
where $\smash{\Delta_n(t,t_0) = \int_{t_0}^t \de s \, \Gamma_n(s)}$.
For all solutions, the integrated decay factor can be written as
\begin{equation} \label{appendix: general depletion integral}
    \Delta_n(t,t_0) =
    \begin{cases}
        \dfrac{1}{\epsilon} \dfrac{\Gamma_n(t_0)}{H(t_0)} \dfrac{1}{1 - p/p_{\mathrm{c}}}
        \biggl[ \Bigl(\dfrac{t}{t_0}\Bigr)^{1 - \frac{p}{p_{\mathrm{c}}}} - 1 \biggr],
        & \quad p\neq p_{\mathrm{c}}, \\[2.0ex]
        \dfrac{1}{\epsilon} \dfrac{\Gamma_n(t_0)}{H(t_0)}
        \ln\dfrac{t}{t_0},
        & \quad p=p_{\mathrm{c}}.
    \end{cases}
\end{equation}
We distinguish the analysis depending on whether $\smash{p \gtreqless p_{\mathrm{c}}}$.
\begin{itemize}
    \item For $p > p_{\mathrm{c}}$, $\smash{\Delta_n(t,t_0)}$ is finite for arbitrarily large times, and it is only the power-law factor that determines whether a residual tower fraction grows or decreases.
    \item For $p<p_{\mathrm{c}}$, $\smash{\Delta_n(t,t_0)}$ diverges as a power, and the exponential suppression dominates any power-law prefactor.
    On a tower-free background, this makes both any residual tower fraction and its normalized decay source vanish despite the growing ratio $\Gamma_n/H$.
    For a solution with a populated tower, depletion changes the total energy budget and therefore the evolution of $H$ and $\phi$, which departs from the scaling solutions discussed above.
    \item For $p=p_{\mathrm{c}}$, the logarithmic divergence of $\Delta_n(t,t_0)$ gives an additional power-law suppression of $\Omega_n(t)$.
    Thus, interestingly, whether a residual tower grows or decreases can depend on the normalization of the decay rate itself.
    For a populated tower, instead, the response of the background must also be taken into account, as discussed around eq.~(\ref{appendix: marginal decay flow}).
\end{itemize}
After decays have destabilized a populated-tower solution, the subsequent evolution is no longer necessarily one of the solutions above.
One possible outcome is that the tower energy fraction has become negligible.
To examine this possibility, we first identify the scaling backgrounds supported by the remaining field and fluid content, and then check whether a residual tower energy fraction is indeed suppressed.

The solutions that exist in the absence of a tower are the $\gamma$- and $\gamma w$-solutions, with the potential slope determining which is linearly stable.
Away from their common boundary, the field evolution is $\smash{\phi = \phi_0 + (2/\kappa_d \gamma) \, \ln (t/t_0)}$, with respectively
\begin{equation}
    \epsilon =
    \begin{cases}
        \dfrac{d-2}{4} \gamma^2,
        & \gamma^2 < \dfrac{1+w}{2} \, \theta_d^2, \\[2.0ex]
        \dfrac{d-1}{2} (1+w),
        & \gamma^2 > \dfrac{1+w}{2} \, \theta_d^2.
    \end{cases}
\end{equation}
In both cases, the decay rates decrease as $\smash{\Gamma_n/\Gamma_n(t_0) = (t_0/t)^{2p\alpha/\gamma}}$.
For $\gamma>2p\alpha$, the decay rates therefore fall more slowly than $H$, so decays become increasingly efficient relative to expansion, even though the rates themselves decrease.
To test whether this tower-free endpoint is self-consistent, we consider a small residual tower abundance.
We have
\begin{subequations} \label{appendix: residual tower after exit}
\begin{align}
    \Omega_n(t) & = \Omega_n(t_0) \Bigl(\dfrac{t}{t_0}\Bigr)^{2-\frac{d-1}{\epsilon}-\frac{2\alpha}{\gamma}} \, \e^{-\Delta_n(t,t_0)}, \\
    \Delta_n(t,t_0) & = \dfrac{\Gamma_n(t_0)t_0}{1-2p\alpha/\gamma} \biggl[ \Bigl(\dfrac{t}{t_0}\Bigr)^{1-\frac{2p\alpha}{\gamma}}-1 \biggr].
\end{align}
\end{subequations}
For $\gamma>2p\alpha$, decays become increasingly efficient relative to expansion, and $\Delta_n$ grows as a positive power of time.
The resulting exponential suppression dominates both the power-law prefactor in $\Omega_n$ and the growth of $\Gamma_n/H$, so the tower fraction and its decay source $(\Gamma_n/H)\Omega_n$ vanish asymptotically.
The tower therefore depletes rapidly, making the remaining field/fluid scaling background self-consistent at late times.
Since $\smash{\Gamma_n/H \to \infty}$, this regime lies outside our previous classification of scaling solutions with finite decay-rate ratios.
The condition $\gamma>2p\alpha$ is compatible with the parameter ranges that destabilize the original populated-tower solutions.
For the $\alpha$- and $\alpha w$-solutions, stability against potential perturbations requires $\gamma > \alpha + (d-1)/[(d-2)\alpha] = 2 p_{\mathrm{c}} \alpha$ and $\gamma> \alpha(1+w)/w=2\alpha p_{\mathrm{c}}$, respectively.
Therefore, for both, the condition $p \leq p_{\mathrm{c}}$ ensures $\gamma>2p\alpha$ on the potential-supported background.
For $\alpha \gamma$-solutions, the same conclusion holds for $p<p_{\mathrm{c}}$.

The averaging and cutoff hierarchies must still hold.
For $\gamma>2p\alpha$, both averaging hierarchies improve when $p>1$, as long as $\alpha$ is in the window of eq.~(\ref{swampland alpha window}).
At $p=1$, $m_n/\Gamma_n$ remains constant and must initially be large.
For $0<p<1$, this ratio decreases, so averaging cannot establish the arbitrarily late evolution.

\section{String-theoretic realizations}
\label{sec.: string-theoretic realizations}

Here, we provide two concrete 4-dimensional examples of string-theoretic embeddings of simple stasis models, before any eventual stabilization.
We identify $\phi$ with a mode that measures the size of one or more internal dimensions.
The tower consists of KK excitations whose masses decrease as these dimensions grow.
We consider an initial population of such states and a radiation fluid with $w=1/3$.
Our goal is to illustrate two distinct string compactification setups that clearly host all properties required to sustain stasis.
We leave the initial population and the phenomenology of the KK tower and an account of the preceding and later cosmological history to future work.

\subsection{A rolling K\"ahler modulus in type-IIB orientifolds}
\label{ssec.: octic tracker}

As an exercise, we first determine how the KK mass slope $\alpha$ and the tracker fractions depend on the number $k$ of decompactifying dimensions. We consider a 6-dimensional internal space in which a $k$-dimensional factor expands at fixed shape, so that all lengths within it grow by a common dimensionless factor $R$.
If $k<6$, the remaining $6-k$ compact dimensions have fixed size, and we first integrate over them to obtain the $(4+k)$-dimensional Einstein action.
In the unwarped limit, the $(4+k)$-dimensional Einstein-frame
metric is
\begin{equation} \label{GKP-compactifications: metric}
    d \hat{s}_{1,3+k}^2 = \Bigl( \dfrac{R_0}{R} \Bigr)^k d \tilde{s}_{1,3}^2 + \Bigl( \dfrac{R}{R_0} \Bigr)^2 d \bar{s}_k^2,
\end{equation}
where $d \bar{s}_k^2$ is the internal reference metric, and the 4-dimensional Einstein-frame metric is the 4-dimensional FLRW metric $\smash{d \tilde{s}_{1,3}^2 = - \de t^2 + a^2(t) d \mathrm{l}_3^2}$ used above.
Reducing the Einstein term gives the canonically normalized radion
\begin{equation}
    \kappa_4 \phi = \sqrt{\dfrac{k(k+2)}{2}} \, \ln \dfrac{R}{R_0},
\end{equation}
where we set $\phi=0$ at the reference size, and the limit $\phi\to\infty$ is therefore a decompactification limit.
By eq.~(\ref{GKP-compactifications: metric}), KK excitations have internal energy scaling with $1/R$ in units of the reference metric, and conversion to the $4$-dimensional Einstein frame gives a further factor $R^{-k/2}$.
Hence each level in the tower has $\smash{m_n(R)/m_n(R_0) = (R_0/R)^{1+k/2}}$, i.e.
\begin{equation} \label{compactifications: common slope}
    \alpha = \sqrt{\dfrac{k+2}{2k}} .
\end{equation}

An initial population of bulk KK gravitons can play the role of the tower, with energy fraction $\Omega_\sigma$.
The tracker only requires the mass dependence in eq.~(\ref{compactifications: common slope}), and bulk KK excitations of the axio-dilaton or of internal metric fluctuations can therefore play the same role when their masses are dominated by the internal KK scale and their couplings are sufficiently weak.
We do not explicitly model intra-tower decays (see e.g. ref.~\cite{Gonzalo:2022jac}) and leave their study to future work.
Similarly, any decoupled relativistic population can play the role of the fluid, with energy fraction $\Omega_\rho$.
For instance, gravitational waves with wavelengths inside the Hubble radius are a simple example available in every compactification.
For a KK tower associated with $k$ decompactifying dimensions, the $\alpha w$-solution therefore gives
\begin{equation} \label{compactifications: octic fractions}
    (\Omega_{\dot{\phi}}, \Omega_\sigma, \Omega_\rho) = \Bigl( \dfrac{k}{3(k+2)}, \dfrac{2k}{3(k+2)}, \dfrac{2}{k+2} \Bigr).
\end{equation}
Quite remarkably, the ratio $\rho_\sigma/\rho=k/3$ is precisely the ratio between the numbers of decompactifying and external spatial dimensions.
Interestingly, the radiation tracker admits a simple higher-dimensional interpretation.
Indeed, the external scale factor $\hat{a} = (R_0/R)^{k/2} a$ in the $(4+k)$-dimensional Einstein frame obeys
\begin{equation}
    \dfrac{\hat{a}}{\hat{a}_0} = \dfrac{a}{a_0} \Bigl( \dfrac{R_0}{R} \Bigr)^{\frac{k}{2}} = \dfrac{R}{R_0} = \Bigl( \dfrac{\hat{t}}{\hat{t}_0} \Bigr)^{\frac{2}{4+k}},
\end{equation}
where $\smash{\de \hat{t} = (R_0/R)^{k/2} \, \de t}$, with a suitable choice of time origin.
Thus, the external and decompactifying internal dimensions expand at precisely the same rate, according to the radiation-dominated expansion law in $4+k$ dimensions.
This is particularly interesting in light of ref.~\cite{Apers:2022cyl}: while pure volume-modulus kination uplifts to a Kasner solution with contracting external dimensions, on the radiation tracker all $3+k$ spatial dimensions expand at the same rate.

To assess when decays can be neglected, we consider bulk KK gravitons $\smash{(h^{(n)})_{\mu \nu}}$ and a spacetime-filling brane sourcing the energy-momentum tensor $T_{\mu \nu}$.
In the unwarped limit, the coupling of the KK gravitons to a brane species takes the form $\smash{\kappa_4 (h^{(n)})_{\mu \nu} T^{\mu \nu}}$. 
The decay rates into one massless brane gauge species $A_\mu$ and one canonically normalized complex brane scalar $q$ of mass $m_q$ are \cite{Han:1998sg}
\begin{align}
    \Gamma_{n \to A A} & = \dfrac{\kappa_4^2 m_n^3}{80\pi}, \\
    \Gamma_{n \to q q^\ast} & = \dfrac{\kappa_4^2 m_n^3}{480\pi} \, \biggl( 1 - \dfrac{4 m_q^2}{m_n^2} \biggr)^{\frac{5}{2}},
\end{align}
where the second expression holds for $m_n>2m_q$.
For instance, flux-induced soft-breaking terms on (anti-)D3-/D7-branes in type-IIB compactifications are heavily volume-suppressed $m_q \ll m_n$ \cite{Camara:2003ku, Grana:2003ek, Camara:2004jj, Conlon:2005ki}, which retains the cubic scaling of the decay rate at leading order in $\smash{m_q/m_n}$.
The decay rate into a fermion pair is bounded from above by its massless limit, which exhibits the same cubic dependence on $m_n$ \cite{Han:1998sg}. 
It turns out that spin-0 KK modes exhibit the same cubic scaling for couplings to the kinetic terms of massless scalars.
A coupling to the fermion mass term instead gives a decay rate proportional to $\kappa_4^2 m_f^2 m_n$ \cite{Han:1998sg}, which vanishes for massless fermions.
Whenever it is kinematically accessible, i.e. $m_n>2m_f$, we have $m_f^2 m_n < m_n^3/4$.
As a result, the decay rates considered above are bounded by a value $\Gamma = \ab c \ab^2 \kappa_4^2 m_n^3$.
On the tracker, where $m_n/m_{n, 0} = a_0/a$ and $H/H_0 = (a_0/a)^2$, we find that the upper bound on the $\Gamma/H$-ratio scales as $\Gamma/H = (\Gamma_0/H_0) (a_0/a)$.
Provided this bound is much smaller than unity at the onset of stasis, these decay channels remain negligible throughout the epoch.
In the presence of warping, the calculations are significantly more involved \cite{Burgess:2006mn, Shiu:2008ry, Frey:2008xw}, and we defer a detailed study in the context of stasis to later work.

We now specialize to $k=6$ and identify the radion with the overall volume modulus of a Calabi-Yau orientifold.

In Giddings-Kachru-Polchinski (GKP) compactifications of type-IIB on Calabi-Yau orientifolds, internal 3-form fluxes can fix the axio-dilaton and the complex structure moduli, which determine the shape of the Calabi-Yau space \cite{Giddings:2001yu}.
At the flux minimum, the tree-level potential vanishes for every value of the overall volume. 
This is the celebrated no-scale property \cite{Zwirner:2025ohv}, and it leaves precisely the freedom we need for a rolling volume.

For a concrete realization, we consider an orientifold of the octic, the degree-eight hypersurface $X_8 \subset \mathbb{P}^{4}_{1,1,1,1,4}$.
Specifically, we take the orientifold of refs.~\cite{Giryavets:2003vd, Giryavets:2004zr, Blumenhagen:2010ja}, whose involution flips the sign of the weight-4 coordinate and which contains an O7-plane and D7-branes.
It has a single K\"ahler modulus, so that, at fixed complex structure, the only K\"ahler deformation corresponds to a change in the overall volume, i.e. our radion.
We choose the octic because its flux vacua have been studied explicitly \cite{Giryavets:2003vd, Giryavets:2004zr}.
For $k=6$, we have $\alpha=\sqrt{2/3}$.
For vanishing axionic momentum, the radiation tracker therefore gives $\smash{R/R_0 = (a/a_0)^{1/4}}$ and
\begin{equation}
    (\Omega_{\dot{\phi}},\Omega_\sigma,\Omega_\rho) = \Bigl(\dfrac{1}{4}, \dfrac{1}{2}, \dfrac{1}{4}\Bigr).
\end{equation}
As mentioned, post-inflationary kination can naturally give way to this stasis regime, since both the KK tower and radiation dilute more slowly than the kinetic energy of the rolling modulus during kination.
In a class of flux vacua of this kind, at large complex structure, the spectrum of the axio-dilaton and complex-structure fluctuations can be computed explicitly \cite{Blanco-Pillado:2020wjn}.
We assume that all these fields have masses well above $H$ and that the KK population induces negligible displacements from their flux minimum.
At fixed flux, the leading large-volume scaling for the masses of the stabilized fields is $\smash{m_\Phi/m_{\Phi, 0} = (R_0/R)^6}$ \cite{Conlon:2005ki}.
Since $H/H_0 = (R_0/R)^8$ on this tracker, relative to the Hubble scale these masses grow as $\smash{m_\Phi/H = (m_{\Phi,0}/H_0) (R/R_0)^2}$, further justifying the assumption that these fields remain heavy compared to the Hubble scale.
For any additional light fields on D-branes, such as brane positions or deformations, the example applies while their motion and their forces on the radion are negligible.
Their stabilization requires a separate calculation.

The volume modulus has an axionic partner $b$, completing the complex K\"{a}hler scalar as $\smash{\rho = b + \I \, (R/R_0)^4}$, up to constant normalizations \cite{Grimm:2004uq}.
The perturbative shift symmetry of $b$ conserves its conjugate momentum, i.e.
\begin{equation}
    \dfrac{\de}{\de t} \Bigl( \dfrac{a^3 \dot{b}}{R^8} \Bigr) = 0.
\end{equation}
On the quoted tracker, since $(R/R_0)^4=a/a_0$, for a nonzero axionic momentum to be conserved we need $\dot b/\dot b_0=a_0/a$, which implies $\rho_b/\rho_{b,0} = (a_0/a)^4$.
To establish the correct linearly stable solution in the presence of an axion mode, a detailed separate study is required because the kinetic coupling of the axion can in principle generate a novel distinct linearly-stable solution \cite{Cicoli:2020noz}. Another possible solution to this problem is that the axion may be stabilized by non-perturbative effects.

Finally, we check whether corrections lift the volume strongly enough to spoil stasis.
For non-zero flux superpotential, the leading bulk $\alpha'$-correction gives $\smash{V_{\alpha'} = B/R^{18}}$ \cite{Becker:2002nn}, with $B>0$ for the octic. The same sign and volume dependence hold for other Calabi-Yau orientifolds with negative Euler characteristic under the same assumptions.
In the study of early kination/scalar-radiation trackers, also including cosmic-string loops, this class of potentials has already been studied extensively \cite{Conlon:2022pnx, Apers:2024ffe, SanchezGonzalez:2025uco, Brunelli:2025eif}.
On the tracker, since $\smash{R = R_0 \, (a/a_0)^{1/4}}$, we have $\Omega_V = \Omega_{V,0} \, (a_0/a)^{1/2}$ and therefore any initially small contribution becomes dynamically smaller. 
More generally, a positive potential term scaling as $V_q(R)=V_q(R_0) (R_0/R)^q$ grows relative to radiation for $q<16$.
If present, a term of this kind, such as an anti-D3 uplift with the usual large-volume scaling \cite{Giddings:2005ff}, can end a finite tracker epoch and trigger a different one.

\subsection{A type-I radiation tracker with a positive Casimir potential}
\label{ssec.: Scherk-Schwarz tracker}

On the octic, the KK masses decrease as $a^{-1}$, while the leading correction to the potential dilutes faster than radiation.
In such a scenario, a potential scaling quartically with the KK mass would redshift precisely as radiation.
Scherk-Schwarz supersymmetry (SUSY) breaking along a large internal circle can generate a term like this at one loop.
We now ask whether the KK masses can still decrease as $a^{-1}$ once we include the force exerted by this potential.

Let us consider a type-I orientifold on the diagonal 6-torus $\smash{(\mathrm{S}^1)^6}$, with Scherk-Schwarz boundary conditions on a single circle and discrete Wilson lines.
After T-dualizing all circles, this corresponds to a type-IIB Scherk-Schwarz orientifold with $N_{\mathrm{D}3}=32$ tadpole-cancelling half-D3-branes placed in pairs on distinct O3-planes \cite{Abel:2018zyt}.
We choose this model because it offers a nitid and yet non-trivial explicit microscopic setup to picture the stasis scenario at work.
As we explain below, the (possibly) running fields in this theory are represented by the string dilaton $\Phi$ and the string-frame radii $R^i$, for each internal direction $X^i$, with $i=1,\dots,6$, which appear in the original type-I 10-dimensional string-frame metric as
\begin{equation}
    d s_{1,9}^2 = \dfrac{\e^{2 \Phi}}{\prod_{i=1}^6 2 \pi R^i/\ell_s} \, d \tilde{s}_{1,3}^2 + \sum_{i=1}^6 \Bigl( \dfrac{2 \pi R^i}{\ell_s} \Bigr)^2 (\de y^i)^2,
\end{equation}
where conventionally the background internal circles are fixed at the string length $\smash{\ell_s = 2 \pi \sqrt{\alpha'}}$.
Throughout our analysis, the radii and KK momenta refer to this original type-I description.
Additional metric deformations are suppressed.
In particular, the string-frame radii $R^i$, are arranged such that
\begin{equation}
    R^6 \gg R^5 \gg R^a \gg \ell_s,
\end{equation}
for $a=1,\ldots,4$.
We denote by $m_i$ the 4-dimensional Einstein-frame mass of a graviton carrying one unit of KK momentum along the $i$th circle.
The half-integer shift of the bulk fermion momenta along $X^6$-direction sets the SUSY-breaking scale $M_{\mathrm{SS}}=m_6/2$.
For definiteness, we focus on the $\mathrm{SO}(1)^{32}$-configuration, which includes no half-D3-brane moduli. 
The massless-level degeneracy between bosons ($n_{\mathrm{b}}$) and fermions ($n_{\mathrm{f}}$) is $\smash{n_{\mathrm{f}} - n_{\mathrm{b}} = 128 - 64 = 64}$.
Although SUSY is spontaneously broken, the tree-level potential for the dilaton and the internal radii vanishes.
The leading contribution to the potential arises at one loop, owing to the mismatch between the bosonic and fermionic KK spectra induced by the Scherk-Schwarz boundary conditions and the discrete Wilson lines, and reads
\begin{equation} \label{compactifications: SS potential}
    V = \dfrac{93 \zeta(5)}{16 \pi^6} \, m_6^4
\end{equation}
up to exponentially suppressed corrections.

Now, we postulate the population of the first KK level for spin-2 excitations along both the $X^5$- and $X^6$-directions.
Additionally, we allow for the presence of an additional radiation fluid, such as a background of gravitational waves.
At tree level, KK momentum conservation requires the sum of the decay products' masses to be at least the mass of the parent graviton.
For instance, two bulk fermions carrying half a unit of momentum each along $X^6$ saturate this bound, leaving no phase space for the decay.
We are working in a regime where pair processes, such as annihilation of modes with opposite momenta, are negligible as well.\footnote{Annihilations of pairs with opposite internal momenta are kinematically allowed.
By power counting, the associated tree-level amplitude scales as $\smash{\ab \mathcal{M} \ab \sim \kappa_4^2 m_i^2}$ \cite{Burgess:2003jk}, whence we obtain the rate $\smash{\Gamma_i \sim n_i \ab \mathcal{M} \ab^2/m_i^2} \sim \smash{n_i \kappa_4^4 m_i^2}$.}
Along the solution below, we have $\smash{\Gamma_i/H = (\Gamma_{i,0}/H_0) (a_0/a)^3}$.

If we denote the number densities of states with just $X^i$-direction KK momentum by $n_i$, we have the energy densities $\smash{\rho_i = n_i m_i}$, with $\smash{n_i = n_{i,0} (a_0/a)^3}$.
Because $\rho = \rho_0 (a_0/a)^4$, we have $\rho_i/\rho = (\rho_{i,0}/\rho_0) (a m_i)/(a_0 m_{i, 0})$, i.e. both fluids track radiation if and only if $m_5$ and $m_6$ fall as $a^{-1}$.
By eq.~(\ref{compactifications: SS potential}), the potential then scales as $a^{-4}$ as well.
Moreover, the conversion to the Einstein frame cancels in $m_5/m_6$, so tracking requires a constant ratio
\begin{equation}
    \dfrac{R_6}{R_5} = \dfrac{m_5}{m_6}.
\end{equation}
Below, we will study the dynamics of this problem, assessing the conditions under which a solution of this kind is attainable and sufficiently long-lived.

Given the 4-dimensional dilaton $\smash{\delta - \delta_0 = \Phi - \Phi_0 - \sum_i \ln \sqrt{r^i}}$, the field-space basis identified by $\smash{(\sqrt{2} \, \delta, \ln r^i)/\kappa_4}$, with $\smash{r^i = R^i/R_0^i}$, is canonical.
Therefore, we may perform the rotation
\begin{subequations}
\begin{align}
    \kappa_4 \xi & = - (\delta - \delta_0) + \dfrac{1}{2} \ln (r^5 r^6), \label{SS-compactifications: xi} \\
    \kappa_4 \psi & = \dfrac{1}{\sqrt{2}} \ln \dfrac{r^6}{r^5}, \label{SS-compactifications: psi} \\
    \kappa_4 \chi & = (\delta - \delta_0) + \dfrac{1}{2} \ln (r^5 r^6). \label{SS-compactifications: chi}
\end{align}
\end{subequations}
This is useful because, given $\smash{m_i/m_i(t_0) = \e^{\delta-\delta_0}/r_i}$, we have
\begin{subequations}
\begin{align}
    \dfrac{m_5}{m_{5,0}} & = \e^{-\kappa_4 (\xi - \frac{\psi}{\sqrt{2}})}, \label{SS-compactification: m5} \\
    \dfrac{m_6}{m_{6,0}} & = \e^{-\kappa_4 (\xi + \frac{\psi}{\sqrt{2}})}. \label{SS-compactification: m6}
\end{align}
\end{subequations}

The population of the lightest states in the $X^5$- and $X^6$-direction KK towers produces additional scale-factor-dependent contributions to the potential $V$.
In particular, the effective potential is $\smash{U = V + \rho_5 + \rho_6}$ \cite{Das:2005yj}, i.e.
\begin{equation}
    U = \dfrac{93 \zeta(5)}{16 \pi^6} \, m_{6,0}^4 \, \e^{- 4 \kappa_4 (\xi + \frac{\psi}{\sqrt{2}})} + n_{5,0} m_{5,0} \, \Bigl( \dfrac{a_0}{a} \Bigr)^3 \, \e^{-\kappa_4 (\xi - \frac{\psi}{\sqrt{2}})} + n_{6,0} m_{6,0} \, \Bigl( \dfrac{a_0}{a} \Bigr)^3 \, \e^{-\kappa_4 (\xi + \frac{\psi}{\sqrt{2}})}.
\end{equation}
The cosmological Klein-Gordon equations for the field-space directions appearing in the potential are
\begin{subequations}
\begin{align}
    \ddot{\xi} + 3 H \dot{\xi} & = \kappa_4 \, (\rho_5 + \rho_6 + 4 V), \label{SS-compactification: xi KG-eq.} \\
    \ddot{\psi} + 3 H \dot{\psi} & = \dfrac{\kappa_4}{\sqrt{2}} \, (- \rho_5 + \rho_6 + 4 V). \label{SS-compactification: psi KG-eq.}
\end{align}
\end{subequations}
All the other scalars, $\chi$ and $\ln r^a$, are exact moduli at this level of approximation.
Since their kinetic energies dilute as $\smash{a^{-6}}$ due to Hubble friction, we may consistently take them to be constant.
Under this condition, the Friedmann equations take the form
\begin{subequations}
\begin{align}
    H^2 & = \dfrac{\kappa_4^2}{3} \, \Bigl[ \dfrac{1}{2} \, \dot{\xi}^2 + \dfrac{1}{2} \, \dot{\psi}^2 + V + \rho_5 + \rho_6 + \rho \Bigr], \label{SS-compactification: Friedmann eq.} \\
    - \dot{H} & = \kappa_4^2 \Bigl[  \dfrac{1}{2} \, \dot{\xi}^2 + \dfrac{1}{2} \, \dot{\psi}^2 + \dfrac{1}{2} \rho_5 + \dfrac{1}{2} \rho_6 + \dfrac{2}{3} \rho \Bigr]. \label{SS-compactification: acceleration eq.}
\end{align}
\end{subequations}

Now that the problem is set up, we search for the stasis solution.
Directly from eqs. (\ref{SS-compactification: m5}, \ref{SS-compactification: m6}), we see that $m_5$ and $m_6$ can have the same dynamical scaling only if $\smash{\dot{\psi} = 0}$.
By eq. (\ref{SS-compactification: psi KG-eq.}), this is only possible if
\begin{equation}
    \rho_5 = \rho_6 + 4 V.
\end{equation}
Notably, in this case we also find $\smash{\der^2 U / \kappa_4^2 \der \psi^2 = (\rho_5 + \rho_6 + 16 V)/2 = \rho_6 + 10 V > 0}$.
We learn that populating only the Scherk-Schwarz circle in the $X^6$-direction would leave a net force on the shape of the circle combination.
The excess energy stored in the $X^5$-direction KK momenta compensates for the force exerted by the potential.

With $\dot{\psi}=0$, eqs.~(\ref{SS-compactification: m5}, \ref{SS-compactification: m6}) require $\kappa_4 \dot{\xi} = H$, i.e. $\smash{\kappa_4 (\xi - \xi_0) = \ln a/a_0}$, for either mass to scale as $a^{-1}$.
Then, eqs.~(\ref{SS-compactifications: xi}, \ref{SS-compactifications: psi}, \ref{SS-compactifications: chi}) give the scalings $\smash{r^5 = r^6 = (a/a_0)^{1/2}}$.
A universe tracking $\smash{\rho = \rho_0 \, (a_0/a)^4}$ corresponds to $\smash{\epsilon = 2}$.
After replacing $\dot{\xi}$ in eqs.~(\ref{SS-compactification: Friedmann eq.}, \ref{SS-compactification: acceleration eq.}), we get $\smash{\rho_5 = \dot{\xi}^2/2}$, i.e. the energy density stored in the $X^5$-direction KK tower equals the kinetic energy of the rolling scalar.
Again by a direct algebraic manipulation of eq. (\ref{SS-compactification: Friedmann eq.}), we find $\smash{\rho = 3 (\rho_5 + V)}$.
By normalization with respect to the critical density, we eventually obtain the fractions
\begin{subequations}
\begin{align}
    \Omega_{\dot{\xi}} & = \dfrac{1}{6}, \label{SS-compactification: Omegadotxi} \\
    \Omega_\sigma & = \Omega_5 + \Omega_6 = \dfrac{1}{3} - 4 \Omega_V, \label{SS-compactification: Omegasigma} \\
    \Omega_\rho & = \dfrac{1}{2} + 3 \Omega_V, \label{SS-compactification: Omegarho}
\end{align}
\end{subequations}
which exist if $\smash{0 < \Omega_V < 1/24}$.
The individual energy fractions in the KK towers are $\smash{\Omega_5 = 1/6}$ and $\smash{\Omega_6 = 1/6 - 4 \Omega_V}$.
Along the rolling direction $\xi$, the problem is effectively 1-dimensional in field space, with $\alpha=1$, and $\gamma=4$.
We are thus precisely on the boundary $\gamma = 4\alpha$ between the $\alpha w$- and $\gamma w$-solutions, corresponding to the continuous family of $\alpha \gamma w$-solutions, as mentioned before, and the parameter that varies is indeed $\Omega_V$.
In fact, in the physical system $\Omega_V$ is determined because $\smash{\rho^3 V/\rho_6^4 = [93 \zeta(5)/(16 \pi^6)] \rho_0^3/n_{6,0}^4}$ is conserved, whence we get
\begin{equation}
    \dfrac{\Omega_V (1/2 + 3 \Omega_V)^3}{(1/6 - 4 \Omega_V)^4} = \dfrac{93 \zeta(5)}{16 \pi^6} \, \dfrac{\rho_0^3}{n_{6,0}^4},
\end{equation}
where the left-hand side increases monotonically from zero to infinity over the allowed range of $\Omega_V$.
Given $\Omega_V$, we can also determine the relative size of the two larger circles.
Indeed, although $\smash{r^5 = r^6}$ along the stasis solution, the ratio $\smash{R^6/R^5 = m_5/m_6}$ of the physical radii is still to be determined.
Since $\smash{\rho_i = n_i m_i}$, we have
\begin{equation}
    \dfrac{R^6}{R^5} = \dfrac{n_6}{n_5} \dfrac{\Omega_5}{\Omega_6} = \dfrac{n_{6,0}}{n_{5,0}} \dfrac{1}{1 - 24 \Omega_V}.
\end{equation}
Thus, while the abundance of the $X^6$-direction KK modes relative to radiation selects $\Omega_V$, the relative abundance of the two KK populations fixes the shape.
In particular, we can confidently assess under which conditions the assumed hierarchy $\smash{R^6 \gg R^5}$ is realized.

Despite the presence of two distinct KK towers, there are manifest reasons to expect the above solution to be locally attracting.
Indeed, at fixed $\psi$, both towers have the same exponential dependence on $\xi$, so that their combined contribution reproduces precisely a single-tower dynamics.
Moreover, along the shape direction, the balance condition $\rho_5 = \rho_6 + 4 V$ corresponds to a minimum of the effective potential, since $\smash{\der^2 U/\der \psi^2 > 0}$.
A complete analysis of the linearized perturbations of this enhanced system, along the same lines presented in app. \ref{app.: dynamical-system analysis}, confirms our intuition.
We leave a systematic investigation of multi-field stasis solutions and their stability to future work.

Since $R^5$ and $R^6$ both grow as $a^{1/2}$, the hierarchy $R^5 \gg R^a$ improves throughout stasis, while the hierarchy $R^6 \gg R^5$ must hold when stasis begins.
Moreover, the 10-dimensional string coupling $g_s = \e^\Phi$ remains constant, while the 4-dimensional Einstein-frame string scale decreases as $\smash{m_s = \e^\delta/\ell_s = m_{s,0} (a_0/a)^{1/2}}$.
By including all six KK towers, irrespectively of their cosmological population, we find the formal would-be species-scale estimate $\smash{\Lambda_\KK \sim [m_{\p,4}^2 \prod_{i=1}^6 m_i]^{1/8} \sim \e^{-\Phi/4} m_s}$,\footnote{To estimate the species scale associated with the KK towers, we count the number of states lighter than a scale $\Lambda_\KK$.
For a product of circles, the KK lattice is $(l_i) \in \mathbb{Z}^6$, and the condition reads $\smash{\sum_{i=1}^6 l_i^2/(\Lambda/m_i)^2 \leq 1}$.
For $\Lambda_\KK \gg m_i$, we can approximate this number, counted by unit hypercubes on each internal lattice point, by the volume of the corresponding ellipsoid, i.e.
\begin{align*}
    N_\KK = \dfrac{\pi^3}{6} \prod_{i=1}^6 \dfrac{\Lambda_\KK}{m_i}.
\end{align*}}
where we used the relationship between the 4-dimensional and string dilaton, i.e. $\smash{\e^{2 \delta} \prod_i (2 \pi R^i/\ell_s) = \e^{2 \Phi}}$.
At weak coupling, the string scale is the actual species scale, i.e. $\smash{\Lambda_\s \sim m_s = \e^{\delta} / \ell_s}$.
Therefore, the hierarchy $\smash{H \ll m_6 \ll m_5 \ll m_\s}$, if initially satisfied, is preserved throughout stasis.

The evolution differs from the kinetic-energy dominated quantum no-scale regime of ref.~\cite{Abel:2018zyt}.
Radiation-like attractors have also been obtained from a thermal string free energy \cite{Bourliot:2009na}, and the backreaction of KK relics after freeze-out was studied in ref.~\cite{Coudarchet:2018ezq}.
Here, radiation redshifts freely and the two KK populations balance the force of the one-loop potential along the shape direction.

\section{Discussion}

Which cosmological epochs are natural to expect in string compactifications?
We have argued that, whenever towers of states becoming light at large field distances are populated, cosmological stasis is a concrete possibility.
The key observation is that the backreaction of the populated tower on the rolling modulus can sustain stasis indefinitely, a priori, even when decays into radiation are dynamically suppressed.

In generic dimension $d$, in the absence of a potential and for gravitational decays of a tower of states into radiation, the mass-slope window suggested by the emergent string and sharpened distance conjectures accommodates a field/tower radiation tracker.
Its energy fractions are fixed by $\alpha$ alone, and the total energy redshifts like radiation.
Indeed, the tower masses decrease precisely as $a^{-1}$, supplying the missing power of the scale factor for pressure-less matter to track radiation.
Notably, the lower bound on $\alpha$ required for a non-negative radiation fraction coincides with the sharpened distance conjecture bound.
In contrast to the stasis realizations of refs.~\cite{Dienes:2021woi, Dienes:2023ziv, Dienes:2024wnu}, the regime is not sustained by a sequence of processes running down the tower, so its duration is not limited by the number of populated levels.
Along the attractor, $m_n/H$ grows, so the oscillation averaging underlying the description improves with time.
For gravitational decays, $\Gamma_n/H$ decreases, so they become negligible rather than ending the stasis.
More generally, this holds whenever the decay power exceeds a critical value $p_{\mathrm{c}}$ set by the background.
A solution with a persistent constant $\Gamma_n/H$-ratio also exists, but for generic decay powers it is always a saddle.

In the presence of a potential, the crucial discriminant is how fast it decreases compared to the tower masses.
For radiation, the critical scaling is $V = V_0 \, (m_n/m_{n,0})^d$.
Interestingly, in the type-IIB GKP compactification on the octic, the leading bulk $\alpha'$-correction to the potential decreases faster than this and becomes dynamically irrelevant.
Instead, in the type-I Scherk-Schwarz compactification on a diagonal torus, the one-loop Casimir potential realizes precisely the critical scaling.
In this case, two distinct KK towers, the kinetic and potential energies of a rolling modulus, and radiation all participate in stasis.
These are just two examples that allowed us to showcase several aspects of the appearance of stasis in well-studied string compactifications.
As we argued, we expect stasis solutions to exist fairly generally in the string landscape.

Since the stasis regime is an attractor that gravitational decays do not terminate, its exit must come from a different mechanism that needs to be added to our modelling.
We have discussed two possibilities: a change in the potential that stops the rolling of $\phi$, after which the tower behaves as ordinary decaying matter, and decay channels less suppressed than gravitational ones, for which $\Gamma_n/H$ grows and the tower can be depleted.
In 4-dimensional realizations, an exit is required before big-bang nucleosynthesis (BBN), which constrains additional tracking components to contribute at most a few percent of the total energy density \cite{Bean:2001wt, Stewart:2026iuh}.
Indeed, for the two stasis solutions existing throughout the $\alpha$-window of eq.~(\ref{swampland alpha window}), we have
\begin{equation}
    \Omega_\rho =
    \begin{cases}
        \displaystyle 1 - \dfrac{1}{2\alpha^2} \leq \dfrac{2}{3}, & \quad \alpha w, \\[2.0ex]
        \displaystyle 1 - \dfrac{1}{2\alpha^2} + 3\Omega_V < 1 - \dfrac{1}{4\alpha^2} \leq \dfrac{5}{6}, & \quad \alpha \gamma w.
    \end{cases}
\end{equation}
In our explicit realizations, the bounds are even stronger.
For the GKP compactification on the octic, we have $\smash{\Omega_\rho=1/4}$, while for the type-I circle Scherk-Schwarz compactification, despite the non-vanishing potential, we have $\smash{\Omega_\rho=1/2+3\Omega_V<5/8}$.
In particular, making the potential arbitrarily steep, which in the absence of a populated tower would allow the radiation fraction to approach unity, does not bring the universe any closer to radiation domination.

An interesting consequence of eqs.~(\ref{radiation tracker comparison}) concerns the overshoot problem.
Indeed, for $\smash{\gamma>d\alpha}$, the modulus carries a larger kinetic energy fraction in the presence of a populated tower, thus traversing a larger field distance per e-fold.
In refs.~\cite{Conlon:2022pnx, Apers:2024ffe}, reaching the conventional radiation tracker sufficiently early allows the volume modulus to settle in the large-volume minimum.
Denoting by $\Delta N$ the number of e-folds required to traverse a given field distance, we find
\begin{equation}
    \dfrac{\Delta N_{\alpha w}}{\Delta N_{\gamma w}} = \dfrac{\sqrt{\Omega_{\smash{\dot{\phi}}, \gamma w}}}{\sqrt{\Omega_{\smash{\dot{\phi}}, \alpha w}}} = \dfrac{d \alpha}{\gamma},
\end{equation}
and even more suggestively we also have
\begin{equation}
    \dfrac{\dot{\phi}^2}{2 V} =
    \begin{cases}
        \dfrac{\dot{\phi}^2_0}{2 V_0} \Bigl( \dfrac{a}{a_0} \Bigr)^{\frac{\gamma}{\alpha} - d}, & \quad \alpha w, \\[2.5ex]
        \dfrac{d}{d-2}, & \quad \gamma w.
    \end{cases}
\end{equation}
For the exponential $\alpha'$-runaway, with $\smash{\gamma=3\sqrt{3/2}}$, we can compare the evolution in the absence and presence of a populated KK tower with $\smash{\alpha=\sqrt{2/3}}$, we find $\smash{\Delta N_{\alpha w} / \Delta N_{\gamma w} = 8/9}$ as well as $\smash{(\dot{\phi}^2/2V)_{\gamma w} = 2}$ and $\smash{(\dot{\phi}^2/2V)_{\alpha w}} = \smash{(\dot{\phi}^2/2V)_{\alpha w, 0} \, (a/a_0)^{1/2}}$.
Crucially, while on the conventional tracker the kinetic energy remains tied to the potential energy, on the field/tower tracker it becomes parametrically larger.
Whether populating a KK tower may thus reintroduce the overshoot problem deserves further investigation.

Intriguingly, once a tower is populated, the very mechanism that allows pressure-less matter to track radiation makes its gravitational decay into radiation increasingly inefficient.
Stasis may thus persist for a substantial fraction of the early history of the universe.
This raises a tantalizing possibility: could the universe have expanded as if it were radiation-dominated long before radiation actually came to dominate?
And, if so, what observable traces could this epoch have left behind?
We leave further investigation of these questions to future work.

\vspace{12pt}
\begin{center}
    \textbf{Acknowledgments}
\end{center}

FT would like to thank G. Shiu for many useful conversations about cosmological stasis and open problems in string cosmology.
We wish to express our gratitude to the organizers of the Stony Brook Simons Physics
Summer Workshop and the Simons Center for Geometry and Physics for hospitality during the completion of this work.
The work of MR is supported by the ERC Starting Grant QGuide101042568 - StG 2021 and the Project ATR2023-145703 funded by MCIN/AEI/10.13039/501100011033.
The work of FT is funded by the European Union-NextGenerationEU/PNRR (mission 4, component 2, CUP C93C24004950006).

\vspace{2pt}
\textbf{AI statement.}
This work was supported in part by a grant of access to OpenAI models through the ChatGPT for Academic Researchers program.
We acknowledge the use of publicly available models from OpenAI and Anthropic, up to GPT Astra-6.3 and Claude Fable 5.2, to expedite calculations, scrutinize challenging test cases, and test our conclusions numerically.
We independently formulated the research questions motivating this work and retained full scientific control over the investigation and the presentation of our results.
We have independently derived or verified all analytical and numerical results and take full scientific responsibility for the contents of this work.

\vspace{2pt}
\textbf{Note added.}
When the results of this work were being obtained, ref.~\cite{Stewart:2026iuh} appeared, independently discussing cosmological stasis in coupled-quintessence models motivated by the dark-dimension scenario.
Our results partially overlap in the 4-dimensional limit of a non-decaying tower.

\appendix

\onecolumngrid

\section{Dynamical-system analysis} \label{app.: dynamical-system analysis}

Here, we analyze the coupled evolution of the field, its potential, the populated tower and the perfect fluid, including tower decays.
We work in general dimension $d>2$, with general fluid equation-of-state parameter $w \in\; ]0,1[$, and general exponential coefficients $\alpha$ and $\gamma$, and general decay power $p$.
The conservative averaged equations are of the coupled-quintessence form studied in refs.~\cite{Amendola:1999qq, Amendola:1999er}.
The decay terms extend that system by allowing the tower to transfer energy to the fluid.

\subsection{The complete system} \label{app.: the complete system}

We consider the masses in eq.~(\ref{mass}), the decay rates in eq.~(\ref{decay rate}), and the potential in eq.~(\ref{modulus potential}).
As in the main text, $d_n$ denotes the multiplicity of level $n$.
The non-averaged equations are
\begin{subequations} \label{appendix: exact field equations}
\begin{align}
    & \ddot{\phi} + (d-1) H \dot{\phi} + V'(\phi) = \kappa_d \alpha \sum_n d_n \, m_n^2(\phi) \sigma_n^2, \\
    & \ddot{\sigma}_n + [(d-1) H + \Gamma_n(\phi)] \dot{\sigma}_n + m_n^2(\phi) \sigma_n = 0, \\[2.0ex]
    & \dot{\rho} + (d-1)(1+w) H \rho = \sum_n d_n \Gamma_n(\phi) \dot{\sigma}_n^2, \\[-1.0ex]
    & H^2 = \dfrac{2 \kappa_d^2}{(d-1)(d-2)} \, \biggl[ \dfrac{1}{2} \, \dot{\phi}^2 + V(\phi) + \sum_n \dfrac{d_n}{2} \, (\dot{\sigma}_n^2 + m_n^2 \sigma_n^2) + \rho \biggr].
\end{align}
\end{subequations}

Given $\smash{\theta_d = 2 \sqrt{d-1}/\sqrt{d-2}}$, we define the rescaled slopes
\begin{subequations} \label{appendix: slopes}
\begin{align}
    A & = \dfrac{2\alpha}{\theta_d} = \dfrac{\sqrt{d-2}}{\sqrt{d-1}} \, \alpha, \\
    c & = \dfrac{\gamma}{\theta_d} = \dfrac{1}{2} \, \dfrac{\sqrt{d-2}}{\sqrt{d-1}} \, \gamma.
\end{align}
\end{subequations}
Then, given $f = (d-1) H$, we also perform the change of variables
\begin{subequations} \label{appendix: normalized variables}
\begin{align}
    x & = \dfrac{\kappa_d}{\sqrt{d-1} \sqrt{d-2}} \dfrac{\dot{\phi}}{H}, \\
    y & = \dfrac{\sqrt{2} \, \kappa_d}{\sqrt{d-1} \sqrt{d-2}} \dfrac{\sqrt{V}}{H}, \\
    s_n & = \dfrac{\kappa_d}{\sqrt{d-1} \sqrt{d-2}} \dfrac{\dot{\sigma}_n}{H}, \\
    r_n & = \dfrac{\kappa_d}{\sqrt{d-1} \sqrt{d-2}} \dfrac{m_n \sigma_n}{H}, \\
    \omega_n & = \dfrac{m_n}{(d-1) H}, \\
    u_n & = \dfrac{\Gamma_n}{(d-1) H}, \\
    Z = z^2 & = \dfrac{2 \kappa_d^2}{(d-1)(d-2)} \dfrac{\rho}{H^2}.
\end{align}
\end{subequations}
Thus $x^2$, $y^2$, $d_n(s_n^2+r_n^2)$ and $Z$ are the energy fractions of the field kinetic energy, its potential, the $n$-th tower level and the fluid, respectively.
The Friedmann constraint is
\begin{equation} \label{appendix: exact constraint}
    x^2 + y^2 + \sum_n d_n (s_n^2+r_n^2) + z^2 = 1.
\end{equation}
If we define
\begin{equation} \label{appendix: exact K}
    K = x^2 + \sum_n d_n s_n^2 + \dfrac{1+w}{2} \, Z,
\end{equation}
the exact normalized equations become
\begin{subequations} \label{appendix: exact dynamical system}
\begin{align}
    \dfrac{\dot{x}}{f} & = (K-1) x + c y^2 + \A \sum_n d_n r_n^2, \\
    \dfrac{\dot{y}}{f} & = (K-cx) y, \\[0.8ex]
    \dfrac{\dot{s}_n}{f} & = (K-1-u_n) s_n - \omega_n r_n, \\[0.8ex]
    \dfrac{\dot{r}_n}{f} & = (K - \A x) r_n + \omega_n s_n, \\[0.8ex]
    \dfrac{\dot{\omega}_n}{f} & = (K - \A x) \omega_n, \\[0.8ex]
    \dfrac{\dot{u}_n}{f} & = (K-p\A x) u_n, \\[0.8ex]
    \dfrac{\dot{Z}}{f} & = (2K-1-w) Z + 2 \sum_n d_n u_n s_n^2, \\[-1.0ex]
    - \dfrac{\dot{f}}{f^2} & = K.
\end{align}
\end{subequations}
In particular, $\epsilon = (d-1) K$.
The common field dependence fixes the ratios
\begin{subequations}
\begin{align}
    \dfrac{\omega_n}{\omega_m} & = \dfrac{g_n}{g_m}, \\
    \dfrac{u_n}{u_m} & = \dfrac{\Gamma_n}{\Gamma_m} = \dfrac{\ab c_n \ab^2 g_n^p}{\ab c_m \ab^2 g_m^p}. \label{appendix: decay rate ratios}
\end{align}
\end{subequations}
Therefore, only one mass variable and one decay variable are independent.

Before proceeding, we observe that there is no critical point of the exact system with a populated tower and finite and non-zero $\omega_n$.
Indeed, $\dot{\omega}_n=0$ and non-zero $\omega_n$ requires $K=\A x$, after which $\dot{r}_n=0$ requires $s_n=0$, and $\dot{s}_n=0$ then requires $r_n=0$.
The averaged critical points fix the energy fractions, while $s_n$ and $r_n$ keep oscillating for every populated level.
As $\omega_n=0$ is not compatible with a rapidly-oscillating tower, as discussed around ineq.~(\ref{m_n/H condition}), we will focus on solutions where $\omega_n$ is non-decreasing.

\subsection{Oscillation averaging} \label{app.: oscillation averaging}

Let us revisit oscillation averaging from the perspective of the dynamical system.
For each populated mode, we may write $s_n = R_n \cos \theta_n$ and $r_n = R_n \sin \theta_n$.
The oscillator equations give
\begin{subequations} \label{appendix: polar equations}
\begin{align}
    \dfrac{\dot{\theta}_n}{f} & = \omega_n + (1-\A x+u_n) \sin \theta_n \cos \theta_n, \\
    \dfrac{\dot{R}_n}{f R_n} & = (K-1-u_n) \cos^2 \theta_n + (K - \A x) \sin^2 \theta_n.
\end{align}
\end{subequations}
Due to the boundedness of $K$ and $\A x$, via eq.~(\ref{appendix: exact constraint}), when $\omega_n \gg 1$ and $u_n/\omega_n \ll 1$, i.e. the conditions $H/m_n \ll 1$ and $\Gamma_n/m_n \ll 1$ in ineqs.~(\ref{m_n/H condition}, \ref{m_n/Gamma_n condition}) hold, the phase rotates much faster than the amplitude evolves.
No hierarchy for $\Gamma_n/H$ is necessary: a mode can decay faster than the expansion while completing many oscillations before decaying.\footnote{The coefficients must also vary slowly over an oscillation.
Here, we can write $\smash{\ab\dot{m}_n\ab/m_n^2 = \A \ab x \ab/\omega_n}$, $\smash{\ab\dot{H}\ab/H m_n = K/\omega_n}$, $\smash{\ab \dot{\Gamma}_n \ab/\Gamma_n m_n = p \A \ab x \ab / \omega_n}$, and $\smash{\ab\dot{V}\ab/V m_n = 2c \ab x \ab/\omega_n}$.
Since $\ab x \ab \leq 1$, $0 \leq K \leq 1$ and $\A \leq 1$ in the window of eq.~(\ref{swampland alpha window}), the first two ratios are small whenever $\omega_n \gg 1$, while the remaining ratios are small at fixed finite slopes and decay power, which we always assume. }

As explained in the main text, we consider an average over an interval containing many oscillations, during which the background and the oscillator envelope change negligibly.
To leading order, eqs.~(\ref{appendix: polar equations}) give $\dot{\theta}_n \simeq m_n$, while $R_n$, $m_n$ and $H$ are approximately constant over an oscillation.
By using $\de t \simeq \de \theta_n / m_n$, the time average $\smash{\langle \varphi^2 \rangle = \bigl[\int_{\theta_{n,1}}^{\theta_{n,2}} \de \theta_n \, \varphi^2 / \dot{\theta}_n \bigr] / \bigl[ \int_{\theta_{n,1}}^{\theta_{n,2}} \de \theta_n / \dot{\theta}_n} \bigr]$ of a function $\varphi^2$ therefore reduces to a uniform phase average, i.e.
\begin{subequations} \label{appendix: virial relations}
\begin{align}
    \langle s_n^2 \rangle & \simeq \dfrac{R_n^2}{2\pi} \int_0^{2\pi} \cos^2\theta_n \, \de\theta_n \simeq \dfrac{1}{2} \, \langle R_n^2 \rangle, \\
    \langle r_n^2 \rangle & \simeq \dfrac{R_n^2}{2\pi} \int_0^{2\pi} \sin^2\theta_n \, \de\theta_n \simeq \dfrac{1}{2} \, \langle R_n^2 \rangle.
\end{align}
\end{subequations}
In particular, we then have $\smash{\langle \rho_n \rangle \simeq \langle m_n^2 \sigma_n^2 \rangle \simeq \langle \dot{\sigma}_n^2 \rangle}$ and $\langle p_n \rangle \simeq 0$.
In the remainder of this appendix, $\rho_n$ denotes the averaged energy density of one state in level $n$.
Then $\langle \dot{\sigma}_n^2 \rangle \simeq \langle m_n^2 \sigma_n^2 \rangle \simeq \rho_n$.
Because $\smash{\ab \dot{\Gamma}_n \ab/\Gamma_n m_n = p\A \ab x \ab/\omega_n \ll 1}$, we are also justified in treating $\Gamma_n(\phi)$ as constant within this local average, which allows us to write $\smash{\langle \Gamma_n(\phi) \dot{\sigma}_n^2 \rangle \simeq \Gamma_n(\phi) \rho_n}$.
This argument applies to each mode separately and does not require a large number of populated levels.

In view of the time-averaging operation discussed above, we can now define
\begin{equation} \label{appendix: averaged tower variables}
    z_n = \dfrac{\sqrt{2} \, \kappa_d}{\sqrt{d-1} \sqrt{d-2}} \dfrac{\sqrt{d_n \rho_n}}{H},
\end{equation}
so that $z_n^2 \simeq d_n \langle s_n^2+r_n^2 \rangle$.
Then, the averaged constraint and expansion parameter are
\begin{subequations} \label{appendix: averaged constraint}
\begin{align}
    x^2 + y^2 + \sum_n z_n^2 + Z & = 1, \\
    K_w = x^2 + \dfrac{1}{2} \sum_n z_n^2 + \dfrac{1+w}{2} \, Z & = \dfrac{1}{2} \, (1+x^2-y^2+wZ),
\end{align}
\end{subequations}
and the complete averaged system is
\begin{subequations} \label{appendix: averaged dynamical system}
\begin{align}
    \dfrac{\dot{x}}{f} & = (K_w - 1) x + cy^2 + \dfrac{\A}{2} \sum_n z_n^2, \\
    \dfrac{\dot{y}}{f} & = (K_w - cx) y, \\
    \dfrac{\dot{z}_n}{f} & = \biggl[ K_w - \dfrac{1+\A x+u_n}{2} \biggr] z_n, \label{appendix: averaged dynamical system, zn} \\
    \dfrac{\dot{\omega}_n}{f} & = (K_w - \A x) \omega_n, \\
    \dfrac{\dot{u}_n}{f} & = (K_w - p\A x) u_n, \label{appendix: exact dynamical system, un} \\
    \dfrac{\dot{Z}}{f} & = 2 \Bigl( K_w - \dfrac{1+w}{2} \Bigr) Z + \sum_n u_n z_n^2, \label{appendix: exact dynamical system, Z} \\
    - \dfrac{\dot{f}}{f^2} & = K_w.
\end{align}
\end{subequations}
In particular, we have $\epsilon = (d-1) K_w$.

\subsection{Critical points and linear stability} \label{app.: averaged critical points}

We seek stationary values of $x$, $y$, $Z$, $z_n$ and $u_n$, while allowing the mass ratios $\omega_n$ to evolve, as discussed before.
For a given critical point, we can then discuss its stability by classifying the eigenvalues of the first-order perturbed dynamical system \cite{Copeland:2006wr}.
Negative real parts of the eigenvalues imply decay of perturbations in an expanding universe.

For convenience, we denote the total tower amplitude by
\begin{equation} \label{appendix: total tower amplitude}
    z_\sigma^2 = \sum_n z_n^2 = 1-x^2-y^2-Z.
\end{equation}
For each populated level, the stationarity condition $\dot{z}_n = 0$, from eq.~(\ref{appendix: averaged dynamical system, zn}), requires
\begin{equation} \label{appendix: tower stationarity}
    K_w = \dfrac{1+\A x+u_n}{2}.
\end{equation}
Therefore, all simultaneously populated levels must have the same decay rate $u_n = u$.
For $u>0$, eq.~(\ref{appendix: decay rate ratios}) requires that $\ab c_n \ab^2 g_n^p = \ab c_m \ab^2 g_m^p$ for all populated levels $n, m$.
For distinct decay rates, a critical point with $u>0$ can therefore contain only one populated level, possibly degenerate.
When all $u_n=0$, instead, only the total $z_\sigma^2$ is fixed, and its distribution among levels is arbitrary.
In view of the stationarity of the decay-rate equation in eq.~(\ref{appendix: exact dynamical system, un}), this induces a physically-impactful dichotomy between solutions with $u_n = 0$ for all levels, and those with $u>0$.
We therefore distinguish
these
two classes.
\begin{itemize}
    \item The first class of solutions is the one where $\smash{u_n=\Gamma_n/[(d-1)H]=0}$.
    Linearizing its evolution equation gives $\smash{\delta\dot{u}_n/f = (K_w-p\A x)\delta u_n}$, with the coefficient evaluated at the critical point.
    Perturbations of $K_w$ and $x$ multiply the vanishing background value of $u_n$ and therefore do not contribute at linear order.
    Thus $\lambda_\Gamma=K_w-p\A x$ is an eigenvalue of the Jacobian.
    Its negativity is part of the conditions for attraction and ensures that small positive ratios $\Gamma_n/H$ decrease towards zero, asymptotically fulfilling ineq.~(\ref{Gamma_n/H condition}).
    Physically, these are solutions with asymptotically negligible decays.

    \item The
    second class
    of solutions involves at least one
    $\smash{u_n = u > 0}$, whose stationarity requires $\smash{K_w=p\A x}$.
    In this case, the ratio $\smash{\Gamma_n/H}$ remains at a nonzero constant value, and
    therefore physically we observe persistent decays.
    Since ineq.~(\ref{Gamma_n/H condition}) is not necessarily fulfilled, decays can remain significant for the cosmological energy transfer.
    This does not itself imply tower depletion: at a populated critical point, both fractions stay constant even though both energy densities decrease.
    Whether such a balance attracts nearby solutions must be determined by its stability analysis.
\end{itemize}
We study these two classes of solutions separately.
In both cases, the validity of oscillation averaging must be checked independently.

\subsubsection{Asymptotically negligible decays}
To begin, we list all critical points with $\Gamma_n/H=0$ in table \ref{tab.: appendix conservative critical points}.
We label the points by the parameters associated with non-zero energy densities, as follows:
\begin{enumerate*}[label=]
    \item $\alpha$ denotes a populated tower, with $\Omega_\sigma > 0$;
    \item $w$ denotes a non-zero fluid energy density, with $\Omega_\rho > 0$;
    \item $\gamma$ denotes a non-zero potential energy density, with $\Omega_V > 0$.
\end{enumerate*}
Finally, the kination points with $\smash{\Omega_{\dot{\phi}} = 1}$ are denoted by $\mathrm{kin}_\pm$.
Then, in table \ref{tab.: appendix eigenvalues}, we list the stability of these critical points.
Since the check of linear stability is a standard but lengthy calculation, we omit the list of eigenvalues and just report all results.
We only address explicitly the non-trivial cases.

As explained above, this classification is considering attraction towards finite critical points with $\Gamma_n/H=0$, i.e. fulfilling ineq.~(\ref{Gamma_n/H condition}).
On the other hand, the averaging requirements $m_n/H\gg1$ and $m_n/\Gamma_n\gg1$ in eqs.~(\ref{m_n/H condition}, \ref{m_n/Gamma_n condition}) must be checked separately.
For $\gamma w$, $\alpha w$ and $\alpha \gamma$, the two coupled background modes have a negative eigenvalue sum and a positive product throughout their strict physical existence intervals.
Their real parts are therefore negative, and the additional conditions in table \ref{tab.: appendix eigenvalues} ensure that the remaining modes also decay.
Finally, at a populated point with vanishing normalized decay rates, changing the relative level abundances at fixed total tower fraction moves between tower stasis solutions with the same total fractions.

\begin{table}[htbp]
    \centering
    \small
    \setlength{\tabcolsep}{2pt}
    \renewcommand{\arraystretch}{1.6}
    \begin{tabular}{c c c c c c c}
        \hline
        point & $\Omega_{\dot{\phi}}$ & $\Omega_V$ & $\Omega_\sigma$ & $\Omega_\rho$ & $\epsilon$ & existence \\
        \hline
        $\mathrm{kin}_\pm$
        & $1$ & $0$ & $0$ & $0$ & $d-1$ & always \\[2.6ex]
        $w$
        & $0$ & $0$ & $0$ & $1$ & $\dfrac{d-1}{2}(1+w)$ & always \\[2.6ex]
        $\gamma$
        & $\dfrac{\gamma^2}{\theta_d^2}$
        & $1-\dfrac{\gamma^2}{\theta_d^2}$
        & $0$ & $0$
        & $\dfrac{d-2}{4}\gamma^2$
        & $\gamma\leq\theta_d$ \\[2.6ex]
        $\gamma w$
        & $\dfrac{\theta_d^2(1+w)^2}{4\gamma^2}$
        & $\dfrac{\theta_d^2(1-w^2)}{4\gamma^2}$
        & $0$
        & $1-\dfrac{\theta_d^2(1+w)}{2\gamma^2}$
        & $\dfrac{d-1}{2}(1+w)$
        & $\gamma^2\geq\dfrac{\theta_d^2}{2}(1+w)$ \\[2.6ex]
        $\alpha$
        & $\dfrac{4\alpha^2}{\theta_d^2}$
        & $0$
        & $1-\dfrac{4\alpha^2}{\theta_d^2}$
        & $0$
        & $\dfrac{d-1}{2} \Bigl[ 1 + \dfrac{d-2}{d-1} \alpha^2 \Bigr]$
        & $\alpha\leq\dfrac{\theta_d}{2}$ \\[2.6ex]
        $\alpha w$
        & $\dfrac{\theta_d^2w^2}{4\alpha^2}$
        & $0$
        & $\dfrac{\theta_d^2w(1-w)}{4\alpha^2}$
        & $1-\dfrac{\theta_d^2w}{4\alpha^2}$
        & $\dfrac{d-1}{2}(1+w)$
        & $\alpha^2\geq\dfrac{\theta_d^2w}{4}$ \\[2.6ex]
        $\alpha \gamma$
        & $\dfrac{\theta_d^2}{4(\gamma-\alpha)^2}$
        & $\dfrac{\theta_d^2-4\alpha(\gamma-\alpha)}{4(\gamma-\alpha)^2}$
        & $\dfrac{2\gamma(\gamma-\alpha)-\theta_d^2}{2(\gamma-\alpha)^2}$
        & $0$
        & $\dfrac{d-1}{2} \dfrac{\gamma}{\gamma-\alpha}$
        & $\left\lbrace\begin{aligned}
            \alpha & \leq \smash{\dfrac{\theta_d}{2}}, \\[2.0ex]
            \gamma & \geq \smash{\dfrac{\alpha+\sqrt{\alpha^2+2\theta_d^2}}{2}}, \\[2.0ex]
            \gamma & \leq \smash{\alpha+\dfrac{\theta_d^2}{4\alpha}}
        \end{aligned}\right.$ \\[6.8ex]
        \hline
    \end{tabular}
    \caption{Generic critical points with vanishing normalized decay rates $\smash{\Gamma_n/H}$, for $\smash{d>2}$, $\smash{0<w<1}$ and $\smash{\alpha,\gamma>0}$.
    All entries and existence conditions use physical parameters to facilitate comparison with the main text.
    The energy-fraction columns are $\smash{\Omega_{\dot{\phi}}=x^2}$, $\smash{\Omega_V=y^2}$, $\smash{\Omega_\sigma=\sum_n z_n^2}$, and $\smash{\Omega_\rho=Z}$ and $\smash{\epsilon=-\dot{H}/H^2}$.
    The two kination points have identical energy fractions and opposite signs of $\smash{\dot{\phi}}$.
    For $\smash{\alpha \gamma}$, the displayed interval is nonempty if $\smash{0<\alpha\leq\theta_d/2}$; strict inequalities at both bounds on $\smash{\gamma}$ give nonzero potential and tower fractions.
    Saturated bounds describe mergers with the other branches.}
    \label{tab.: appendix conservative critical points}
\end{table}

\begin{table}[htbp]
    \centering
    \small
    \setlength{\tabcolsep}{8pt}
    \renewcommand{\arraystretch}{1.6}
    \begin{tabular}{c c c}
        \hline
        point & conditions & local stability \\
        \hline \\[-3.0ex]
        $\mathrm{kin}_-$
        & always
        & repeller \\[2.4ex]

        $\mathrm{kin}_+$
        & $\gamma < \theta_d, \quad
           \alpha < \dfrac{\theta_d}{2}, \quad
           p\alpha < \dfrac{\theta_d}{2}$
        & repeller \\[1.6ex]
        & otherwise
        & saddle \\[2.4ex]

        $w$
        & always
        & saddle \\[3.4ex]

        $\gamma$
        & $\left\lbrace\begin{gathered}
            \gamma^2 < \smash{\dfrac{1+w}{2} \, \theta_d^2}, \\[2.6ex]
            \gamma(\gamma-\alpha) < \smash{\dfrac{1}{2} \, \theta_d^2}, \\[2.6ex]
            \gamma < 2p\alpha
        \end{gathered}\right.$
        & locally attracting \\[8.0ex]

        $\alpha$
        & $\left\lbrace \begin{gathered}
            \alpha^2 < \smash{\dfrac{w}{4} \, \theta_d^2}, \\[2.6ex]
            \alpha(\gamma-\alpha) > \smash{\dfrac{1}{4} \theta_d^2}, \\[2.6ex]
            (2p-1)\alpha^2 > \smash{\dfrac{1}{4} \theta_d^2}
        \end{gathered} \right.$
        & locally attracting \\[8.0ex]

        $\gamma w$
        & $\left\lbrace \begin{gathered}
            \gamma w<\alpha(1+w), \\[0.8ex]
            \gamma<2p\alpha
        \end{gathered} \right.$
        & locally attracting \\[4.0ex]

        $\alpha w$
        & $\left\lbrace \begin{gathered}
            \gamma w>\alpha(1+w), \\[0.8ex]
            2pw>1+w
        \end{gathered} \right.$
        & locally attracting \\[4.0ex]

        $\alpha \gamma$
        & $\left\lbrace \begin{gathered}
            \gamma w>\alpha(1+w),\\[0.8ex]
            \gamma<2p\alpha
        \end{gathered} \right.$
        & locally attracting \\[4.0ex]
        \hline
    \end{tabular}
    \caption{Local homogeneous stability, including decay-rate perturbations, at the points of table \ref{tab.: appendix conservative critical points}.
    All conditions use the physical slopes $\smash{\alpha}$ and $\smash{\gamma}$, with $\smash{d>2}$, $\smash{0<w<1}$ and $\smash{p>0}$, and assume strict physical existence.
    For $\smash{\gamma}$, $\smash{\alpha}$, $\smash{\gamma w}$, $\smash{\alpha w}$ and $\smash{\alpha \gamma}$, all displayed conditions must hold for attraction; otherwise, the point is a saddle.
    }
    \label{tab.: appendix eigenvalues}
\end{table}

Here, we discuss a continuous family of solutions that emerges at the interface between the stability regions of $\alpha w$-, $\gamma w$-, and $\alpha \gamma$-solutions.
For specific values of $d$ and $w$, this family has already been identified in ref.~\cite{SanchezGonzalez:2025uco}.
The stability conditions of the $\alpha w$- and $\gamma w$-solutions in table~\ref{tab.: appendix eigenvalues} single out the line $\smash{\gamma w = (1+w) \alpha}$, i.e.
\begin{equation}
    c = \dfrac{1+w}{2w} \, \A.
\end{equation}
On approaching this line from either side, the two solutions have the same limiting values of $x=w/\A$ and $u=0$, but generically different limiting values of $y$, $z_\sigma$ and $Z$.
In particular, one can see that the eigenvalues associated with perturbations $\delta y$ in $\alpha w$-solutions and perturbations $\delta z_\sigma$ in $\gamma w$-solutions both vanish.
A similar situation emerges along the same line between the $\gamma w$- and $\alpha \gamma$-solutions.
To understand this peculiarity, we seek critical points with simultaneously non-vanishing $y$, $z_\sigma$ and $Z$, which we denote by $\alpha \gamma w$.
In view of eqs.~(\ref{appendix: averaged dynamical system}), at $x=w/\A$ and $u=0$, the stationarity of $y$, $z_\sigma$ and $Z$ requires
\begin{equation}
    K_w = \dfrac{1+w}{2}.
\end{equation}
On top of this, the stationarity of $x$ and the Friedmann constraint in eqs. (\ref{appendix: averaged constraint}) give
\begin{subequations} \label{appendix: alpha gamma w}
\begin{align}
    x & = \dfrac{w}{\A}, \\
    z_\sigma^2 & = \dfrac{w (1-w)}{\A^2} - \dfrac{1+w}{w} \, y^2, \\
    Z & = 1 - \dfrac{w}{\A^2} + \dfrac{1}{w} \, y^2.
\end{align}
\end{subequations}
This is a continuous family of critical points parametrized by $y^2$, whose allowed range follows from $z_\sigma^2 \geq 0$ and $Z \geq 0$.
For $\A^2 \geq w$, this family connects the $\alpha w$- and $\gamma w$-solutions, recovered at $y = 0$ and $z_\sigma = 0$, respectively.
For $2w^2/(1+w) < \A^2 < w$, instead, the family connects the $\alpha \gamma$- and $\gamma w$-solutions, recovered at $Z=0$ and $z_\sigma=0$, respectively.
To determine the stability of this family, we eliminate $z_\sigma^2$ through the Friedmann constraint and linearize the system in $(x,y,Z,u)$.
As apparent from eqs.~(\ref{appendix: averaged dynamical system}), the evolution of $u$ is controlled by an independent block, with eigenvalue $\smash{\lambda_\Gamma = (1+w)/2 - p w}$.
For the reduced $(x,y,Z)$-system, the Jacobian has one vanishing eigenvalue, corresponding to the freedom in varying $y^2$, or equivalently $z_\sigma^2$ or $Z$, and two with negative real parts.

\subsubsection{Persistent decays}

Now, we focus on the class where formally we do not have $\Gamma_n/H = 0$, which we denote by $\alpha w \Gamma$.
Since this is a less standard case, compared to the standard stationary solutions in tables \ref{tab.: appendix conservative critical points} and \ref{tab.: appendix eigenvalues}, we discuss it in some detail.
As explained above, the populated levels must have a common decay rate, and we write $u=\Gamma/[(d-1) H]>0$.

Based on eq.~(\ref{appendix: exact dynamical system, un}), the stationarity of $u$ requires $K_w=p\A x$.
The stationarity of $y$ then requires
\begin{equation}
    0 = (K_w-cx)y = (p\A-c)xy.
\end{equation}
Since a populated tower ensures $K_w>0$, we also have $x=K_w/(p\A)>0$.
For generic slopes $c \neq p \A$, therefore, we must have $y=0$.
A nonzero $y$ is possible only for the fine-tuned slope $c=p\A$, which we do not consider here.

Substituting $K_w=p\A x$ into the tower stationarity condition in eq.~(\ref{appendix: averaged dynamical system, zn}) fixes $u$.
The field equation then determines $z_\sigma^2$, while the Friedmann constraint fixes $Z$.
Finally, consistency with the definition $2K_w=1+x^2+wZ$ gives a quadratic equation for $K_w$.
Altogether, we obtain
\begin{subequations} \label{appendix: persistent decay coordinates}
\begin{align}
    x & = \dfrac{K_w}{p \A}, \\
    u & = \dfrac{2p - 1}{p} K_w - 1, \label{appendix: persistent decay coordinates, u} \\
    z_\sigma^2 & = \dfrac{2 K_w (1 - K_w)}{p \A^2}, \label{appendix: persistent decay coordinates, zsigma} \\
    Z & = 1-\dfrac{K_w^2}{p^2 \A^2} - \dfrac{2 K_w (1 - K_w)}{p \A^2}.
\end{align}
\end{subequations}
For notational convenience, we also define the parabola
\begin{equation} \label{appendix: decay polynomial}
    Q(K_w) = [1 + (2p-1) w] K_w^2 - 2p (w + p \A^2) K_w + p^2 \A^2 (1+w) = 0,
\end{equation}
Importantly, not every root $Q=0$ corresponds to a physical result.
In particular, after averaging, the stationarity of $Z$ in eq.~(\ref{appendix: exact dynamical system, Z}) requires $\smash{(1 + w - 2 K_w) Z = u z_\sigma^2 > 0}$, i.e. $\smash{K_w < (1+w)/2}$.
Then, by eq.~(\ref{appendix: persistent decay coordinates, u}), we see that $u>0$ requires $K_w>p/(2p-1)$, with $p>1/2$.
A physical root must therefore lie in the interval
\begin{equation} \label{appendix: persistent decay, physical interval}
    \dfrac{p}{2p-1} < K_w < \dfrac{1+w}{2},
\end{equation}
which is nonempty only for $p>(1+w)/(2w)$.
For this reason, from now on we only consider
\begin{equation} \label{appendix: persistent decay, p-bound}
    p > \dfrac{1+w}{2w}.
\end{equation}
For $w=1/(d-1)$, this corresponds to $p>d/2$.
Since $K_w<1$, eq.~(\ref{appendix: persistent decay coordinates, zsigma}) ensures $\smash{z_\sigma^2>0}$.
The stationary fluid equation then also ensures $Z>0$.

Since the $\smash{K_w^2}$-coefficient in the parabola $Q$ is positive, to determine whether there are any roots $Q=0$ in the interval of eq.~(\ref{appendix: persistent decay, physical interval}) we evaluate
\begin{subequations}
\begin{align}
    Q\biggl(\dfrac{p}{2p-1}\biggr) & = \dfrac{p^2}{(2p-1)^2}[(2p-1)\A^2-1][(2p-1)w-1], \\
    Q\biggl(\dfrac{1+w}{2}\biggr) & = -\dfrac{1-w^2}{4}[(2p-1)w-1] < 0.
\end{align}
\end{subequations}
For $p>(1+w)/(2w)$, the second expression is negative.
Therefore, only the smaller root can lie inside the physical interval, and this happens precisely when the first expression is positive, i.e. if
\begin{equation} \label{appendix: persistent decay, A-bound}
    \A^2 > \dfrac{1}{2p-1}.
\end{equation}
For radiation and gravitational decays, ineqs.~(\ref{appendix: persistent decay, p-bound}, \ref{appendix: persistent decay, A-bound}) are fulfilled throughout the window in eq.~(\ref{swampland alpha window}).

To determine the stability of the solution, we must allow perturbations of $y$ and $z_n$ of the unpopulated levels, even though their critical-point values vanish.
Up to linear order in perturbations, $\delta y$ and $\delta z_n$ only appear in their own equations. As a result, each of these directions contributes one eigenvalue of the Jacobian,
\begin{subequations}
\begin{align}
    \lambda_V & = K_w-cx = K_w\biggl(1-\dfrac{c}{p\A}\biggr), \\
    \lambda_n & = K_w - \dfrac{1+\A x+u_n}{2} = \dfrac{u-u_n}{2}.
\end{align}
\end{subequations}
Thus the potential perturbation grows for $c<p\A$ and decays for $c>p\A$. Similarly, an unpopulated level that decays slower than the populated level introduces another growing direction, whereas a more rapidly decaying level is suppressed.
We must still determine the signs of the eigenvalues associated with $(x,Z,u)$.
Their $3 \times 3$ Jacobian obeys
\begin{subequations} \label{appendix: persistent decay stability}
\begin{align}
    \operatorname{tr}J & = 3K_w-2-w, \\
    \det J & = -\dfrac{K_w(1-K_w)\,u}{2p^2\A^2}\,\dfrac{\de Q}{\de K_w}.
\end{align}
\end{subequations}
The trace is negative because $K_w <(1+w)/2$ and $w<1$. The determinant on the other hand is positive since both the pre-factor and $\de Q/\de K_w$ are negative at the physical root. Together, these imply that the Jacobian of the $(x,Z,u)$ block has one positive real eigenvalue and two eigenvalues with negative real parts. Therefore, $\alpha w \Gamma$ is a saddle with one unstable direction from $(x,Z,u)$, one for each unpopulated level that decays more slowly than the populated level and one more if $c<p\A$.

\subsection{Residual towers and critical decay powers}
\label{app.: decay direction}

On the scaling solutions of eq.~(\ref{critical decay powers}), we have defined $\smash{p_{\mathrm{c}} = K_w/(\A x)}$, so that the eigenvalue associated to the decay rate reads $\smash{\lambda_\Gamma = K_w (1-p/p_{\mathrm{c}})}$.
For $p<p_{\mathrm{c}}$, the normalized decay rate grows already at linear order.
This destabilizes a populated solution, whereas on a tower-free background we must check the evolution of a residual tower fraction separately.
For $p=p_{\mathrm{c}}$, the linear term in the decay-rate equation vanishes.
On $\gamma$- and $\gamma w$, a growing $\Gamma_n/H$ turns out to be harmless.
That is, there is no tower left to sustain, and faster decays only remove any residue more quickly.
On the populated $\alpha$- and $\alpha w$-solutions, the case $p<p_{\mathrm{c}}$ is already settled at linear order, and only the borderline case $p=p_{\mathrm{c}}$ requires a second-order analysis.
Indeed, expanding eqs.~(\ref{appendix: averaged dynamical system})
to second order along the marginal direction, we find
\begin{subequations} \label{appendix: marginal decay flow}
\begin{align}
    \dfrac{\dot{u}_n}{f} & = B \, \bar{u}\, u_n, \\
    B_{\alpha w} & = \dfrac{1+w}{2w} + \dfrac{1-w}{2(\A^2-w)}, \\
    B_\alpha & = \dfrac{1 - \A^2}{2 (w - \A^2)},
\end{align}
\end{subequations}
up to higher-order corrections, where $\bar{u}=\sum_n u_n z_n^2/z_\sigma^2$.
Both coefficients are positive in the respective regions of stability against background perturbations.
Consequently, $\Gamma_n/H$ grows and neither solution is an attractor, although the departure from stasis is slow for initially small decay rates.

The $\gamma$- and $\gamma w$-solutions have a vanishing tower fraction.
Their stability against a residual tower must therefore be distinguished from the evolution of the normalized decay rates.

For convenience, now we reinstate physical variables.
The averaged level continuity equation and the definition of $\Omega_n$ give
\begin{equation}
    \dfrac{\dot{\Omega}_n}{H}
    = \biggl[
        2\epsilon-(d-1)
        -\kappa_d\alpha\dfrac{\dot{\phi}}{H}
        -\dfrac{\Gamma_n}{H}
    \biggr]\Omega_n.
\end{equation}
On either potential-supported scaling background,
\begin{equation}
    \kappa_d\dfrac{\dot{\phi}}{H}
    = \dfrac{2\epsilon}{\gamma}.
\end{equation}
Consequently, to leading order in the residual abundance,
\begin{equation}
    \dfrac{\dot{\Omega}_n}{H}
    = \biggl[
        2\epsilon-(d-1)
        -\dfrac{2\epsilon\alpha}{\gamma}
        -\dfrac{\Gamma_n}{H}
    \biggr]\Omega_n.
\end{equation}
Its integration gives eq.~(\ref{exit: prescribed tower fraction}), with $p_{\mathrm{c}}=\gamma/(2\alpha)$.
Although the decay source also perturbs the field/fluid background, such background perturbations multiply $\Omega_n$ in this equation and do not affect its leading growth rate.

When $\Gamma_n/H\to0$, the tower fraction decreases if
\begin{equation}
    \begin{cases}
        \displaystyle
        \gamma(\gamma-\alpha)<\dfrac{2(d-1)}{d-2},
        & \quad \gamma, \\[2.0ex]
        \displaystyle
        \gamma w<\alpha(1+w),
        & \quad \gamma w.
    \end{cases}
\end{equation}
These are the tower-perturbation conditions appearing in table \ref{tab.: appendix eigenvalues}.
They must be imposed together with stability of the field/fluid background and decay of the normalized decay-rate perturbation.

For $p<\gamma/(2\alpha)$, the ratio $\Gamma_n/H$ instead grows.
The corresponding integral $\Delta_n$ grows as a positive power of time.
Thus the residual tower fraction and the source $(\Gamma_n/H)\Omega_n$ both vanish asymptotically on the prescribed background, as in eqs.~(\ref{appendix: residual tower after exit}).
This is a consistent asymptotic suppression mechanism when the field/fluid background is stable and the averaging hierarchy remains valid.
It does not require attraction towards a finite value of $\Gamma_n/H$.

At $p=\gamma/(2\alpha)$, the normalized decay rate is constant on the scaling background.
A residual tower fraction decreases if
\begin{equation}
    \dfrac{\Gamma_n}{H}
    >
    \begin{cases}
        \displaystyle
        \dfrac{d-2}{2}\gamma(\gamma-\alpha)-(d-1),
        & \quad \gamma, \\[2.0ex]
        \displaystyle
        (d-1)\biggl[w-\dfrac{\alpha(1+w)}{\gamma}\biggr],
        & \quad \gamma w.
    \end{cases}
\end{equation}
A negative right-hand side means that expansion and mass variation already suppress the tower without decays.
A positive right-hand side instead requires a sufficiently large constant decay-rate ratio.
Saturation leaves the leading tower growth rate vanishing and requires a separate nonlinear analysis.

This equality is the special slope $\gamma=2p\alpha$, or $c=p\A$.
The mass and potential dependence then imply that $\Gamma_n/\sqrt{V}$ is constant.
Thus the value of $\Gamma_n/H$ on a background with fixed potential fraction is determined by the potential and decay-rate normalizations.
It is not an independently adjustable perturbation within a fixed model.
Equivalently, the dynamical system gives
\begin{equation}
    \dfrac{1}{f}\dfrac{\de}{\de t} \Bigl(\dfrac{u_n}{y} \Bigr) = (c-p\A)x\dfrac{u_n}{y}.
\end{equation}
The same normalization constraint applies to the populated $\alpha \gamma$-solution at its critical decay power.
Since its tower fraction is nonzero, the fractions must also respond to the decay source.
Its equality case therefore cannot be treated in the residual-tower approximation on an unchanged background, and we do not analyse this fine-tuned case further here.

\bibliographystyle{apsrev4-1}
\bibliography{refs.bib}

@article{Etheredge:2022opl,
    author = "Etheredge, Muldrow and Heidenreich, Ben and Kaya, Sami and Qiu, Yue and Rudelius, Tom",
    title = "{Sharpening the Distance Conjecture in Diverse Dimensions}",
    eprint = "2206.04063",
    archivePrefix = "arXiv",
    primaryClass = "hep-th",
    journal = "JHEP",
    volume = "12",
    pages = "114",
    year = "2022"
}

@article{Lee:2019wij,
    author = "Lee, Seung-Joo and Lerche, Wolfgang and Weigand, Timo",
    title = "{Emergent strings from infinite distance limits}",
    eprint = "1910.01135",
    archivePrefix = "arXiv",
    primaryClass = "hep-th",
    journal = "JHEP",
    volume = "02",
    pages = "190",
    year = "2022"
}

@article{Veneziano:2001ah,
    author = "Veneziano, G.",
    title = "{Large N bounds on, and compositeness limit of, gauge and gravitational interactions}",
    eprint = "hep-th/0110129",
    archivePrefix = "arXiv",
    journal = "JHEP",
    volume = "06",
    pages = "051",
    year = "2002"
}

@article{Dvali:2007hz,
    author = "Dvali, Gia",
    title = "{Black Holes and Large N Species Solution to the Hierarchy Problem}",
    eprint = "0706.2050",
    archivePrefix = "arXiv",
    primaryClass = "hep-th",
    journal = "Fortsch. Phys.",
    volume = "58",
    pages = "528--536",
    year = "2010"
}

@article{vandeHeisteeg:2023ubh,
    author = "van de Heisteeg, Damian and Vafa, Cumrun and Wiesner, Max",
    title = "{Bounds on Species Scale and the Distance Conjecture}",
    eprint = "2303.13580",
    archivePrefix = "arXiv",
    primaryClass = "hep-th",
    journal = "Fortsch. Phys.",
    volume = "71",
    pages = "2300143",
    year = "2023"
}

@article{Castellano:2023stg,
    author = "Castellano, Alberto and Ruiz, Ignacio and Valenzuela, Irene",
    title = "{Universal Pattern in Quantum Gravity at Infinite Distance}",
    eprint = "2311.01501",
    archivePrefix = "arXiv",
    primaryClass = "hep-th",
    reportNumber = "CERN-TH-2023-203",
    doi = "10.1103/PhysRevLett.132.181601",
    journal = "Phys. Rev. Lett.",
    volume = "132",
    number = "18",
    pages = "181601",
    year = "2024"
}

@article{Dienes:2021woi,
    author = "Dienes, Keith R. and Heurtier, Lucien and Huang, Fei and Kim, Doojin and Tait, Tim M. P. and Thomas, Brooks",
    title = "{Stasis in an expanding universe: A recipe for stable mixed-component cosmological eras}",
    eprint = "2111.04753",
    archivePrefix = "arXiv",
    primaryClass = "astro-ph.CO",
    journal = "Phys. Rev. D",
    volume = "105",
    pages = "023530",
    year = "2022"
}

@article{Dienes:2023ziv,
    author = "Dienes, Keith R. and Heurtier, Lucien and Huang, Fei and Tait, Tim M. P. and Thomas, Brooks",
    title = "{Stasis, stasis, triple stasis}",
    eprint = "2309.10345",
    archivePrefix = "arXiv",
    primaryClass = "astro-ph.CO",
    journal = "Phys. Rev. D",
    volume = "109",
    pages = "083508",
    year = "2024"
}

@article{Dienes:2024wnu,
    author = "Dienes, Keith R. and Heurtier, Lucien and Huang, Fei and Tait, Tim M. P. and Thomas, Brooks",
    title = "{Cosmological stasis from dynamical scalars: Tracking solutions and the possibility of a stasis-induced inflation}",
    eprint = "2406.06830",
    archivePrefix = "arXiv",
    primaryClass = "astro-ph.CO",
    journal = "Phys. Rev. D",
    volume = "110",
    pages = "123514",
    year = "2024"
}

@article{Huang:2025kpq,
    author = "Huang, Fei and Knapp-Perez, Valentina",
    title = "{Cosmological stasis from field-dependent decay}",
    eprint = "2502.20449",
    archivePrefix = "arXiv",
    primaryClass = "hep-ph",
    journal = "JHEP",
    volume = "09",
    pages = "072",
    year = "2025"
}

@article{Wetterich:1994bg,
    author = "Wetterich, C.",
    title = "{The Cosmon model for an asymptotically vanishing time dependent cosmological 'constant'}",
    eprint = "hep-th/9408025",
    archivePrefix = "arXiv",
    journal = "Astron. Astrophys.",
    volume = "301",
    pages = "321--328",
    year = "1995"
}

@article{Copeland:1997et,
    author = "Copeland, Edmund J. and Liddle, Andrew R. and Wands, David",
    title = "{Exponential potentials and cosmological scaling solutions}",
    eprint = "gr-qc/9711068",
    archivePrefix = "arXiv",
    journal = "Phys. Rev. D",
    volume = "57",
    pages = "4686--4690",
    year = "1998"
}

@article{Conlon:2022pnx,
    author = "Conlon, Joseph P. and Revello, Filippo",
    title = "{Catch-me-if-you-can: the overshoot problem and the weak/inflation hierarchy in string cosmology}",
    eprint = "2207.00567",
    archivePrefix = "arXiv",
    primaryClass = "hep-th",
    journal = "JHEP",
    volume = "11",
    pages = "155",
    year = "2022"
}

@article{Montero:2022prj,
	author = "Montero, Miguel and Vafa, Cumrun and Valenzuela, Irene",
	title = "{The dark dimension and the Swampland}",
	eprint = "2205.12293",
	archivePrefix = "arXiv",
	primaryClass = "hep-th",
	doi = "10.1007/JHEP02(2023)022",
	journal = "JHEP",
	volume = "02",
	pages = "022",
	year = "2023"
}

@article{Grimm:2004uq,
	author         = "Grimm, Thomas W. and Louis, Jan",
	title          = "{The Effective action of N = 1 Calabi-Yau orientifolds}",
	journal        = "Nucl. Phys.",
	volume         = "B699",
	year           = "2004",
	pages          = "387-426",
	doi            = "10.1016/j.nuclphysb.2004.08.005",
	eprint         = "hep-th/0403067",
	archivePrefix  = "arXiv",
	primaryClass   = "hep-th",
	reportNumber   = "LPTENS-04-14",
	SLACcitation   = "%%CITATION = HEP-TH/0403067;%%"
}

@article{Grana:2003ek,
	author         = "Grana, Mariana and Grimm, Thomas W. and Jockers, Hans and
	Louis, Jan",
	title          = "{Soft supersymmetry breaking in Calabi-Yau orientifolds
	with D-branes and fluxes}",
	journal        = "Nucl. Phys.",
	volume         = "B690",
	year           = "2004",
	pages          = "21-61",
	doi            = "10.1016/j.nuclphysb.2004.04.021",
	eprint         = "hep-th/0312232",
	archivePrefix  = "arXiv",
	primaryClass   = "hep-th",
	reportNumber   = "CPHT-RR-116-1203",
	SLACcitation   = "%%CITATION = HEP-TH/0312232;%%"
}

@article{Jockers:2004yj,
	author         = "Jockers, Hans and Louis, Jan",
	title          = "{The Effective action of D7-branes in N = 1 Calabi-Yau
	orientifolds}",
	journal        = "Nucl. Phys.",
	volume         = "B705",
	year           = "2005",
	pages          = "167-211",
	doi            = "10.1016/j.nuclphysb.2004.11.009",
	eprint         = "hep-th/0409098",
	archivePrefix  = "arXiv",
	primaryClass   = "hep-th",
	SLACcitation   = "%%CITATION = HEP-TH/0409098;%%"
}

@article{Giddings:2001yu,
	author         = "Giddings, Steven B. and Kachru, Shamit and Polchinski,
	Joseph",
	title          = "{Hierarchies from fluxes in string compactifications}",
	journal        = "Phys. Rev.",
	volume         = "D66",
	year           = "2002",
	pages          = "106006",
	doi            = "10.1103/PhysRevD.66.106006",
	eprint         = "hep-th/0105097",
	archivePrefix  = "arXiv",
	primaryClass   = "hep-th",
	reportNumber   = "SLAC-PUB-8807, NSF-ITP-01-37, SU-ITP-01-16",
	SLACcitation   = "%%CITATION = HEP-TH/0105097;%%"
}

@article{Conlon:2005ki,
	author         = "Conlon, Joseph P. and Quevedo, Fernando and Suruliz,
	Kerim",
	title          = "{Large-volume flux compactifications: Moduli spectrum and
	D3/D7 soft supersymmetry breaking}",
	journal        = "JHEP",
	volume         = "08",
	year           = "2005",
	pages          = "007",
	doi            = "10.1088/1126-6708/2005/08/007",
	eprint         = "hep-th/0505076",
	archivePrefix  = "arXiv",
	primaryClass   = "hep-th",
	reportNumber   = "DAMTP-2005-48",
	SLACcitation   = "%%CITATION = HEP-TH/0505076;%%"
}

@article{Camara:2004jj,
	author         = "Camara, Pablo G. and Ibanez, L. E. and Uranga, A. M.",
	title          = "{Flux-induced SUSY-breaking soft terms on D7-D3 brane
	systems}",
	journal        = "Nucl. Phys.",
	volume         = "B708",
	year           = "2005",
	pages          = "268-316",
	doi            = "10.1016/j.nuclphysb.2004.11.035",
	eprint         = "hep-th/0408036",
	archivePrefix  = "arXiv",
	primaryClass   = "hep-th",
	reportNumber   = "IFT-UAM-CSIC-04-36",
	SLACcitation   = "%%CITATION = HEP-TH/0408036;%%"
}

@article{Camara:2003ku,
	author         = "Camara, Pablo G. and Ibanez, L. E. and Uranga, A. M.",
	title          = "{Flux induced SUSY breaking soft terms}",
	journal        = "Nucl. Phys.",
	volume         = "B689",
	year           = "2004",
	pages          = "195-242",
	doi            = "10.1016/j.nuclphysb.2004.04.013",
	eprint         = "hep-th/0311241",
	archivePrefix  = "arXiv",
	primaryClass   = "hep-th",
	reportNumber   = "IFT-UAM-CSIC-03-42",
	SLACcitation   = "%%CITATION = HEP-TH/0311241;%%"
}

@article{Frey:2008xw,
	author         = "Frey, Andrew R. and Torroba, Gonzalo and Underwood, Bret
	and Douglas, Michael R.",
	title          = "{The Universal Kahler Modulus in Warped
	Compactifications}",
	journal        = "JHEP",
	volume         = "01",
	year           = "2009",
	pages          = "036",
	doi            = "10.1088/1126-6708/2009/01/036",
	eprint         = "0810.5768",
	archivePrefix  = "arXiv",
	primaryClass   = "hep-th",
	reportNumber   = "RUNHETC-2008-19, NSF-KITP-08-133",
	SLACcitation   = "%%CITATION = ARXIV:0810.5768;%%"
}

@article{Frey:2009qb,
	author         = "Frey, Andrew R. and Danos, Rebecca J. and Cline, James
	M.",
	title          = "{Warped Kaluza-Klein Dark Matter}",
	journal        = "JHEP",
	volume         = "11",
	year           = "2009",
	pages          = "102",
	doi            = "10.1088/1126-6708/2009/11/102",
	eprint         = "0908.1387",
	archivePrefix  = "arXiv",
	primaryClass   = "hep-th",
	SLACcitation   = "%%CITATION = ARXIV:0908.1387;%%"
}

@article{Burgess:2006mn,
	author         = "Burgess, C. P. and Camara, Pablo G. and de Alwis, S. P.
	and Giddings, S. B. and Maharana, Anshuman and Quevedo, F.
	and Suruliz, Kerim",
	title          = "{Warped Supersymmetry Breaking}",
	journal        = "JHEP",
	volume         = "04",
	year           = "2008",
	pages          = "053",
	doi            = "10.1088/1126-6708/2008/04/053",
	eprint         = "hep-th/0610255",
	archivePrefix  = "arXiv",
	primaryClass   = "hep-th",
	reportNumber   = "NSF-KITP-06-87, DAMTP-2006-78, CPHT-RR069-0906",
	SLACcitation   = "%%CITATION = HEP-TH/0610255;%%"
}

@article{Shiu:2008ry,
	author         = "Shiu, Gary and Torroba, Gonzalo and Underwood, Bret and
	Douglas, Michael R.",
	title          = "{Dynamics of Warped Flux Compactifications}",
	journal        = "JHEP",
	volume         = "06",
	year           = "2008",
	pages          = "024",
	doi            = "10.1088/1126-6708/2008/06/024",
	eprint         = "0803.3068",
	archivePrefix  = "arXiv",
	primaryClass   = "hep-th",
	reportNumber   = "MAD-TH-08-05, RUNHETC-2008-03",
	SLACcitation   = "%%CITATION = ARXIV:0803.3068;%%"
}

@article{Giddings:2005ff,
	author         = "Giddings, Steven B. and Maharana, Anshuman",
	title          = "{Dynamics of warped compactifications and the shape of
	the warped landscape}",
	journal        = "Phys. Rev.",
	volume         = "D73",
	year           = "2006",
	pages          = "126003",
	doi            = "10.1103/PhysRevD.73.126003",
	eprint         = "hep-th/0507158",
	archivePrefix  = "arXiv",
	primaryClass   = "hep-th",
	SLACcitation   = "%%CITATION = HEP-TH/0507158;%%"
}

@article{Balasubramanian:2005zx,
	author         = "Balasubramanian, Vijay and Berglund, Per and Conlon,
	Joseph P. and Quevedo, Fernando",
	title          = "{Systematics of moduli stabilisation in Calabi-Yau flux
	compactifications}",
	journal        = "JHEP",
	volume         = "03",
	year           = "2005",
	pages          = "007",
	doi            = "10.1088/1126-6708/2005/03/007",
	eprint         = "hep-th/0502058",
	archivePrefix  = "arXiv",
	primaryClass   = "hep-th",
	reportNumber   = "DAMTP-2005-10, UNH-05-01, UPR-1109-T",
	SLACcitation   = "%%CITATION = HEP-TH/0502058;%%"
}

@article{Becker:2002nn,
	author         = "Becker, Katrin and Becker, Melanie and Haack, Michael and
	Louis, Jan",
	title          = "{Supersymmetry breaking and alpha-prime corrections to
	flux induced potentials}",
	journal        = "JHEP",
	volume         = "06",
	year           = "2002",
	pages          = "060",
	doi            = "10.1088/1126-6708/2002/06/060",
	eprint         = "hep-th/0204254",
	archivePrefix  = "arXiv",
	primaryClass   = "hep-th",
	reportNumber   = "CALT-68-2379, UMD-PP-02-042, ROM2F-2002-10",
	SLACcitation   = "%%CITATION = HEP-TH/0204254;%%"
}

@article{Abel:2018zyt,
	author         = "Abel, Steven and Dudas, Emilian and Lewis, Daniel and
	Partouche, Hervé",
	title          = "{Stability and vacuum energy in open string models with
	broken supersymmetry}",
	journal        = "JHEP",
	volume         = "10",
	year           = "2019",
	pages          = "226",
	doi            = "10.1007/JHEP10(2019)226",
	eprint         = "1812.09714",
	archivePrefix  = "arXiv",
	primaryClass   = "hep-th",
	reportNumber   = "CPHT-RR117.122018, DCPT-18/37, IPPP/18/112",
	SLACcitation   = "%%CITATION = ARXIV:1812.09714;%%"
}

@article{Palti:2019pca,
	author = "Palti, Eran",
	title = "{The Swampland: Introduction and Review}",
	eprint = "1903.06239",
	archivePrefix = "arXiv",
	primaryClass = "hep-th",
	reportNumber = "MPP-2019-53",
	doi = "10.1002/prop.201900037",
	journal = "Fortsch. Phys.",
	volume = "67",
	number = "6",
	pages = "1900037",
	year = "2019"
}

@article{Rudelius:2021oaz,
	author = "Rudelius, Tom",
	title = "{Dimensional reduction and (Anti) de Sitter bounds}",
	eprint = "2101.11617",
	archivePrefix = "arXiv",
	primaryClass = "hep-th",
	doi = "10.1007/JHEP08(2021)041",
	journal = "JHEP",
	volume = "08",
	pages = "041",
	year = "2021"
}

@article{Ooguri:2018wrx,
	author = "Ooguri, Hirosi and Palti, Eran and Shiu, Gary and Vafa, Cumrun",
	title = "{Distance and de Sitter Conjectures on the Swampland}",
	eprint = "1810.05506",
	archivePrefix = "arXiv",
	primaryClass = "hep-th",
	doi = "10.1016/j.physletb.2018.11.018",
	journal = "Phys. Lett. B",
	volume = "788",
	pages = "180--184",
	year = "2019"
}

@article{Rudelius:2021azq,
	author = "Rudelius, Tom",
	title = "{Asymptotic observables and the swampland}",
	eprint = "2106.09026",
	archivePrefix = "arXiv",
	primaryClass = "hep-th",
	doi = "10.1103/PhysRevD.104.126023",
	journal = "Phys. Rev. D",
	volume = "104",
	number = "12",
	pages = "126023",
	year = "2021"
}

@article{Bedroya:2019snp,
	author = "Bedroya, Alek and Vafa, Cumrun",
	title = "{Trans-Planckian Censorship and the Swampland}",
	eprint = "1909.11063",
	archivePrefix = "arXiv",
	primaryClass = "hep-th",
	doi = "10.1007/JHEP09(2020)123",
	journal = "JHEP",
	volume = "09",
	pages = "123",
	year = "2020"
}

@article{Grimm:2019ixq,
	author = "Grimm, Thomas W. and Li, Chongchuo and Valenzuela, Irene",
	title = "{Asymptotic Flux Compactifications and the Swampland}",
	eprint = "1910.09549",
	archivePrefix = "arXiv",
	primaryClass = "hep-th",
	doi = "10.1007/JHEP06(2020)009",
	journal = "JHEP",
	volume = "06",
	pages = "009",
	year = "2020",
	note = "[Erratum: JHEP 01, 007 (2021)]"
}

@article{Grimm:2004ua,
	author = "Grimm, Thomas W. and Louis, Jan",
	title = "{The Effective action of type IIA Calabi-Yau orientifolds}",
	eprint = "hep-th/0412277",
	archivePrefix = "arXiv",
	doi = "10.1016/j.nuclphysb.2005.04.007",
	journal = "Nucl. Phys. B",
	volume = "718",
	pages = "153--202",
	year = "2005"
}

@article{Ooguri:2006in,
	author = "Ooguri, Hirosi and Vafa, Cumrun",
	title = "{On the Geometry of the String Landscape and the Swampland}",
	eprint = "hep-th/0605264",
	archivePrefix = "arXiv",
	reportNumber = "CALT-68-2600, HUTP-06-A017",
	doi = "10.1016/j.nuclphysb.2006.10.033",
	journal = "Nucl. Phys. B",
	volume = "766",
	pages = "21--33",
	year = "2007"
}

@article{Cicoli:2020noz,
	author = "Cicoli, Michele and Dibitetto, Giuseppe and Pedro, Francisco G.",
	title = "{Out of the Swampland with Multifield Quintessence?}",
	eprint = "2007.11011",
	archivePrefix = "arXiv",
	primaryClass = "hep-th",
	doi = "10.1007/JHEP10(2020)035",
	journal = "JHEP",
	volume = "10",
	pages = "035",
	year = "2020"
}

@article{Shiu:2023fhb,
	author = "Shiu, Gary and Tonioni, Flavio and Tran, Hung V.",
	title = "{Late-time attractors and cosmic acceleration}",
	eprint = "2306.07327",
	archivePrefix = "arXiv",
	primaryClass = "hep-th",
	doi = "10.1103/PhysRevD.108.063528",
	journal = "Phys. Rev. D",
	volume = "108",
	number = "6",
	pages = "063528",
	year = "2023"
}

@article{Apers:2022cyl,
	author = "Apers, Fien and Conlon, Joseph P. and Mosny, Martin and Revello, Filippo",
	title = "{Kination, meet Kasner: on the asymptotic cosmology of string compactifications}",
	eprint = "2212.10293",
	archivePrefix = "arXiv",
	primaryClass = "hep-th",
	doi = "10.1007/JHEP08(2023)156",
	journal = "JHEP",
	volume = "08",
	pages = "156",
	year = "2023"
}

@article{Apers:2024ffe,
	author = "Apers, Fien and Conlon, Joseph P. and Copeland, Edmund J. and Mosny, Martin and Revello, Filippo",
	title = "{String Theory and the First Half of the Universe}",
	eprint = "2401.04064",
	archivePrefix = "arXiv",
	primaryClass = "hep-th",
	month = "1",
	year = "2024"
}

@article{Hebecker:2018vxz,
	author = "Hebecker, Arthur and Wrase, Timm",
	title = "{The Asymptotic dS Swampland Conjecture - a Simplified Derivation and a Potential Loophole}",
	eprint = "1810.08182",
	archivePrefix = "arXiv",
	primaryClass = "hep-th",
	doi = "10.1002/prop.201800097",
	journal = "Fortsch. Phys.",
	volume = "67",
	number = "1-2",
	pages = "1800097",
	year = "2019"
}

@article{McAllister:2023vgy,
	author = "McAllister, Liam and Quevedo, Fernando",
	title = "{Moduli Stabilization in String Theory}",
	eprint = "2310.20559",
	archivePrefix = "arXiv",
	primaryClass = "hep-th",
	month = "10",
	year = "2023"
}

@article{Cicoli:2023opf,
	author = "Cicoli, Michele and Conlon, Joseph P. and Maharana, Anshuman and Parameswaran, Susha and Quevedo, Fernando and Zavala, Ivonne",
	title = "{String cosmology: From the early universe to today}",
	eprint = "2303.04819",
	archivePrefix = "arXiv",
	primaryClass = "hep-th",
	doi = "10.1016/j.physrep.2024.01.002",
	journal = "Phys. Rept.",
	volume = "1059",
	pages = "1--155",
	year = "2024"
}

@article{Brustein:1992nk,
	author = "Brustein, Ram and Steinhardt, Paul J.",
	title = "{Challenges for superstring cosmology}",
	eprint = "hep-th/9212049",
	archivePrefix = "arXiv",
	reportNumber = "UPR-541-T",
	doi = "10.1016/0370-2693(93)90384-T",
	journal = "Phys. Lett. B",
	volume = "302",
	pages = "196--201",
	year = "1993"
}

@article{Copeland:2006wr,
	author = "Copeland, Edmund J. and Sami, M. and Tsujikawa, Shinji",
	title = "{Dynamics of dark energy}",
	eprint = "hep-th/0603057",
	archivePrefix = "arXiv",
	doi = "10.1142/S021827180600942X",
	journal = "Int. J. Mod. Phys. D",
	volume = "15",
	pages = "1753--1936",
	year = "2006"
}

@article{Scalisi:2018eaz,
	author = "Scalisi, Marco and Valenzuela, Irene",
	title = "{Swampland distance conjecture, inflation and $\alpha$-attractors}",
	eprint = "1812.07558",
	archivePrefix = "arXiv",
	primaryClass = "hep-th",
	doi = "10.1007/JHEP08(2019)160",
	journal = "JHEP",
	volume = "08",
	pages = "160",
	year = "2019"
}

@article{vandeHeisteeg:2023uxj,
	author = "van de Heisteeg, Damian and Vafa, Cumrun and Wiesner, Max and Wu, David H.",
	title = "{Bounds on field range for slowly varying positive potentials}",
	eprint = "2305.07701",
	archivePrefix = "arXiv",
	primaryClass = "hep-th",
	doi = "10.1007/JHEP02(2024)175",
	journal = "JHEP",
	volume = "02",
	pages = "175",
	year = "2024"
}

@article{Calderon-Infante:2023ler,
	author = "Calder\'on-Infante, Jos\'e and Castellano, Alberto and Herr\'aez, Alvaro and Ib\'a\~nez, Luis E.",
	title = "{Entropy bounds and the species scale distance conjecture}",
	eprint = "2306.16450",
	archivePrefix = "arXiv",
	primaryClass = "hep-th",
	reportNumber = "CERN-TH-2023-113",
	doi = "10.1007/JHEP01(2024)039",
	journal = "JHEP",
	volume = "01",
	pages = "039",
	year = "2024"
}

@article{Casas:2024jbw,
	author = "Casas, Gonzalo F. and Ib\'a\~nez, Luis E.",
	title = "{Modular Invariant Starobinsky Inflation and the Species Scale}",
	eprint = "2407.12081",
	archivePrefix = "arXiv",
	primaryClass = "hep-th",
	reportNumber = "IFT-UAM/CSIC-24-105",
	month = "7",
	year = "2024"
}

@article{Das:2005yj,
	author = "Das, Subinoy and Corasaniti, Pier Stefano and Khoury, Justin",
	title = "{Super-acceleration as signature of dark sector interaction}",
	eprint = "astro-ph/0510628",
	archivePrefix = "arXiv",
	doi = "10.1103/PhysRevD.73.083509",
	journal = "Phys. Rev. D",
	volume = "73",
	pages = "083509",
	year = "2006"
}

@article{Amendola:1999qq,
	author = "Amendola, Luca",
	title = "{Scaling solutions in general nonminimal coupling theories}",
	eprint = "astro-ph/9904120",
	archivePrefix = "arXiv",
	doi = "10.1103/PhysRevD.60.043501",
	journal = "Phys. Rev. D",
	volume = "60",
	pages = "043501",
	year = "1999"
}

@article{Amendola:1999er,
	author = "Amendola, Luca",
	title = "{Coupled quintessence}",
	eprint = "astro-ph/9908023",
	archivePrefix = "arXiv",
	doi = "10.1103/PhysRevD.62.043511",
	journal = "Phys. Rev. D",
	volume = "62",
	pages = "043511",
	year = "2000"
}

@article{Billyard:2000bh,
	author = "Billyard, Andrew P. and Coley, Alan A.",
	title = "{Interactions in scalar field cosmology}",
	eprint = "astro-ph/9908224",
	archivePrefix = "arXiv",
	reportNumber = "DAL-98-08",
	doi = "10.1103/PhysRevD.61.083503",
	journal = "Phys. Rev. D",
	volume = "61",
	pages = "083503",
	year = "2000"
}

@article{SanchezGonzalez:2025uco,
    author = "S{\'a}nchez Gonz{\'a}lez, Noelia and Conlon, Joseph P. and Copeland, Edmund J. and Hardy, Edward",
    title = "{Dynamical systems and superstring phases in the early universe}",
    eprint = "2505.14187",
    archivePrefix = "arXiv",
    primaryClass = "hep-ph",
    doi = "10.1007/JHEP10(2025)121",
    journal = "JHEP",
    volume = "10",
    pages = "121",
    year = "2025"
}

@article{Kane:2015jia,
	author = "Kane, Gordon and Sinha, Kuver and Watson, Scott",
	title = "{Cosmological Moduli and the Post-Inflationary Universe: A Critical Review}",
	eprint = "1502.07746",
	archivePrefix = "arXiv",
	primaryClass = "hep-th",
	doi = "10.1142/S0218271815300220",
	journal = "Int. J. Mod. Phys. D",
	volume = "24",
	number = "08",
	pages = "1530022",
	year = "2015"
}

@article{Han:1998sg,
	author = "Han, Tao and Lykken, Joseph D. and Zhang, Ren-Jie",
	title = "{On Kaluza-Klein states from large extra dimensions}",
	eprint = "hep-ph/9811350",
	archivePrefix = "arXiv",
	reportNumber = "MADPH-98-1092, FERMILAB-PUB-98-364",
	doi = "10.1103/PhysRevD.59.105006",
	journal = "Phys. Rev. D",
	volume = "59",
	pages = "105006",
	year = "1999"
}

@article{Chialva:2003hg,
	author = "Chialva, Diego and Iengo, Roberto and Russo, Jorge G.",
	title = "{Decay of long-lived massive closed superstring states: Exact results}",
	eprint = "hep-th/0310283",
	archivePrefix = "arXiv",
	reportNumber = "SISSA-94-2003-EP",
	doi = "10.1088/1126-6708/2003/12/014",
	journal = "JHEP",
	volume = "12",
	pages = "014",
	year = "2003"
}

@article{Iengo:2006gm,
	author = "Iengo, Roberto and Russo, Jorge G.",
	title = "{Handbook on string decay}",
	eprint = "hep-th/0601072",
	archivePrefix = "arXiv",
	doi = "10.1088/1126-6708/2006/02/041",
	journal = "JHEP",
	volume = "02",
	pages = "041",
	year = "2006"
}

@article{Anchordoqui:2008hi,
	author = "Anchordoqui, Luis A. and Goldberg, Haim and Taylor, Tomasz R.",
	title = "{Decay widths of lowest massive Regge excitations of open strings}",
	eprint = "0806.3420",
	archivePrefix = "arXiv",
	primaryClass = "hep-ph",
	reportNumber = "LMU-ASC-36-08",
	doi = "10.1016/j.physletb.2008.09.003",
	journal = "Phys. Lett. B",
	volume = "668",
	pages = "373--377",
	year = "2008"
}

@article{Castellano:2023jjt,
    author = "Castellano, Alberto and Ruiz, Ignacio and Valenzuela, Irene",
    title = "{Stringy evidence for a universal pattern at infinite distance}",
    eprint = "2311.01536",
    archivePrefix = "arXiv",
    primaryClass = "hep-th",
    reportNumber = "CERN-TH-2023-204",
    doi = "10.1007/JHEP06(2024)037",
    journal = "JHEP",
    volume = "06",
    pages = "037",
    year = "2024"
}

@article{Barrow:1991dn,
    author = "Barrow, John D. and Copeland, Edmund J. and Liddle, Andrew R.",
    title = "{The Evolution of black holes in an expanding universe}",
    reportNumber = "SUSSEX-AST-91-5-1",
    journal = "Mon. Not. Roy. Astron. Soc.",
    volume = "253",
    pages = "675--682",
    year = "1991"
}

@article{Stewart:2026iuh,
    author = "Stewart, Alexander",
    title = "{Cosmological stasis and the coupled dark sector of the Dark Dimension}",
    eprint = "2609.25230",
    archivePrefix = "arXiv",
    primaryClass = "hep-ph",
    month = "9",
    year = "2026"
}

@article{Martin:2013tda,
    author = "Martin, Jerome and Ringeval, Christophe and Vennin, Vincent",
    title = "{Encyclop{\ae}dia Inflationaris}: {Opiparous Edition}",
    eprint = "1303.3787",
    archivePrefix = "arXiv",
    primaryClass = "astro-ph.CO",
    doi = "10.1016/j.dark.2024.101653",
    journal = "Phys. Dark Univ.",
    volume = "5-6",
    pages = "75--235",
    year = "2014"
}

@article{Allahverdi:2020bys,
    author = "Allahverdi, Rouzbeh and others",
    title = "{The First Three Seconds: a Review of Possible Expansion Histories of the Early Universe}",
    eprint = "2006.16182",
    archivePrefix = "arXiv",
    primaryClass = "astro-ph.CO",
    reportNumber = "FERMILAB-PUB-20-242-A, KCL-PH-TH/2020-33, KEK-Cosmo-257,
  KEK-TH-2231, IPMU20-0070, PI/UAN-2020-674FT, RUP-20-22",
    doi = "10.21105/astro.2006.16182",
    journal = "Open J. Astrophys.",
    volume = "4",
    pages = "astro.2006.16182",
    year = "2021"
}

@article{Shiu:2025ycw,
    author = "Shiu, Gary and Tonioni, Flavio and Tran, Hung V.",
    title = "{Long-lived SEC violation via DM/DE couplings}",
    eprint = "2506.19914",
    archivePrefix = "arXiv",
    primaryClass = "hep-th",
    doi = "10.1007/JHEP02(2026)042",
    journal = "JHEP",
    volume = "02",
    pages = "042",
    year = "2026"
}

@article{Cribiori:2025oek,
    author = "Cribiori, Niccol{\`o} and Tonioni, Flavio",
    title = "{Cosmological constraints from UV/IR mixing}",
    eprint = "2507.02738",
    archivePrefix = "arXiv",
    primaryClass = "hep-th",
    doi = "10.1007/JHEP02(2026)035",
    journal = "JHEP",
    volume = "02",
    pages = "035",
    year = "2026"
}

@article{Vafa:2005ui,
    author = "Vafa, Cumrun",
    title = "{The String landscape and the swampland}",
    eprint = "hep-th/0509212",
    archivePrefix = "arXiv",
    reportNumber = "HUTP-05-A043",
    month = "9",
    year = "2005"
}

@article{vanBeest:2021lhn,
    author = "van Beest, Marieke and Calder{\'o}n-Infante, Jos{\'e} and Mirfendereski, Delaram and Valenzuela, Irene",
    title = "{Lectures on the Swampland Program in String Compactifications}",
    eprint = "2102.01111",
    archivePrefix = "arXiv",
    primaryClass = "hep-th",
    doi = "10.1016/j.physrep.2022.09.002",
    journal = "Phys. Rept.",
    volume = "989",
    pages = "1--50",
    year = "2022"
}

@article{Bean:2001wt,
    author = "Bean, Rachel and Hansen, Steen H. and Melchiorri, Alessandro",
    title = "{Early universe constraints on a primordial scaling field}",
    eprint = "astro-ph/0104162",
    archivePrefix = "arXiv",
    doi = "10.1103/PhysRevD.64.103508",
    journal = "Phys. Rev. D",
    volume = "64",
    pages = "103508",
    year = "2001"
}

@article{ValeixoBento:2025bmv,
    author = "Valeixo Bento, Bruno and Melo, Jo{\~a}o F.",
    title = "{EFT {\&} species scale: friends or foes?}",
    eprint = "2501.08230",
    archivePrefix = "arXiv",
    primaryClass = "hep-th",
    doi = "10.1007/JHEP05(2025)212",
    journal = "JHEP",
    volume = "05",
    pages = "212",
    year = "2025"
}

@article{Brunelli:2025eif,
    author = "Brunelli, Luca and Cicoli, Michele and Gil Pedro, Francisco",
    title = "{Dynamics of cosmic superstrings and the overshoot problem}",
    eprint = "2510.06359",
    archivePrefix = "arXiv",
    primaryClass = "hep-th",
    doi = "10.1088/1475-7516/2026/05/042",
    journal = "JCAP",
    volume = "05",
    pages = "042",
    year = "2026"
}

@article{Conlon:2025mqt,
    author = "Conlon, Joseph P. and Copeland, Edmund J. and Hardy, Edward and S{\'a}nchez Gonz{\'a}lez, Noelia",
    title = "{High-frequency gravitational waves from superstring phases in the early universe}",
    eprint = "2511.16404",
    archivePrefix = "arXiv",
    primaryClass = "hep-ph",
    doi = "10.1007/JHEP08(2026)092",
    journal = "JHEP",
    volume = "08",
    pages = "092",
    year = "2026"
}

@article{Blanco-Pillado:2020wjn,
    author = "Blanco-Pillado, Jose J. and Sousa, Kepa and Urkiola, Mikel A. and Wachter, Jeremy M.",
    title = "{Towards a complete mass spectrum of type-IIB flux vacua at large complex structure}",
    eprint = "2007.10381",
    archivePrefix = "arXiv",
    primaryClass = "hep-th",
    doi = "10.1007/JHEP04(2021)149",
    journal = "JHEP",
    volume = "04",
    pages = "149",
    year = "2021"
}

@article{Blumenhagen:2010ja,
    author = "Blumenhagen, Ralph and Collinucci, Andres and Jurke, Benjamin",
    title = "{On Instanton Effects in F-theory}",
    eprint = "1002.1894",
    archivePrefix = "arXiv",
    primaryClass = "hep-th",
    reportNumber = "MPP-2010-11, LMU-ASC-05-10",
    doi = "10.1007/JHEP08(2010)079",
    journal = "JHEP",
    volume = "08",
    pages = "079",
    year = "2010"
}

@article{Giryavets:2003vd,
    author = "Giryavets, Alexander and Kachru, Shamit and Tripathy, Prasanta K. and Trivedi, Sandip P.",
    title = "{Flux compactifications on Calabi-Yau threefolds}",
    eprint = "hep-th/0312104",
    archivePrefix = "arXiv",
    reportNumber = "SLAC-PUB-10259, SU-ITP-03-33, TIFR-TH-03-26",
    doi = "10.1088/1126-6708/2004/04/003",
    journal = "JHEP",
    volume = "04",
    pages = "003",
    year = "2004"
}

@article{Giryavets:2004zr,
    author = "Giryavets, Alexander and Kachru, Shamit and Tripathy, Prasanta K.",
    title = "{On the taxonomy of flux vacua}",
    eprint = "hep-th/0404243",
    archivePrefix = "arXiv",
    reportNumber = "SLAC-PUB-10425, HUTP-04-A019, TIFR-TH-04-11",
    doi = "10.1088/1126-6708/2004/08/002",
    journal = "JHEP",
    volume = "08",
    pages = "002",
    year = "2004"
}

@article{Gonzalo:2022jac,
    author = "Gonzalo, Eduardo and Montero, Miguel and Obied, Georges and Vafa, Cumrun",
    title = "{Dark dimension gravitons as dark matter}",
    eprint = "2209.09249",
    archivePrefix = "arXiv",
    primaryClass = "hep-ph",
    doi = "10.1007/JHEP11(2023)109",
    journal = "JHEP",
    volume = "11",
    pages = "109",
    year = "2023"
}

@article{Jockers:2005zy,
    author = "Jockers, Hans and Louis, Jan",
    title = "{D-terms and F-terms from D7-brane fluxes}",
    eprint = "hep-th/0502059",
    archivePrefix = "arXiv",
    doi = "10.1016/j.nuclphysb.2005.04.011",
    journal = "Nucl. Phys. B",
    volume = "718",
    pages = "203--246",
    year = "2005"
}

@article{Burgess:2023pnk,
    author = "Burgess, C. P. and Quevedo, F.",
    title = "{Perils of towers in the swamp: dark dimensions and the robustness of EFTs}",
    eprint = "2304.03902",
    archivePrefix = "arXiv",
    primaryClass = "hep-th",
    doi = "10.1007/JHEP09(2023)159",
    journal = "JHEP",
    volume = "09",
    pages = "159",
    year = "2023"
}

@article{Bourliot:2009na,
    author = "Bourliot, Francois and Kounnas, Costas and Partouche, Herve",
    title = "{Attraction to a radiation-like era in early superstring cosmologies}",
    eprint = "0902.1892",
    archivePrefix = "arXiv",
    primaryClass = "hep-th",
    reportNumber = "CPHT-RR089-1208, LPTENS-08-64",
    doi = "10.1016/j.nuclphysb.2009.03.006",
    journal = "Nucl. Phys. B",
    volume = "816",
    pages = "227--255",
    year = "2009"
}

@article{Coudarchet:2018ezq,
    author = "Coudarchet, Thibaut and Heurtier, Lucien and Partouche, Herve",
    title = "{Spontaneous dark-matter mass generation along cosmological attractors in string theory}",
    eprint = "1812.10134",
    archivePrefix = "arXiv",
    primaryClass = "hep-th",
    doi = "10.1007/JHEP03(2019)117",
    journal = "JHEP",
    volume = "03",
    pages = "117",
    year = "2019"
}

@article{Eroncel:2025bcb,
    author = {Er{\"o}ncel, Cem and Gouttenoire, Yann and Sato, Ryosuke and Servant, G{\'e}raldine and Simakachorn, Peera},
    title = "{Universal Bound on the Duration of a Kination Era}",
    eprint = "2501.17226",
    archivePrefix = "arXiv",
    primaryClass = "hep-ph",
    doi = "10.1103/k7ty-gwjg",
    journal = "Phys. Rev. Lett.",
    volume = "135",
    number = "10",
    pages = "101002",
    year = "2025"
}

@article{Burgess:2003jk,
    author = "Burgess, C. P.",
    title = "{Quantum gravity in everyday life: General relativity as an effective field theory}",
    eprint = "gr-qc/0311082",
    archivePrefix = "arXiv",
    doi = "10.12942/lrr-2004-5",
    journal = "Living Rev. Rel.",
    volume = "7",
    pages = "5--56",
    year = "2004"
}

@inproceedings{Conlon:2024ene,
    author = "Conlon, Joseph P.",
    title = "{String Theory and the Early Universe: Constraints and Opportunities}",
    booktitle = "{58th Rencontres de Moriond on Cosmology}",
    eprint = "2405.19118",
    archivePrefix = "arXiv",
    primaryClass = "astro-ph.CO",
    month = "5",
    year = "2024"
}

@article{Andriot:2025cyi,
    author = "Andriot, David and Cribiori, Niccol{\`o} and Van Riet, Thomas",
    title = "{Scale separation, rolling solutions, and entropy bounds}",
    eprint = "2504.08634",
    archivePrefix = "arXiv",
    primaryClass = "hep-th",
    doi = "10.1103/5rkw-5qfk",
    journal = "Phys. Rev. D",
    volume = "112",
    number = "2",
    pages = "026028",
    year = "2025"
}

@book{Baumann:2022mni,
    author = "Baumann, Daniel",
    title = "{Cosmology}",
    doi = "10.1017/9781108937092",
    isbn = "978-1-108-93709-2, 978-1-108-83807-8",
    publisher = "Cambridge University Press",
    month = "7",
    year = "2022"
}

@article{Guth:1980zm,
    author = "Guth, Alan H.",
    editor = "Fang, Li-Zhi and Ruffini, R.",
    title = "{The Inflationary Universe: A Possible Solution to the Horizon and Flatness Problems}",
    reportNumber = "SLAC-PUB-2576",
    doi = "10.1103/PhysRevD.23.347",
    journal = "Phys. Rev. D",
    volume = "23",
    pages = "347--356",
    year = "1981"
}

@article{Linde:1981mu,
    author = "Linde, Andrei D.",
    editor = "Fang, Li-Zhi and Ruffini, R.",
    title = "{A New Inflationary Universe Scenario: A Possible Solution of the Horizon, Flatness, Homogeneity, Isotropy and Primordial Monopole Problems}",
    reportNumber = "LEBEDEV-81-229",
    doi = "10.1016/0370-2693(82)91219-9",
    journal = "Phys. Lett. B",
    volume = "108",
    pages = "389--393",
    year = "1982"
}

@article{Albrecht:1982wi,
    author = "Albrecht, Andreas and Steinhardt, Paul J.",
    editor = "Fang, Li-Zhi and Ruffini, R.",
    title = "{Cosmology for Grand Unified Theories with Radiatively Induced Symmetry Breaking}",
    reportNumber = "UPR-0185T",
    doi = "10.1103/PhysRevLett.48.1220",
    journal = "Phys. Rev. Lett.",
    volume = "48",
    pages = "1220--1223",
    year = "1982"
}

@article{Rubakov:2001kp,
    author = "Rubakov, V. A.",
    title = "{Large and infinite extra dimensions: An Introduction}",
    eprint = "hep-ph/0104152",
    archivePrefix = "arXiv",
    doi = "10.1070/PU2001v044n09ABEH001000",
    journal = "Phys. Usp.",
    volume = "44",
    pages = "871--893",
    year = "2001"
}

@article{Tenkanen:2019aij,
    author = "Tenkanen, Tommi",
    title = "{Dark matter from scalar field fluctuations}",
    eprint = "1905.01214",
    archivePrefix = "arXiv",
    primaryClass = "astro-ph.CO",
    doi = "10.1103/PhysRevLett.123.061302",
    journal = "Phys. Rev. Lett.",
    volume = "123",
    number = "6",
    pages = "061302",
    year = "2019"
}

@inproceedings{Zwirner:2025ohv,
    author = "Zwirner, Fabio",
    title = "{No-scale supergravity}",
    eprint = "2504.06190",
    archivePrefix = "arXiv",
    primaryClass = "hep-th",
    month = "4",
    year = "2025"
}

\end{document}